%% file: arxiv.tex
\documentclass[11pt]{article}

\usepackage{setup_long}

\newcommand{\papertitle}{An Adaptive Grouped-Heterogeneity Estimator for~Cross-Sectional~Data}
\author[1]{Denis Chetverikov}
\author[2]{Manu Navjeevan}
\author[1]{Andrei Voronin}
\affil[1]{University of California, Los Angeles}
\affil[2]{Texas A\&M University}
\date{December 30, 2026}
\hypersetup{pdftitle={\papertitle},pdfauthor={Denis Chetverikov, Manu Navjeevan, Andrei Voronin}}

\begin{document}
\input{sections/title}
\newpage
\input{sections/intro}
\input{sections/model}
\input{sections/estimation}
\input{sections/theory}
\input{sections/simulations}
\FloatBarrier
\input{sections/empirical}
\FloatBarrier

\input{arxiv.bbl}
\appendix
\numberwithin{assumption}{section}
\numberwithin{theorem}{section}
\numberwithin{remark}{section}
\input{appendix/gaussian-results}
\input{appendix/main-proofs}

\input{appendix/general-proofs}

\input{supplement/general-tools}
\input{supplement/general-derivatives}

\input{appendix/implementation}

\supplement
\supplementtitlepage[Supplemental Appendix to \papertitle]
\input{support/simulations}
\input{support/schooling}
\input{support/oregon}
\end{document}

%% file: sections/title.tex
\title{\papertitle\thanks{%
\href{mailto:chetverikov@econ.ucla.edu}{chetverikov@econ.ucla.edu},
\href{mailto:mnavjeevan@tamu.edu}{mnavjeevan@tamu.edu},
\href{mailto:avoronin@ucla.edu}{avoronin@ucla.edu}.
Packages implementing the proposed estimator are available on GitHub for \href{https://github.com/mnavjeev/ewgroup}{R} and
\href{https://github.com/mnavjeev/ewgroup_stata}{Stata}. These packages, along with the proofs of several technical lemmas, were developed with the help of OpenAI's GPT-5.5 via Codex, though we remain responsible for any errors. We thank Andres Santos, Jinyong Hahn, and participants in the Duke Econometrics Workshop and the CEME Young Econometricians Conference for helpful comments.}}
\begingroup
\setstretch{1.1}
\maketitle
{\centering\textbf{Abstract}\par}
\noindent
This paper proposes a new estimator for cross-sectional regression models in which slope coefficients vary with a discrete covariate whose support may be large. The estimator forms an exponentially weighted average of least squares estimates across values of the discrete covariate. It then debiases this average and recombines it with the original least squares estimates, using Stein's unbiased risk estimate to choose the combination weight. In the presence of well-defined group structure, the aggregate quadratic loss of our estimator is dramatically lower than that of the collection of least squares estimates. If the number of cells grows more slowly than the square root of the sample size, our estimator attains the rate of an oracle estimator that knows the group structure and pools observations accordingly. In the absence of group structure, the proposed estimator's aggregate quadratic loss is asymptotically no larger than that of the collection of least squares estimates. In Monte Carlo simulations, our estimator performs nearly as well as the oracle when groups are well separated and never performs worse than the collection of least squares estimates. In contrast, clustering-based estimators can perform substantially worse when the group structure is weak or absent. In the setting of \citet{AK-1991}, we use our procedure to estimate a nonparametric first stage with many discrete covariates. The resulting estimate of the return to schooling is nearly 20\% lower than the estimates from the authors' original specifications. In an application to the Oregon health insurance lottery studied by \citet{FinkelsteinEtAl-2012}, our procedure recovers the group structure implied by the lottery design even though we do not supply the group assignments.


\par
\endgroup

%% file: sections/intro.tex
\section{Introduction}
\label{sec:intro}

Consider an econometric model in which the researcher has \(n\) independent observations of an outcome \(Y_i\in \SR \), a vector of potentially continuous covariates \(X_i \in \SR^d\), and a discrete covariate \(W_i \in \{1,\dots,J\}\) whose support may grow with the sample size, i.e., \(J \to \infty\). The observed variables are related by the following model:
\begin{equation}
    \label{eq:model}
    Y_i = \beta(W_i)'X_i + r_i + \eps_i,\qquad \E[\eps_i \mid X_i, W_i] = 0,
\end{equation}
where \(\beta(W_i) \in \SR^d\) is a vector of slope coefficients that may depend on the value of the discrete covariate \(W_i\), \(r_i \in \SR\) is an approximation error, and \(\eps_i \in \SR\) is a mean-zero stochastic error term. Examples of the model \eqref{eq:model}, explored in more detail in \Cref{sec:examples}, include nonparametric regressions with many discrete covariates, such as the nonparametric first-stage regressions whose importance for the causal interpretation of the IV second stage is emphasized by \citet{BBMT-2026}, fixed-effect models of the type considered in the literature on empirical Bayes estimation \citep{AKP-2022,GK-2023,Walters-2024,Chen-2026}, and wage regressions that allow wages and wage growth to vary across detailed occupations as in \citet{AD-2013}.

The naïve approach to estimating \eqref{eq:model} is to run least squares separately within each ``cell,'' i.e., a subset of observations sharing the same value of the discrete covariate. When the support of the discrete covariate is large relative to the sample size, each cell contains relatively few observations, and the resulting cell-specific estimates can be imprecise. An alternative approach is to impose underlying group structure on the coefficients, that is, to assume that many values of the discrete covariate share the same coefficient vector. Clustering-based estimators can then improve the rate of convergence by pooling observations within each group. However, in the absence of group structure or when groups are poorly separated, these clustering-based approaches can pool observations across groups and perform worse than the naïve estimator.

This paper proposes a new estimator for the collection of cell-specific coefficients, \(\{\beta(j)\}_{j=1}^J\), that exploits group structure in the underlying model when it is present but performs no worse than the naïve estimator in its absence. The estimator begins by forming a weighted average of the naïve cell-specific estimates. The weighting scheme assigns larger weights to cells whose estimated coefficients are similar while accounting for the precision of the preliminary estimates. This step pools observations across cells with similar estimated coefficients. Because the weights all depend on the preliminary cell-specific estimates, the resulting weighted average is biased towards the naïve estimator. We apply a correction to remove this bias. Our final estimator is a linear combination of the debiased weighted average and the naïve estimator, with the weight on the debiased average obtained by minimizing Stein's unbiased risk estimate (SURE, \citealp{Stein-1981}). This last step ensures that our final estimator always performs at least as well as the naïve estimator.

Formally, working in a setting where the number of observations per cell diverges, we establish two desirable properties of the proposed estimator. First, when the cell-specific coefficients take values in a fixed finite set, the aggregate loss of our estimator is dramatically improved relative to that of the naïve estimator. When the number of cells grows no faster than the square root of the sample size, the proposed estimator attains the same rate of convergence as an oracle that knows the group structure and averages the naïve estimates within each group. If the number of cells grows more quickly, we still obtain a quadratic improvement in the convergence rate of the average squared error per coefficient. In a range of asymptotic regimes, our proposed estimator is consistent in aggregate loss while the naïve estimator is not. Second, under general conditions that allow for the complete absence of group structure, we show that the aggregate loss across cells is asymptotically no larger for the final proposed estimator than for the naïve estimator. Our analysis accommodates non-Gaussian and possibly heteroskedastic errors, estimated covariance matrices, and a growing dimension \(d\).

In addition to protecting against poor performance in the absence of group structure, the proposed estimator offers a computational advantage over clustering-based alternatives such as \(k\)-means. These approaches can be computationally costly (indeed, NP-hard) when the number of groups, the dimension, or the number of objects to be clustered is large \citep{Dasgupta-2008,ADHP-2009,MNV-2012}. This problem is exacerbated when the number of groups must be estimated by cross-validation or other methods that require the researcher to run the clustering procedure repeatedly. In contrast, because the proposed estimator has a closed-form expression, it remains computationally tractable even when both the dimension and the number of cells are large.

In a simulation study, we compare the proposed estimator with the naïve estimator, cross-validated \(k\)-means, a nonparametric empirical Bayes estimator \citep{JiangZhang-2009}, and an infeasible group oracle. The proposed estimator performs nearly as well as the oracle when the groups are well separated relative to sampling error and always performs at least as well as the naïve estimator, even when group structure is completely absent. By comparison, in designs without group structure or with only weakly separated groups, both \(k\)-means and nonparametric empirical Bayes can have a risk more than 25 percent higher than that of the naïve estimator.

We additionally apply the proposed estimator to two empirical settings. The first uses the data of \citet{AK-1991}, who study the returns to schooling using quarter of birth as an instrument. When we use the proposed estimator to fit a fully nonparametric first stage, our estimate of the return to schooling is about 20 percent lower than the estimates from the authors' original parametric first-stage specifications. The second application uses data from the Oregon health insurance lottery studied by \citet{FinkelsteinEtAl-2012} to estimate selection probabilities for cells defined by household characteristics. The lottery design divides the households in our sample into two known groups. To test how the estimators perform, we do not provide them with the group assignments. The naïve estimator cannot take advantage of this group structure and estimates selection probabilities separately for each cell. In contrast, the proposed estimator appears to recover the two groups implied by the lottery design. Pooling removes nearly all of the dispersion of the estimates within each group while preserving the difference in selection probabilities across the two groups.

The remainder of the paper is organized as follows. This section concludes with a review of the related literature. \Cref{sec:examples} discusses several motivating examples. \Cref{sec:estimation} introduces the estimation procedure, while \Cref{sec:theory-general} presents the main asymptotic results for the proposed estimator. Proofs are in the Appendix, while a Supplemental Appendix reports additional simulation and empirical results.

\subsection{Prior Literature}

This paper is related to a growing literature studying econometric models with unobserved group structure. \citet{LinNg-2012} study a random-effects panel data model with unobserved group heterogeneity, proposing a clustering-based estimator of the group-specific slope coefficients. \citet{BonhommeManresa-2015} propose a grouped fixed-effects estimator for panel data models with unobserved and time-varying heterogeneity and establish its asymptotic properties. \citet{SuShiPhillips-2016} also consider panel data models with unobserved group heterogeneity but propose a classifier Lasso estimator to recover the unobserved group memberships consistently. They also study the large-sample properties of the proposed estimator. Subsequent work extends these ideas to richer panel settings, including models with grouped factor structures, and develops computationally simpler clustering procedures \citep{AndoBai-2016,BLM-2022,YuGuVolgushev-2024,Chetverikov-Manresa-2026}.

While the proposed estimator exploits a similar group structure, the setting of this paper differs from that of the preceding papers in two important ways. First, the model considered here is a cross-sectional regression model with many values of an observed discrete covariate. The researcher therefore cannot exploit similarities in individual variation over time to learn the latent groups in large samples and instead relies on similarities in estimates across cells to adapt to group structure. Second, while the proposed estimator uses group structure to regularize cell-specific estimates, it neither requires explicit assignment of cells to groups nor returns an estimate of the underlying group structure. For our analysis, latent group structure is a source of information for estimating the cell-specific coefficients rather than a primary object to be recovered.

The present paper is also connected to a recent literature on empirical Bayes methods for regularizing a collection of noisy parameter estimates, which in turn builds on classical work by \citet{Robbins-1956} and \citet{JS-1961}. \citet{AKP-2022} construct empirical Bayes confidence intervals that are robust to misspecification of the prior distribution. \citet{GK-2023} consider the problem of selecting the top fraction of units based on latent quality and show that empirical Bayes decision rules can match the performance of an oracle that knows the underlying quality distribution. \citet{Chen-2026} studies empirical Bayes estimation when estimation precision is informative about the underlying parameters and proposes an empirical Bayes procedure that models the conditional distribution of the parameters given the standard errors of the preliminary estimates. \citet{Walters-2024} provides an overview of empirical Bayes methods and their applications in labor economics.\footnote{Recent applications of empirical Bayes methods include studies of school value added \citep{AHPW-2017}, the mortality effects of health insurance plans \citep{ACHS-2021}, and judge fixed effects \citep{FLL-2023}.}

Of particular relevance to this paper are nonparametric maximum likelihood empirical Bayes (NPMLE-EB) estimators, proposed by \citet{Laird-1982} and studied extensively in \citet{JiangZhang-2009}. When the underlying prior is supported on only a few points, the resulting posterior means can also adapt to group structure. In Gaussian sequence models with known covariance matrices, the results of \citet{SahaGuntuboyina-2020} and \citet{SoloffGuntuboyinaSen-2025} imply that these posterior means can attain the rate of an oracle that knows the groups, up to logarithmic factors, when the groups are well separated. However, by implicitly pooling together observations with different coefficient vectors, the NPMLE-EB posterior means may perform worse than the naïve estimates when group structure is weak or absent. In interesting recent work, \citet{ChenDebIgnatiadis-2026} relax the assumption of normally distributed parameter estimates in the scalar case, provided the range of the prior is bounded relative to the noise level. This boundedness restriction rules out the well-separated group setting.

Finally, the paper is related to work in computer science on bilateral filtering, a method from image processing introduced by \citet{TomasiManduchi-1998} and developed in subsequent work \citep{DurandDorsey-2002,ParisDurand-2006,ParisKornprobstTumblinDurand-2009}. In image processing, a bilateral filter smooths an image by averaging a given pixel with other pixels that are nearby and similar in color or brightness. The idea is to borrow information from similar objects while preserving sharp differences. The first step of the proposed estimator uses the same broad principle, assigning larger weights to preliminary cell-specific estimates that are close to one another. However, the goals of the two literatures are different. The bilateral-filtering literature focuses on image processing and computation, whereas this paper treats such a weighted average as part of an econometric estimator and derives the estimator's large-sample properties. The debiasing correction and final recombination with the naïve estimator are introduced for this statistical purpose.

\paragraph{Notation.}
We write \([J]\coloneqq\{1,\dots,J\}\) and use \(\|\cdot\|\) and \(\|\cdot\|_{\op}\) to denote the Euclidean and operator norms, respectively. For a vector \(v \in \SR^p\) and a positive semidefinite matrix \(\Omega \in \SR^{p\times p}\), we write \(\|v\|_\Omega^2\coloneqq v'\Omega v\). For positive sequences \(a\) and \(b\), we write \(a\lesssim b\) if \(a\leq Cb\) for a constant \(C\) independent of \(j,J,d,n\), and \(a\asymp b\) if \(a\lesssim b\) and \(b\lesssim a\).

%% file: sections/model.tex
\section{Model and Examples}
\label{sec:examples}

We assume that the researcher observes a sample \(\{(Y_i,W_i,X_i)\}_{i=1}^n\) generated according to \eqref{eq:model}. Our analysis conditions on the covariates, treating \(\{(W_i,X_i,r_i)\}_{i=1}^n\) as fixed. We assume that the errors \(\eps_i\) are independent across observations \(i = 1,\dots,n\). For each cell \(j=1,\dots,J\), let \(\calI_j \coloneqq \{i:W_i=j\}\) denote the set of observations in the cell, \(n_j \coloneqq |\calI_j|\) the cell size, and \(\beta_j \coloneqq \beta(j)\) the corresponding coefficient vector. The object of interest is the collection of coefficients \(\beta_1,\ldots,\beta_J\). The aggregate quadratic loss of an estimator \(b=(b_1,\ldots,b_J)\) is given by
\begin{equation}
    \label{eq:aggregate-loss}
    \mathcal L(b) \coloneqq \sum_{j=1}^J\|b_j-\beta_j\|^2.
\end{equation}
The common difficulty in the examples below is that \(J\) may be large relative to \(n\) and that economically meaningful similarities across cells need not be visible from their labels.

\begin{example}[Nonparametric Regression with Many Discrete Covariates]
    \label{ex:nonparametric-regression}
    Consider the problem of estimating the conditional mean \(\E[Y_i\mid \tilde W_i,V_i]\), where \(\tilde W_i\) and \(V_i\) are vectors of discrete and continuous covariates, respectively. Let \(W_i\) index the distinct values in the support of \(\tilde W_i\). The number of such distinct values grows exponentially with the dimension of \(\tilde W_i\). For example, \(k\) binary covariates generate \(2^k\) possible cells. Approximating the regression function by a separate series expansion within each cell gives the model
    \[
        Y_i = \beta(W_i)'X_i + r_i + \eps_i,
        \qquad X_i \coloneqq p_d(V_i)\in\SR^d,
    \]
    where \(p_d\) is a vector of \(d\) basis functions. Under standard smoothness conditions, we can approximate the regression function arbitrarily well within each cell by choosing \(p_d\) appropriately and letting \(d\) grow with the sample size \citep{Chen-2007}. If there are no continuous covariates, we can simply set \(X_i=1\) and \(r_i=0\), in which case \(\beta(w)=\E[Y_i\mid W_i=w]\).

    An important setting in which this model is relevant is instrumental variables (IV) estimation. \citet{BBMT-2026} show that a causal interpretation of the standard IV estimand requires a nonparametric estimate of the first stage. As described above, obtaining a suitable nonparametric first-stage estimate can be problematic when there are many discrete covariates. Indeed, this problem arises in the three applications in Table~3 of \citet{BBMT-2026}. Running fully saturated first-stage regressions in the data of \citet{Card-1995}, \citet{DH-2020}, and \citet{NW-2011} yields cell and observation counts of \(J = 819\) and \(n = 3{,}010\), \(J = 447\) and \(n = 3{,}586\), and \(J = 5{,}499\) and \(n = 16{,}679\), respectively. In each of these applications, the standard saturated regression estimator may be imprecise or inconsistent. However, if the conditional mean of the endogenous variable is the same across many of these covariate cells, we may be able to substantially improve the quality of the first-stage estimate.
\end{example}

\begin{example}[Fixed Effects and Empirical Bayes]
    \label{ex:fixed-effects}
    Consider a model where the researcher is interested in estimating many fixed effects. In its simplest form, the fixed-effect model is obtained by setting \(X_i = 1\) and \(r_i = 0\) in \eqref{eq:model}, which gives
    \[
        Y_i = \beta(W_i) + \eps_i, \qquad \E[\eps_i \mid W_i] = 0.
    \]
    Examples of econometric analyses where such models arise include studies of teacher value added \citep{KRS-2008}, neighborhood effects on intergenerational mobility \citep{CH-2018}, and discrimination in hiring \citep{KRW-2022}. The cells in these applications correspond to \(J=10{,}040\) teachers, \(J=3{,}138\) counties, and \(J=108\) firms, respectively.

    When \(J\) is large relative to \(n\), the individual fixed effects may be imprecisely estimated. To deal with this problem, researchers often use empirical Bayes methods to regularize the estimates toward an estimated, typically Gaussian, prior \citep{AKP-2022,Walters-2024,Chen-2026}. While empirical Bayes estimators based on a Gaussian prior can reduce finite-sample risk relative to the naïve estimator, they do not improve the overall rate of convergence. Moreover, in many settings there may be latent but economically meaningful similarities across cells that shrinkage toward a Gaussian prior does not exploit. For example, teachers who went through the same training program may have similar effects on their students' test scores, and firms that use the same criteria to screen applicants may have similar racial gaps in callback rates. In the application of \citet{CH-2018}, two large urban counties in different parts of the country may have more in common in terms of school quality and labor market conditions than either has with a neighboring rural area. These similarities may give rise to group structure, which we can use to improve our estimates of the fixed effects.
\end{example}

\begin{example}[Occupational Wage Premia]
    \label{ex:occupational-wage-premia}
    Consider the problem of estimating wage growth separately for each of \(J\) occupations. Let \(Y_i\) denote worker \(i\)'s log wage, \(W_i\) index the worker's occupation, and \(\mathrm{Post}_i\) indicate that observation \(i\) is from the later of two dates. Setting \(X_i \coloneqq (1,\mathrm{Post}_i)'\) and \(r_i=0\) in \eqref{eq:model} and writing \(\beta(w)=(a(w),b(w))'\), we obtain
    \[
        Y_i = a(W_i)+b(W_i)\mathrm{Post}_i+\eps_i.
    \]
    In their study of labor market polarization, \citet{AD-2013} rank \(J=318\) detailed nonfarm occupations by their mean log wage in 1980, \(a(w)\), and examine how wage growth between 1980 and 2005, \(b(w)\), varies with this ranking.

    Changes in mean wages may in part reflect changes in the composition of workers within an occupation \citep{BGS-2024}. In their study of offshoring, \citet{EHMP-2014} compare occupational wage premia in 1983 and 2002 using log wages adjusted for worker characteristics as well as state and year fixed effects. When \(Y_i\) is the adjusted log wage, \(b(w)\) measures the change in the wage premium for occupation \(w\). Occupations involving the same routine tasks may have similar initial wage premia and be affected in much the same way by offshoring.
\end{example}

%% file: sections/estimation.tex
\section{Estimation Procedure}
\label{sec:estimation}

We first define the proposed estimator and then provide some intuition for its construction. We start with the naïve estimate of \(\beta_j\) obtained from a least squares regression of \(Y_i\) on \(X_i\) within each cell \(j\). Letting \(G_j \coloneqq \sum_{i\in\calI_j}X_iX_i'\), we have
\begin{equation}
    \hat\beta_j \coloneqq G_j^{-1}\sum_{i\in\calI_j}X_iY_i .
    \label{eq:naive-estimator}
\end{equation}
Our procedure also requires an estimate of the variance of each \(\hat\beta_j\). Let \(\sigma^2 \coloneqq J/n\) denote the inverse of the average number of observations per cell and write \(\Var(\hat\beta_j)=\sigma^2\Sigma_j\). Denote by \(\widehat\Sigma_j\) the scaled heteroskedasticity-robust covariance estimator given by
\[
    \widehat\Sigma_j \coloneqq \sigma^{-2}G_j^{-1}
    \left(\sum_{i\in\calI_j}(Y_i-\hat\beta_j'X_i)^2 X_i X_i'\right) G_j^{-1}.
\]
To estimate the \(j\)\textsuperscript{th} cell-specific coefficient, our proposed estimation procedure operates in three steps. It first constructs a weighted average of the naïve estimates across cells \(k = 1,\dots,J\), where the weights are
\begin{equation}
    \label{eq:omega-def}
    \omega_{jk} \coloneqq
    \frac{\exp\big\{-\|\hat\beta_j-\hat\beta_k\|^2_{\widehat\Omega_k}/(2\sigma^2)\big\}}
         {\sum_{\ell=1}^J \exp\big\{-\|\hat\beta_j-\hat\beta_\ell\|^2_{\widehat\Omega_\ell}/(2\sigma^2)\big\}},
\end{equation}
for \(\widehat\Omega_k \coloneqq \gamma(I_d-\gamma\widehat\Sigma_k)^{-1}\) and a tuning parameter \(\gamma>0\) discussed below. The use of $\lVert \cdot \rVert_{\hat{\Omega}_k}$ ensures that the weights are precision-adjusted: because each \(\widehat\Sigma_k\) is positive semidefinite, the eigenvalues of \(\widehat\Omega_k\) are increasing in the eigenvalues of \(\widehat\Sigma_k\). Thus, a naïve estimator $\hat{\beta}_k$ that is more precise and closer to $\hat{\beta}_j$ receives a larger weight \(\omega_{jk}\). The procedure then debiases the resulting weighted average via
\begin{equation}
    \tilde\beta_j \coloneqq (I_d-\Gamma_j)^{-1}
    \left(\sum_{k=1}^J\omega_{jk}\hat\beta_k-\Gamma_j\hat\beta_j\right),
    \qquad
    \Gamma_j \coloneqq \gamma\sum_{k=1}^J\omega_{jk}\widehat\Sigma_k.
    \label{eq:exp_weighted_estimator}
\end{equation}
Note that \(\sum_k \omega_{jk} = 1\) and \((I_d - \Gamma_j)^{-1}I_d - (I_d - \Gamma_j)^{-1}\Gamma_j = I_d\) for any $j$, so that the weights in \eqref{eq:exp_weighted_estimator} sum to one.\footnote{If any of the inverted matrices are singular, we use the naïve estimator in every cell. Our conditions, described in \Cref{sec:theory-general}, ensure that all required matrices are invertible with probability approaching one.}

Finally, to ensure that our estimator is robust in the absence of group structure, we recombine the debiased exponentially weighted estimator $\tilde\beta_j$ with the naïve estimator $\hat{\beta}_j$ according to
\begin{equation}
    \check\beta_j(\alpha) \coloneqq \alpha\tilde\beta_j+(1-\alpha)\hat\beta_j,
    \qquad \alpha\in[0,1],
    \label{eq:beta-alpha}
\end{equation}
where \(\alpha\) is chosen in a data-driven fashion by minimizing a feasible version of Stein's unbiased risk estimate \citep{Stein-1981}. To be exact, we choose \(\alpha\) to minimize
\begin{equation}
\begin{split}
    \widehat r(\alpha)
    &\coloneqq \sum_{j=1}^J\|\hat\beta_j-\check\beta_j(\alpha)\|^2
    +2\sigma^2\sum_{j=1}^J
    \tr\left(\widehat\Sigma_j
    \frac{\partial\check\beta_j(\alpha)}{\partial\hat\beta_j}\right)
    -\sigma^2\sum_{j=1}^J\tr(\widehat\Sigma_j),
\end{split}
\label{eq:SURE}
\end{equation}
which is an estimator of $r(\alpha) := \mathcal{L}(\check{\beta}(\alpha))$. The criterion \(\widehat r(\alpha)\) is quadratic in \(\alpha\),\footnote{The derivatives of \(\check\beta_j(\alpha)\) with respect to \(\hat\beta_j\) in \eqref{eq:SURE} are taken holding the covariance estimates fixed.} and we give the closed-form expression for its minimizer \(\check\alpha\) in the Appendix. Our final estimator is
\begin{equation}
    \check\beta_j \coloneqq \check\alpha\tilde\beta_j+(1-\check\alpha)\hat\beta_j.
    \label{eq:final-estimator}
\end{equation}

\begin{remark}[Choosing \(\gamma\) by SURE]
\label{rem:gamma-sure}
The researcher can also use SURE to choose the tuning parameter \(\gamma\). This approach works well in the simulation designs of \Cref{sec:simulations}. Our theoretical results hold for any suitable nonrandom \(\gamma\), so using SURE to select \(\gamma\) from a prespecified and finite set can be theoretically justified. However, in general, choosing \(\gamma\) by SURE introduces an additional dependence of the tuning parameter on the data. The paper does not pursue this theoretical extension.
\end{remark}

\subsection{Discussion}
When the number of cells is large relative to the sample size, the naïve within-cell estimator \(\hat\beta_j\) is imprecise. However, the naïve estimates may still be informative about the underlying group structure, as cells in the same group are more likely to have similar estimates. This idea forms the basis of our weighting scheme. If the difference $\beta_j - \beta_k$ is bounded away from zero, then the weight $\omega_{jk}$ in \eqref{eq:omega-def} vanishes exponentially quickly as the number of observations per cell diverges. Moreover, the weights on the other cells' estimates within a group remain bounded away from zero with positive probability asymptotically. Consequently, under well-defined group structure, our weighting scheme pools the cells from the same group to estimate the $j$\textsuperscript{th} cell-specific coefficient.

Unfortunately, the weighted average $\sum_{k} \omega_{jk} \hat{\beta}_{k}$ itself is still biased towards the naïve estimator because the weight \(\omega_{jk}\) is largest when \(\hat\beta_k\) is close to the estimate \(\hat\beta_j\), which may differ from the true coefficient \(\beta_j\). To illustrate, set \(\gamma = 1/2\) and consider a simple case where \(X_i \equiv 1\), each cell has the same number of observations, and the outcomes \(Y_i\) are drawn i.i.d.\ from a distribution with mean \(\beta\) and unit variance. In this setup, the naïve estimates \(\hat\beta_j \in \SR\) are i.i.d.\ sample means with expectation \(\beta_j \equiv \beta\) and known variance \(\sigma^2\), so that \(\Sigma_j \equiv 1\) and \(\widehat\Omega_k \equiv 1\) in \eqref{eq:omega-def}. To examine the weighted average, we first apply a central limit theorem conditional on \(\hat\beta_j\) to obtain\footnote{To go from the first line of \eqref{eq:lln-intuition} to the second, we use the fact that, conditional on \(\hat\beta_j\), the summands with \(k \neq j\) are i.i.d.\ within the numerator and within the denominator, while the contribution of the summand with \(k = j\) is negligible.}
\begin{equation}
    \label{eq:lln-intuition}
    \begin{split}
        \sum_{k}\omega_{jk}\hat{\beta}_k &=\frac{J^{-1}\sum_{k} \exp\big\{-(\hat{\beta}_k - \hat{\beta}_j)^2/(2\sigma^2) \big\} \hat{\beta}_k}{J^{-1}\sum_{k} \exp\big\{-(\hat{\beta}_k - \hat{\beta}_j)^2/(2\sigma^2) \big\}}\\ &= \frac{\E[\exp\big\{-(\hat{\beta}_k - \hat{\beta}_j)^2/(2\sigma^2) \big\} \hat{\beta}_k \mid  \hat\beta_j ]}{\E[\exp\big\{-(\hat{\beta}_k - \hat{\beta}_j)^2/(2\sigma^2) \big\} \mid  \hat\beta_j]} + O_p\left(\frac{1}{\sqrt{n}}\right).
    \end{split}
\end{equation}
Since each \(\hat\beta_k\) is a sample mean, we can apply an Edgeworth expansion to its distribution to further expand
\begin{equation}
    \label{eq:gaussian-intuition}
    \begin{split}
        \frac{\E[\exp\big\{-(\hat{\beta}_k - \hat{\beta}_j)^2/(2\sigma^2) \big\} \hat{\beta}_k \mid  \hat\beta_j ]}{\E[\exp\big\{-(\hat{\beta}_k - \hat{\beta}_j)^2/(2\sigma^2) \big\} \mid  \hat\beta_j]} &= \frac{\E_G[\exp\big\{-(\hat{\beta}_k - \hat{\beta}_j)^2/(2\sigma^2) \big\} \hat{\beta}_k \mid  \hat\beta_j ]}{\E_G[\exp\big\{-(\hat{\beta}_k - \hat{\beta}_j)^2/(2\sigma^2) \big\} \mid  \hat\beta_j]} + O_p(\sigma^2)\\
        &= \beta + \frac{\hat\beta_j - \beta}{2} + O_p(\sigma^2),
    \end{split}
\end{equation}
where the expectation \(\E_G\) treats \(\hat\beta_k\) as an \(N(\beta,\sigma^2)\) random variable independent of \(\hat\beta_j\), and we use properties of the Gaussian density to calculate the resulting ratio in the second line. Consequently, conditional on \(\hat\beta_j\), the weighted average has a bias proportional to the error of the naïve estimator and so converges no faster than the naïve estimator itself. Our debiasing correction accounts for this by subtracting off the conditional bias. In this particular example, \(\Gamma_j = 1/2\), so that we can write
\begin{align*}
    \tilde{\beta}_j - \beta = 2 \Big\{\sum_{k} \omega_{jk} \hat{\beta}_k - \frac{\hat{\beta}_j}{2}\Big\} - \beta = 2 \Big\{\sum_{k} \omega_{jk} \hat{\beta}_k - \beta - \frac{\hat{\beta}_j - \beta}{2}\Big\} = O_p\Big(\sigma^2 + \frac{1}{\sqrt{n}}\Big),
\end{align*}
where the final rate comes from combining the remainders in \eqref{eq:lln-intuition} and \eqref{eq:gaussian-intuition}. In comparison, the naïve estimator satisfies \(\hat\beta_j - \beta = O_p(\sigma)\). After debiasing, the pooled estimator thus attains a dramatically improved rate of convergence since \(\sigma^2\) is the square of the naïve rate and \(1/\sqrt{n}\) is the rate of an oracle that averages the naïve estimates across all \(J\) cells. When \(J \ll \sqrt{n}\), \(\sigma^2 \ll n^{-1/2}\) and the pooled estimator achieves the oracle rate. The general form of the debiasing correction in \eqref{eq:exp_weighted_estimator} is based on this same argument and Gaussian calculation but allows for \(d > 1\) and for \(\Sigma_j\) to vary across cells.

The debiasing step, however, need not eliminate the bias from pooling observations across cells with different population coefficients when the group structure is weak or absent. The debiased weighted estimator $\tilde{\beta}_j$ may thus perform worse than the naïve one in these settings. To protect against this possibility, consider choosing $\alpha \in [0,1]$ to minimize the infeasible population loss $r(\alpha) = \sum_j \lVert \check{\beta}_j(\alpha) - \beta_j \rVert^2$. Because $\alpha = 0$ is an admissible choice and $\check{\beta}_j(0) = \hat{\beta}_j$, the resulting estimator cannot underperform the naïve one. We replace $r(\alpha)$ with Stein's unbiased risk estimate $\hat{r}(\alpha)$ and show that this conclusion holds asymptotically.

We conclude this section by discussing the tuning parameter \(\gamma\). Intuitively, it plays a role similar to that of an inverse bandwidth in kernel regression and controls the degree of pooling across values of the discrete covariate. Setting \(\gamma\) close to zero results in \(\omega_{jk}\approx J^{-1}\) for all \(j,k\) and \(\Gamma_j\approx 0\), so that \(\tilde\beta_j\) is approximately the simple average of the naïve estimates across all values of the discrete covariate. Conversely, choosing a large value of \(\gamma\) results in \(\omega_{jk} \approx \ind\{k = j\}\), so that the debiased exponentially weighted estimator is approximately equal to the naïve estimator. In our analysis, we set \(\gamma = \kappa/d\) for a fixed constant \(\kappa > 0\). The choice of \(\gamma\) is thus somewhat simpler than that of a bandwidth in kernel regression since, for a given dimension \(d\), \(\gamma\) can be held fixed as the sample size grows.

%% file: sections/theory.tex
\section{Asymptotic Results}
\label{sec:theory-general}

This section establishes the two large-sample properties mentioned in the introduction, namely that the proposed estimator adapts to underlying group structure when it is present and does no worse than the naïve estimator when it is absent. Both results are presented in terms of the aggregate quadratic loss \eqref{eq:aggregate-loss} of the proposed estimator. This criterion is natural in the present setting as the object of interest is the entire collection of cell-specific coefficients.

Both results assume that the dimension of the continuous covariate diverges, \(d \to\infty\). The proof strategy when \(d\) is fixed is substantially simpler. In Appendix~\ref{sec:theory}, we present results in a Gaussian sequence model where \(d\) is fixed. Versions of the general results that treat the dimension \(d\) as fixed are attainable under slightly modified conditions but are not presented here.

\subsection{Assumptions}

We state our assumed moment bounds using the \(\psi_2\) Orlicz (sub-Gaussian) norm. For a scalar random variable \(Z\), the sub-Gaussian norm is defined as
\[
    \|Z\|_{\psi_2} \coloneqq \inf\{t>0:\E[\exp(Z^2/t^2)]\leq 2\}.
\]
Random variables with a finite sub-Gaussian norm are referred to as ``sub-Gaussian'' random variables (see \citet{Vershynin-2018} for a more in-depth discussion). This class includes normally distributed random variables as well as all bounded random variables.
\begin{assumption}[Data-Generating Process]
    \label{ass:gen-basic}
    We have \(J\to\infty\) as \(n\to\infty\), and there are fixed constants \(K_\eps < \infty\), \(\kappa > 0\), \(\bar\tau < \infty\), \(c_G > 0\), and \(0 < \underline\lambda \leq \bar\lambda < \infty\) such that the following conditions hold.
    \begin{enumerate}[(i)]
        \item The errors \(\eps_i\) are independent across \(i = 1,\dots,n\) with \(\E[\eps_i] = 0\), \(\Var(\eps_i) = \tau_i^2\), \(0 < \tau_i \leq \bar\tau\), and \(\max_{i \leq n}\|\eps_i/\tau_i\|_{\psi_2} \leq K_\eps\).
        \item Let \(\Sigma_j \coloneqq \sigma^{-2}\Var(\hat\beta_j)\). For each \(j = 1,\dots,J\), we have \(\lambda_{\min}(n_j^{-1}G_j) \geq c_G\), and the eigenvalues of \(\Sigma_j\) satisfy
        \[
            \underline\lambda \leq \lambda_{\min}(\Sigma_j) \leq \lambda_{\max}(\Sigma_j) \leq \bar\lambda.
        \]
        \item The maximum within-cell leverage \(h_n \coloneqq \max_{j=1,\dots,J}\max_{i \in \calI_j} X_i'G_j^{-1}X_i\) satisfies \(h_n \lesssim dJ/n\).
        \item The tuning parameter satisfies \(\gamma = \kappa/d\).
    \end{enumerate}
\end{assumption}

\Cref{ass:gen-basic}(i) allows for heteroskedasticity within and across cells. Sub-Gaussianity allows us to simply bound deviations of the preliminary estimators from the true underlying cell-specific parameters uniformly over cells. \Cref{ass:gen-basic}(ii) rules out near-collinearity within cells and requires the variance of \(\hat\beta_j\) to be of the same order for all cells. This condition is typically satisfied if one uses an orthonormal sieve basis as the continuous covariate \(X_i\) (see \citet{Chen-2007}). \Cref{ass:gen-basic}(iii) is a leverage condition ensuring that no single observation has excessive influence on its cell-specific estimate. This condition is satisfied under \Cref{ass:gen-basic}(i,ii) as long as each cell contains a comparable number of observations and \(\max_i\|X_i\| \lesssim \sqrt{d}\). The latter bound holds if all regressors are componentwise bounded. We can relax the leverage condition so that it holds with high probability for sub-Gaussian regressors, but for simplicity we do not pursue this extension here.

Finally, \Cref{ass:gen-basic}(iv) specifies the tuning parameter used in our asymptotic analysis, setting \(\gamma=\kappa/d\) for a fixed constant \(\kappa > 0\). For two cells in the same group, the normalized squared distance between the preliminary estimates, which enters the numerator of the weights \(\omega_{jk}\), grows proportionally to \(d\). Dividing \(\kappa\) by \(d\) thus keeps the numerator of \(\omega_{jk}\) in \eqref{eq:omega-def} from converging to zero for such cells as the number of regressors grows, allowing for pooling across cells in the same group.

In the Supplemental Appendix, we show in simulations that the performance of the proposed estimator is insensitive to the choice of \(\kappa\) so long as \(\kappa\) is not too small. In our Monte Carlo study of \Cref{sec:simulations}, we use SURE to choose \(\kappa\). This procedure appears to work well in practice but is not technically covered by our theory.

Our second assumption formalizes the well-separated group structure under which the adaptivity result is obtained.

\begin{assumption}[Well-Separated Groups]
    \label{ass:gen-wellsep}
    There are fixed constants \(\delta>0\) and \(\bar B<\infty\) such that the following conditions hold.
    \begin{enumerate}[(i)]
        \item \(\|\beta_k-\beta_\ell\|\geq\delta\) whenever \(\beta_k\neq\beta_\ell\), and
        \(\max_{j\in[J]}\|\beta_j\|\leq\sqrt d\,\bar B\).
        \item For \(g(j) \coloneqq \{k\in[J]:\beta_k=\beta_j\}\),
        \(|g(j)|\asymp J\) uniformly over \(j\).
    \end{enumerate}
\end{assumption}

\Cref{ass:gen-wellsep}(i) requires the groups to be ``well separated'' in the sense that their representative coefficient vectors are at least a fixed distance apart. As mentioned in \Cref{sec:estimation}, when the groups are not well separated, the debiased exponentially weighted estimator can average coefficient estimates across groups, introducing bias. This separation condition is common in the literature on estimation in grouped-heterogeneity models. Versions of the condition appear in the literature analyzing NPMLE-EB estimators under group structure \citep{SahaGuntuboyina-2020,SoloffGuntuboyinaSen-2025} and in the grouped heterogeneous-agent panel data models of \citet{BonhommeManresa-2015}, \citet{SuShiPhillips-2016}, and \citet{Chetverikov-Manresa-2026}.

Part (ii) ensures that each group contains a positive fraction of the cells, which implicitly requires that the number of groups be bounded. Neither our estimator nor our asymptotic analysis requires knowledge of the number of groups or of the corresponding group assignments.

The final assumption restricts the size of the approximation errors \(r_i\). This assumption ensures that the rate of decay of the approximation error is weakly larger than the rate of convergence of the proposed estimator.
\begin{assumption}[Approximation Error]
    \label{ass:gen-approx-r}
    Let \(\bar r_{2,j}^2 \coloneqq n_j^{-1}\sum_{i \in \calI_j} r_i^2\) and assume
    \begin{equation}
        \label{eq:gen-approx-r-rate}
        \max_{j\leq J}\bar r_{2,j}
        \lesssim \sqrt d\,(n^{-1/2}+J/n).
    \end{equation}
\end{assumption}
We impose \Cref{ass:gen-approx-r} both to establish adaptivity under group structure and to show weak domination of the naïve estimator. In the absence of group structure, the rate of convergence of the proposed estimator may be slower, and so the rate in \Cref{ass:gen-approx-r} can be substantially relaxed when establishing that the proposed estimator has a quadratic loss asymptotically no greater than that of the naïve estimator. However, we maintain the same approximation condition for both results for simplicity of exposition.

\begin{remark}[Smoothness and Approximation Error]
    \label{rem:gen-smoothness}
    Consider the cell-by-cell series regression model in \Cref{ex:nonparametric-regression}. Suppose that the conditional mean functions \(f_j(v) \coloneqq \E[Y_i\mid W_i=j,V_i=v]\), \(j=1,\dots,J\), all lie in a H\"older ball of smoothness \(s>0\) on \([0,1]^q\), where \(q\), the dimension of \(V_i\), is fixed. If \(p_d\) is a tensor-product B-spline basis of degree at least \(\lceil s\rceil-1\), we can choose the series coefficients so that \(\max_{j\leq J}\bar r_{2,j}\lesssim d^{-s/q}\) \citep{Chen-2007}. In this case, \Cref{ass:gen-approx-r} holds whenever
    \[
        d^{-s/q-1/2}\lesssim n^{-1/2}+J/n.\qedhere
    \]
\end{remark}

\begin{remark}[Approximate Group Structure]
    \label{rem:gen-approx-groups}
    \Cref{ass:gen-approx-r} allows for ``approximate'' group structure. For example, in the fixed-effect model of \Cref{ex:fixed-effects}, teachers with the same training background may have similar, but not exactly identical, effects on their students' test scores. Write teacher \(j\)'s value-added coefficient as
    \[
        \beta_j = \beta_j^\circ + a_j,
    \]
    where the collection \(\{\beta_j^\circ\}_{j=1}^J\) satisfies \Cref{ass:gen-wellsep}.
    For each student \(i\in\calI_j\), we can then take \(\beta(W_i)=\beta_j^\circ\) and \(r_i=a_j\) in \eqref{eq:model}. In this case, \Cref{ass:gen-approx-r} holds if \(\max_{j\leq J}|a_j|\lesssim n^{-1/2}+J/n\).
\end{remark}

\subsection{Main Results}

We now present our two main results. Our first result shows that the rate of convergence of our proposed estimator adapts to the presence of underlying group structure.
\begin{theorem}[Adaptivity to Group Structure]
    \label{thm:gen-adaptivity}
    Suppose \Cref{ass:gen-basic,ass:gen-wellsep,ass:gen-approx-r} hold,
    \(d\to\infty\) with \(\log J \lesssim d\), and \(Jd^2/n\to0\). Then we have
    \begin{equation}
        \label{eq:gen-adaptivity-rate}
        \sum_{j=1}^J \|\check\beta_j-\beta_j\|^2
        =
        O_p\!\left(
            d\left\{
                \frac{J}{n}
                +
                \frac{J^3}{n^2}
            \right\}
        \right).
    \end{equation}
\end{theorem}

To interpret the rate in \Cref{thm:gen-adaptivity}, suppose for simplicity that \(r_i=0\) and consider an oracle that knows which cells have the same coefficient vector. Such an oracle could estimate \(\beta_j\) by averaging coefficient estimates in the same group, i.e.,
\[
    \hat\beta_j^{\mathrm{or}} \coloneqq \frac{1}{|g(j)|}\sum_{k\in g(j)}\hat\beta_k.
\]
Under \Cref{ass:gen-wellsep}, the aggregate loss of such an estimator is exactly of the order \(dJ/n\), which coincides with the first term in \eqref{eq:gen-adaptivity-rate}. As discussed in \Cref{rem:gaussian} below, in the Gaussian sequence model, in which the preliminary estimates \(\{\hat\beta_j\}_{j=1}^J\) are treated as exactly normally distributed with known variances, we can show that our proposed estimator achieves exactly this oracle rate. In the general model, when \(J^2 \lesssim n\), we can treat as negligible both the estimation error in \(\widehat\Sigma_j\) and the total distributional approximation error from treating the preliminary estimates as Gaussian. In this case, the second term on the right-hand side of \eqref{eq:gen-adaptivity-rate} is of weakly smaller order than the first, and the proposed estimator achieves the oracle rate of convergence.

Even when the number of cells grows faster than \(\sqrt n\), the proposed estimator achieves a substantially faster rate of convergence than the naïve cell-by-cell estimator. Indeed, dividing both sides of \eqref{eq:gen-adaptivity-rate} by the total number of coefficients to be estimated, \(dJ\), we see that, in this regime, the average squared error of the proposed estimator is \(O_p((J/n)^2)\), while that of the naïve estimator is of order \(J/n\).

The proof of \Cref{thm:gen-adaptivity} proceeds in two main steps. In the first, we show that, under \Cref{ass:gen-wellsep}, the debiased exponentially weighted estimator in \eqref{eq:exp_weighted_estimator} achieves the rate of convergence in \eqref{eq:gen-adaptivity-rate}. This argument follows the intuitive discussion in \Cref{sec:estimation}. In the second, we show that the final recombination with the naïve estimator puts nearly all the weight on the debiased exponentially weighted estimator. This second step requires showing that \(\check\alpha \to_p 1\) quickly enough to preserve the rate of convergence of the final estimator.

\begin{remark}[Oracle Rate in the Gaussian Sequence Model]
\label{rem:gaussian}
    In the Gaussian sequence model, the preliminary estimates \(\hat\beta_j\) are independently distributed as \(N(\beta_j, \sigma^2\Sigma_j)\), and \(\Sigma_j\) is known. Under \Cref{ass:gen-wellsep} with \(J\log J/n \to 0\), we can show that
    \[
        \sum_{j=1}^J\|\check\beta_j-\beta_j\|^2=O_p(J/n).
    \]
    Thus, the estimator attains the oracle rate even when \(J\) grows faster than \(\sqrt n\). This result treats the dimension \(d\) as fixed.
\end{remark}

Our second result shows that the final SURE recombination with the naïve estimator in \eqref{eq:final-estimator} protects against the possibility of poor performance under weak or absent group structure.

\begin{theorem}[Weak Domination of the Naïve Estimator]
    \label{thm:gen-weak-domination}
    Suppose \Cref{ass:gen-basic,ass:gen-approx-r} hold,
    \(d \to\infty\) with \(\log J \lesssim d\), and \(J(d^2+\log^4(Jd))/n\to0\). Then we have
    \begin{equation}
        \label{eq:gen-weak-domination}
        \sum_{j=1}^J\|\check\beta_j-\beta_j\|^2
        \le
        \left(1+o_p(1)\right)
        \sum_{j=1}^J\|\hat\beta_j-\beta_j\|^2 .
    \end{equation}
\end{theorem}

Since setting \(\alpha = 0\) in \eqref{eq:beta-alpha} recovers the naïve estimator, \Cref{thm:gen-weak-domination} follows if the SURE criterion in \eqref{eq:SURE} is consistent for the true loss uniformly over \(\alpha \in [0,1]\). Recalling \(r(\alpha) = \sum_j \|\check\beta_j(\alpha) - \beta_j\|^2\), we show that
\[
    \sup_{\alpha\in[0,1]}\frac{|\widehat r(\alpha)-r(\alpha)|}{r(0)}\to_p 0.
\]
In the Gaussian sequence model, we establish this result by using Stein's identity \citep{Stein-1981} to show that \(\E[\widehat r(\alpha)] = \E[r(\alpha)]\) and by using the Gaussian Poincar\'e inequality to show that the SURE criterion concentrates around its expectation. In the general model, we establish approximate versions of both of these tools for sums of independent random vectors. Our approximate version of Stein's identity is based on a leave-one-out replacement argument similar to that used in Stein's proof of the central limit theorem, while our approximate version of the Gaussian Poincar\'e inequality follows from an Efron--Stein argument.

It is worth noting that \Cref{thm:gen-weak-domination} does not require that \(\check\alpha\) converge to zero in the absence of well-defined group structure. There are settings that do not strictly satisfy \Cref{ass:gen-wellsep} in which some level of pooling may still be beneficial. For example, even if the first coefficient is different in every cell, the remaining \(d-1\) coefficients may be the same across cells. The reduction in variance from pooling to estimate these coefficients may more than offset the squared bias in estimating the first.

%% file: sections/simulations.tex
\section{Monte Carlo Simulations}
\label{sec:simulations}

We study the finite-sample performance of the proposed estimator in models with scalar and multivariate parameters of interest across four designs that differ in the extent of group structure. Each of the \(J\in\{40,160\}\) cells contains \(m\in\{40,160\}\) observations on \(d\in\{1,7\}\) outcomes. Each outcome \(Y_{ij\ell}\) is generated according to the fixed-effect model of \Cref{ex:fixed-effects}:\footnote{To write this model in the form \eqref{eq:model}, index by \(k\) the observation corresponding to \((i,j,\ell)\) and set \(Y_k=Y_{ij\ell}\), \(W_k=j\), and \(X_k=e_\ell\), where \(e_\ell\) is the \(\ell\)th standard basis vector in \(\SR^d\). Then \(Y_k=\beta(W_k)'X_k+\eps_k\) with \(\eps_k=\eps_{ij\ell}\). Least squares within each cell gives the vector of \(d\) within-cell sample means, that is, the naïve estimator \(\hat\beta_j\) defined below.}
\[
    Y_{ij\ell}=\beta_{j\ell}+\eps_{ij\ell},\qquad
    i \in [m],\quad j \in [J],\quad \ell \in [d].
\]
The errors \(\eps_{ij\ell}\) are independent across observations, cells, and outcomes. They are standard normal when \(d=1\) and uniformly distributed on \([-\sqrt{3},\sqrt{3}]\) when \(d=7\).

Let \(Y_{ij}\coloneqq(Y_{ij1},\dots,Y_{ijd})'\) and \(\beta_j\coloneqq(\beta_{j1},\dots,\beta_{jd})'\). The naïve estimator of \(\beta_j\) is the vector of sample means \(\hat\beta_j=m^{-1}\sum_{i=1}^m Y_{ij}\). Its covariance matrix is \(I_d/m\), which we estimate by \(m^{-2}\sum_{i=1}^m(Y_{ij}-\hat\beta_j)(Y_{ij}-\hat\beta_j)'\). For a given number of observations per cell \(m\), increasing \(J\) gives us more parameters to estimate without changing the precision of each individual naïve estimate.

For \(d=1\), let \(u_1=1\), and for \(d=7\), let \(u_7\) be the unit vector proportional to \((0.7,0.8,\dots,1.3)'\). In the first two designs, which we call grouped designs, we divide the cells into four groups of equal size. In the first, which we label the ``strong group'' design, the group means are \(-1.5u_d,-0.5u_d,0.5u_d,1.5u_d\). In the second, which we label the ``weak group'' design, the group means are one fifth of these values. In the remaining two designs, all \(J\) means are distinct. In the grid design, we space the \(J\) cell means evenly between \(-1.5u_d\) and \(1.5u_d\). In the i.i.d.\ design, we draw each coordinate \(\beta_{j\ell}\) independently from a uniform distribution on \([-1.5/\sqrt d,1.5/\sqrt d]\). We then hold the coefficients fixed across replications and values of \(m\).

We compare our proposed estimator with the naïve estimator \(\hat\beta_j\), a \(k\)-means clustering estimator for which \(k\) is chosen by cross-validation, and the NPMLE-EB estimator of \citet{JiangZhang-2009}, which has been shown to adapt to well-separated group structure by \citet{SahaGuntuboyina-2020} and \citet{SoloffGuntuboyinaSen-2025}. To implement NPMLE-EB when \(d=7\), we use the exemplar+ approximation of \citet{SoloffGuntuboyinaSen-2025} for a computationally tractable estimate of the prior mixing distribution. In both the simulations and the empirical applications, we choose \(\gamma\) by SURE as described in the Appendix. In the strong and weak group designs, we also compare the performance of these estimators with that of an oracle estimator that knows the group structure ahead of time and pools the preliminary estimates accordingly.

\begin{figure}[htbp]
    \centering
    \includegraphics[width=\linewidth]{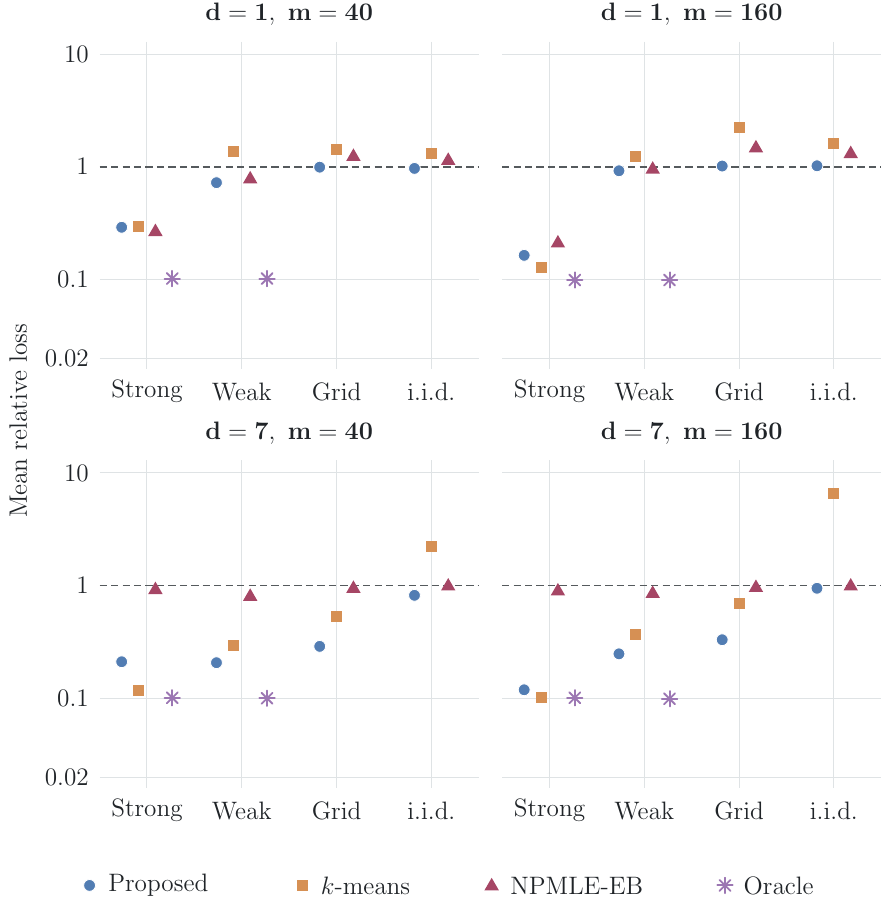}
    \caption{Mean relative loss with \(J=40\) cells. The dashed line corresponds to the naïve estimator. The vertical scale is logarithmic.}
    \label{fig:mc-loss-40}
\end{figure}

\begin{figure}[htbp]
    \centering
    \includegraphics[width=\linewidth]{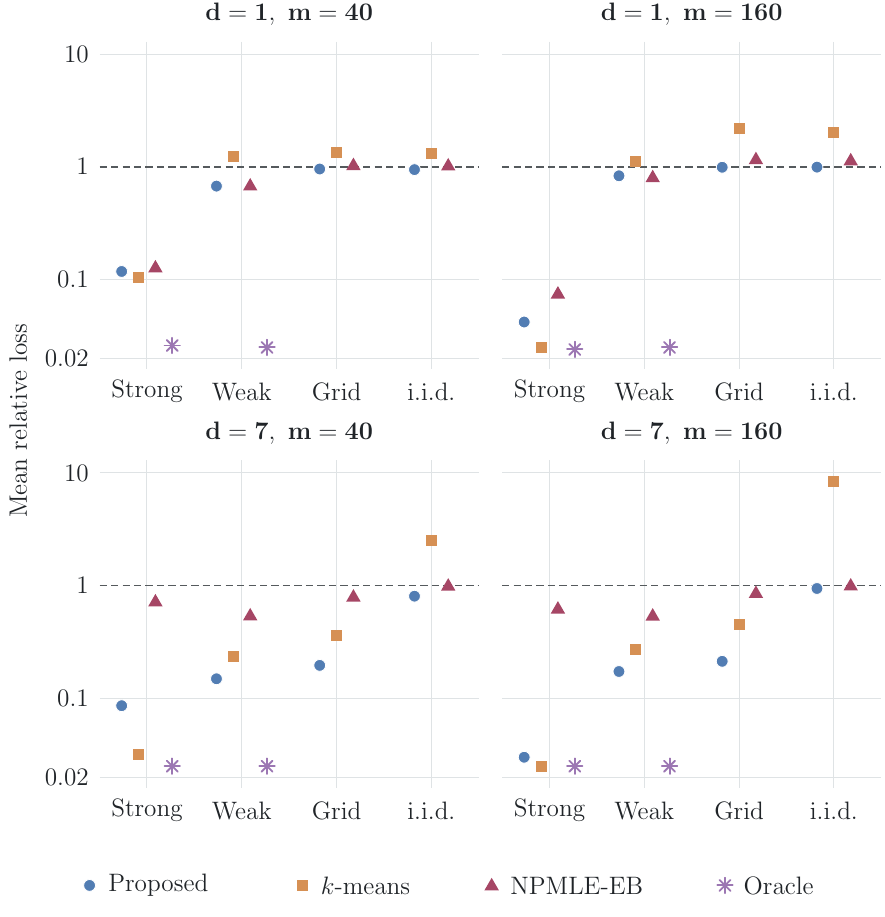}
    \caption{Mean relative loss with \(J=160\) cells. The designs and scale are as in \Cref{fig:mc-loss-40}.}
    \label{fig:mc-loss-160}
\end{figure}

\Cref{fig:mc-loss-40,fig:mc-loss-160} report the aggregate quadratic loss relative to that of the naïve estimator, \(\mathcal L(b)/\mathcal L(\hat\beta)\), averaged over 1,000 replications for each estimator \(b\).

In the scalar design with well-separated groups, the proposed estimator, \(k\)-means clustering, and the NPMLE-EB estimator perform nearly as well as the oracle of \Cref{sec:theory-general}, reflecting the discussion in the introduction and \Cref{sec:theory-general}. In the multivariate design, the proposed estimator and \(k\)-means retain near-oracle performance. The NPMLE-EB estimator performs worse, possibly because of the difficulty of estimating a high-dimensional prior distribution. Notably, the NPMLE-EB adaptivity results of \citet{SahaGuntuboyina-2020} and \citet{SoloffGuntuboyinaSen-2025} treat the dimension \(d\) as fixed.

In designs with weak group structure, all the feasible estimators we consider do notably worse than the oracle estimator. However, the proposed estimator and NPMLE-EB can still offer substantial gains over the naïve estimator in some of these designs, and neither performs worse than the naïve estimator under weak group structure. For example, in all weak group designs with \(d = 7\), the proposed estimator incurs less than one quarter of the naïve estimator's average loss. By comparison, \(k\)-means can perform substantially worse than the naïve estimator under weak group structure. With \(d=1\) and \(J=m=40\), for instance, the loss of \(k\)-means is on average 37 percent higher than that of the naïve estimator, while that of the proposed estimator is 28 percent lower.

When all the means are distinct, NPMLE-EB can also perform worse than the naïve estimator. With \(d=1\), \(J=40\), and \(m=160\), the loss of NPMLE-EB exceeds that of the naïve estimator by 49 percent on average in the grid design and 32 percent in the i.i.d.\ design. When group structure is absent, the discreteness of the estimated prior may lead NPMLE-EB to shrink estimates from cells with different underlying coefficients toward the same support point, introducing bias that more than offsets the reduction in variance.

%% file: sections/empirical.tex
\section{Empirical Applications}
\label{sec:empirical}

\subsection{Quarter of Birth and the Returns to Schooling}
\label{sec:schooling}

In our first application, we consider the problem of estimating a nonparametric first stage in the instrumental variables design of \citet{AK-1991}, who use quarter of birth as a source of exogenous variation in years of schooling. Children born early in the year tend to be older when they enter school and may thus complete fewer grades by the time they can legally drop out. To control for variation in school entry dates and compulsory attendance laws across states and over time, \citet{AK-1991} include separate indicators for state of birth and year of birth. Their 1980 Census sample contains 329,509 men born between 1930 and 1939.\footnote{The data are available from Joshua Angrist's data archive at \url{https://economics.mit.edu/people/faculty/josh-angrist/angrist-data-archive}.}

In their original analysis (Table~VII of \citealt{AK-1991}), the authors interact quarter-of-birth indicators separately with state-of-birth and year-of-birth indicators, explaining that allowing for all three-way interactions was computationally burdensome at the time. Estimating a fully saturated nonparametric regression model also poses a statistical difficulty, as discussed in \Cref{ex:nonparametric-regression}. In our reanalysis, we restrict attention to the 446 state-by-year-of-birth cells with at least 100 men and at least 10 born in each quarter. Even in this restricted sample, some cell-specific coefficients (quarter-of-birth means of schooling) are estimated from as few as 18 observations. \citet{BBMT-2026} show that a nonparametric estimate of the first stage is necessary for the causal interpretability of the second-stage estimand.

To formally describe the model, let \(Y_i\) denote log weekly wages, \(D_i\) years of schooling, \(W_i\) the combination of state and year of birth, and \(X_i\) the vector of four quarter-of-birth indicators. We consider the following model:
\begin{align*}
    Y_i&=\theta D_i+\eta(W_i)+e_i, &\E[e_i\mid X_i,W_i]&=0,\\
    D_i&=\beta(W_i)'X_i+v_i, &\E[v_i\mid X_i,W_i]&=0.
\end{align*}
The naïve first-stage estimates are simply the four sample means of schooling by quarter of birth in each cell. The second-stage wage equation includes state-by-year-of-birth fixed effects \(\eta(W_i)\), which we partial out before running our analysis.

\input{tables/ak-returns}
\begin{table}[htbp]
    \centering
    \caption{Quarter of birth and the estimated return to schooling}
    \label{tab:schooling}
    \begin{tabular*}{\linewidth}{@{\extracolsep{\fill}}lrr@{}}
        \toprule
        First stage & IV estimate & Std. error \\
        \midrule
        \multicolumn{3}{@{}l}{\textit{A. Separate quarter-by-state and quarter-by-year interactions}}\\
        \akbenchmarks
        \addlinespace[4pt]
        \multicolumn{3}{@{}l}{\textit{B. Fully interacted instruments, without age controls}}\\
        \akreturns
        \bottomrule
    \end{tabular*}
    \par\smallskip
    \begin{minipage}{\linewidth}
        All estimates use the same 326,272 men. Panel~B rows differ only in the first-stage estimator---the naïve cell-by-cell estimator, the proposed estimator, NPMLE-EB, and double/debiased machine learning (DDML). The heteroskedasticity-robust standard errors in parentheses assume strong identification.
    \end{minipage}
\end{table}

\Cref{tab:schooling} reports our results. In Panel~A, we reestimate the structural parameter \(\theta\) on our restricted sample, using the parametric first-stage specifications in columns~(2) and~(4) of Table~VII of \citet{AK-1991}. Panel~B uses a fully nonparametric specification of the first stage, omitting age controls because age in quarters and year of birth together determine quarter of birth. We compare the structural parameter estimates resulting from four different nonparametric first-stage estimators: the naïve cell-by-cell estimator, our proposed estimator, an estimator that uses NPMLE-EB to estimate each cell-specific coefficient, and an ensemble machine-learning approach similar to that used by \citet{BBMT-2026}.

First-stage group structure may be plausible in our setting, as different state-year combinations may share school entry dates or other latent features that affect the decision to discontinue schooling. In our restricted sample, the SURE criterion in \eqref{eq:SURE} selects \(\check\alpha=0.666\) for our proposed estimator. Thus, in estimating each \(\beta_j\), we put about two thirds of the weight on the debiased exponentially weighted estimator and the remaining third on the naïve estimator. To see the extent of pooling, consider the estimated difference in schooling between men born in the first and fourth quarters. Averaged across the 446 state-by-year cells, this difference is about \(-0.16\) years for both the naïve and proposed estimators. However, the standard deviation across cells falls from 0.480 years for the naïve estimator to 0.185 years for the proposed estimator. By comparison, the corresponding standard deviations are 0.191 years for NPMLE-EB and 0.227 years for the first specification in Panel~A.

All four estimates in Panel~B are smaller than either estimate in Panel~A. In particular, using our proposed estimator in the first stage yields an estimated return to schooling nearly 20 percent lower than the 0.0951 we obtain with a parametric first-stage estimate (first row of Panel~A). With the naïve first stage, we obtain an estimated return to schooling of 0.0715, nearly identical to the double/debiased machine learning (DDML) estimate of 0.0712. Using our proposed estimator and NPMLE-EB in the first stage increases the estimated return to 0.0774 and 0.0819, respectively.

\subsection{The Oregon Health Insurance Lottery}
\label{sec:oregon}
\input{tables/oregon-numbers}

In the schooling application, we do not know which cells, if any, have the same first-stage coefficients. In our second application, the group structure is known from the design of the Oregon health insurance lottery studied by \citet{FinkelsteinEtAl-2012}.

In 2008, Oregon selected names at random from a waiting list and allowed the households of those selected to apply for Medicaid. Households with two members on the list were thus more likely to be selected than households with one. Conditional on the number of listed members, the probability of selection was the same across households. We retain one adult per household, leaving us with 66,385 observations before imposing a minimum cell size.

\begin{figure}[p]
    \centering
    \includegraphics[width=\linewidth]{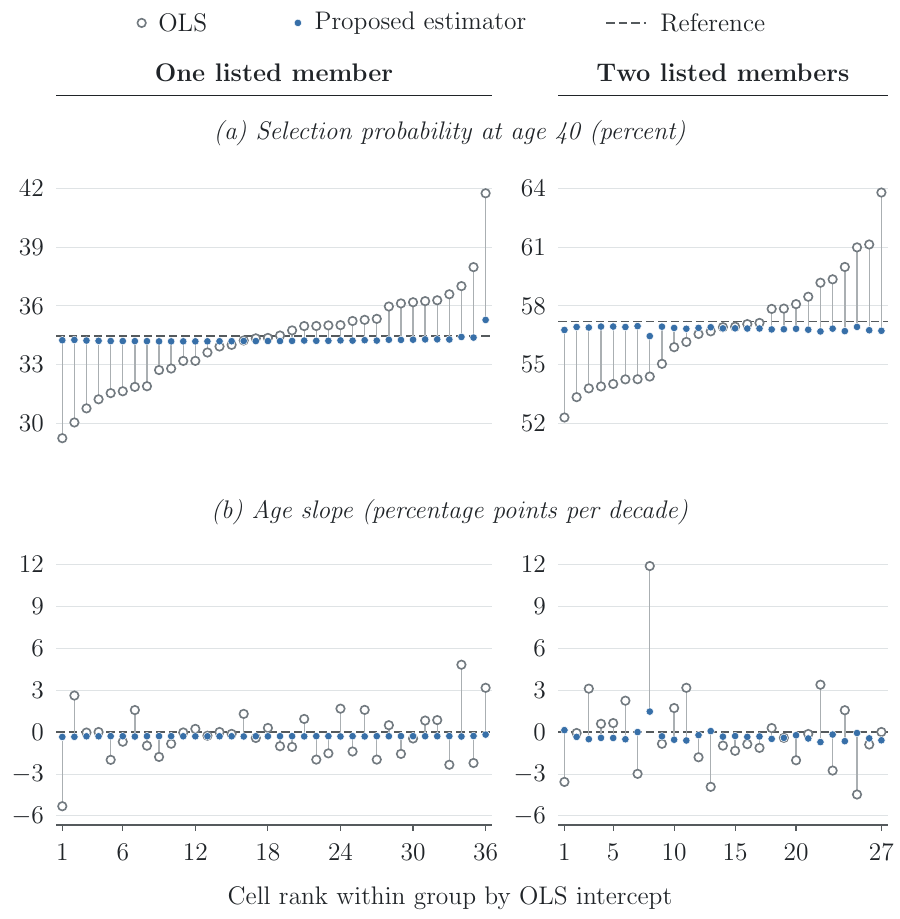}
    \caption{Selection probabilities at age 40 and age slopes. Vertical gray lines connect the OLS and proposed estimates for each cell. Cells are ordered by OLS intercept within groups. The vertical axes of the intercept panels cover different ranges. Dashed lines give the full-sample selection shares and zero slopes.}
    \label{fig:oregon-selective-pooling}
\end{figure}

We let \(W_i\) index combinations of sex, English-language preference, metropolitan location, signup week, and number of listed members. Requiring at least \OregonMinimum{} households per cell leaves \OregonHouseholds{} households in \OregonCells{} cells, \OregonOneCells{} with one listed member and \OregonTwoCells{} with two.\footnote{See \Cref{tab:samples} in the Supplemental Appendix for other cutoffs and a finer partition.}
Letting \(Z_i\) indicate household selection and \(A_i\) denote the adult's age in 2008, we estimate
\[
    Z_i=a(W_i)+b(W_i)(A_i-40)/10+u_i.
\]
The lottery implies that the selection probability at age 40, \(a(W_i)\), takes two distinct values and that \(b(W_i)=0\) in every cell. The proposed estimator uses only the naïve (cell-specific OLS) estimates and their HC1 covariance estimates. It does not use the group assignments.

In this application, SURE selects \(\check\alpha=\OregonAlpha\), putting all the weight on the debiased exponentially weighted estimator. As \Cref{fig:oregon-selective-pooling} shows, pooling substantially reduces the variation in the estimates across cells within each group. For example, the standard deviation of the estimated age slopes falls from \OregonRawSlopeSDOne{} to \OregonProposedSlopeSDOne{} percentage points per decade for households with one listed member and from \OregonRawSlopeSDTwo{} to \OregonProposedSlopeSDTwo{} for households with two. The difference in average intercepts between the two groups is nearly unchanged, falling from \OregonRawGap{} to \OregonProposedGap{} percentage points.

To approximate the aggregate loss in \eqref{eq:aggregate-loss}, we use the full-sample selection shares of 34.5 and 57.2 percent as the true values of the two intercepts and set the true age slope to zero in every cell. The proposed estimator reduces this measure by \OregonReduction{} percent relative to OLS. This comparison is descriptive since the shares are themselves estimates and the fixed number of lottery draws induces some dependence across households.

%% file: tables/ak-returns.tex
\newcommand{\akbenchmarks}{%
Without age controls & 0.0951 & (0.0101) \\
With age and age squared & 0.0928 & (0.0115) \\
}
\newcommand{\akreturns}{%
Naïve & 0.0715 & (0.0051) \\
Proposed & 0.0774 & (0.0058) \\
NPMLE-EB & 0.0819 & (0.0071) \\
DDML & 0.0712 & (0.0052) \\
}

%% file: tables/oregon-numbers.tex
\def\OregonMinimum{100}
\def\OregonCells{63}
\def\OregonHouseholds{65,316}
\def\OregonCoverage{98.4}
\def\OregonOneCells{36}
\def\OregonTwoCells{27}
\def\OregonAlpha{1}
\def\OregonRawGap{22.59}
\def\OregonProposedGap{22.57}
\def\OregonReduction{97.9}
\def\OregonRawSlopeSDOne{1.82}
\def\OregonProposedSlopeSDOne{0.02}
\def\OregonRawSlopeSDTwo{3.18}
\def\OregonProposedSlopeSDTwo{0.41}

%% file: appendix/gaussian-results.tex
\section{The Gaussian Sequence Model}
\label{sec:theory}

We start with the Gaussian sequence model of \Cref{rem:gaussian}. Here \(d\) is fixed and the researcher observes independent estimates \(\hat\beta_j\sim N(\beta_j,\sigma^2\Sigma_j)\), \(j=1,\ldots,J\), with known covariance matrices. We construct the debiased exponentially weighted estimator in \eqref{eq:exp_weighted_estimator}, the SURE criterion in \eqref{eq:SURE}, and hence the final estimator \(\check\beta_j\) in \eqref{eq:final-estimator} by replacing \(\widehat\Sigma_j\) with \(\Sigma_j\) for every \(j\).

\begin{assumption}[Gaussian Sequence Model]
    \label{assm:dgp}
    Suppose the following conditions hold:
    \begin{enumerate}[(i)]
        \item \(d\) is fixed, the coefficients \(\beta_1,\dots,\beta_J\) are nonrandom, and we have
        \begin{equation}
            \label{eq:sequence-model}
            \hat\beta_j=\beta_j+\sigma\xi_j,
            \qquad
            \xi_j\sim N(0,\Sigma_j)
        \end{equation}
        independently across \(j=1,\dots,J\), where \(J\to\infty\) and \(\sigma^2=J/n\to0\);
        \item the known, nonrandom matrices \(\Sigma_j\) are symmetric, and there are fixed constants \(0<\underline\lambda\leq\bar\lambda<\infty\) such that
        \[
            \underline\lambda
            \leq\lambda_{\min}(\Sigma_j)
            \leq\lambda_{\max}(\Sigma_j)
            \leq\bar\lambda
        \]
        for all \(j=1,\dots,J\); and
        \item \(\gamma\) is fixed and satisfies
        \(0<\gamma<\bar\lambda^{-1}\).
    \end{enumerate}
\end{assumption}

\begin{assumption}[Well-Separated Groups]
    \label{assm:well-seperated}
    There are fixed constants \(\delta>0\), \(\bar B<\infty\), and \(G<\infty\) such that the following hold:
    \begin{enumerate}[(i)]
        \item \(\|\beta_k-\beta_\ell\|\geq\delta\) whenever \(\beta_k\neq\beta_\ell\), and \(\max_{j\in[J]}\|\beta_j\|\leq\bar B\);
        \item the number of distinct values in
        \(\{\beta_1,\dots,\beta_J\}\) is at most \(G\); and
        \item for \(g(j) \coloneqq \{k\in[J]:\beta_k=\beta_j\}\),
        \(|g(j)|\asymp J\) uniformly over \(j\).
    \end{enumerate}
\end{assumption}

\begin{theorem}[Adaptivity to Group Structure]
    \label{thm:gaussian-adaptivity}
    Suppose that \Cref{assm:dgp,assm:well-seperated} hold and that
    \[
        \frac{J\log J}{n}\to0.
    \]
    Then we have
    \begin{equation}
        \label{eq:adaptivity-rate}
        \sum_{j=1}^J\|\check\beta_j-\beta_j\|^2
        =O_p\!\left(\frac{J}{n}\right).
    \end{equation}
\end{theorem}

\begin{theorem}[Weak Domination of the Naïve Estimator]
    \label{thm:weak-domination}
    Suppose \Cref{assm:dgp} holds.
    Then we have
    \begin{equation}
        \label{eq:weak-domination}
        \sum_{j=1}^J\|\check\beta_j-\beta_j\|^2
        \leq\{1+o_p(1)\}
        \sum_{j=1}^J\|\hat\beta_j-\beta_j\|^2.
    \end{equation}
\end{theorem}

The proofs of \Cref{thm:gaussian-adaptivity,thm:weak-domination} are in Appendices~\ref{sec:theory-proofs} and~\ref{sec:sure-oracle-proofs}, respectively.

%% file: appendix/main-proofs.tex
\input{appendix/gaussian-notation}
\input{appendix/gaussian-adaptivity}
\input{appendix/gaussian-sure}
\input{appendix/gaussian-tools}
\input{appendix/gaussian-derivatives}

%% file: appendix/gaussian-notation.tex
\section{Pooling and SURE in the Gaussian Sequence Model}
\label{sec:proof-notation}

\paragraph{Conventions.}
Constants \(c,C>0\) and those implicit in \(\lesssim\) may change from line to line. They depend only on the fixed constants in the assumptions and not on \(j\), \(J\), \(n\), the coefficients, or the preliminary estimates. Either side of \(\lesssim\) may be random. The threshold above which \(n\) is sufficiently large may depend on the sequences in the hypotheses. Since \(J\to\infty\), we take \(J\ge3\), so \(\log J\ge1\).

We write \(\hat\beta\), \(\tilde\beta\), \(\check\beta\), and \(\beta\) for the \(Jd\)-vectors that stack the corresponding cell-level vectors. In Appendix~\ref{sec:general-notation}, we apply the pooling and SURE identities to the regression model.

\paragraph{The Debiased Exponentially Weighted Estimator.}
With \(\Sigma_k\) in place of \(\widehat\Sigma_k\) in \eqref{eq:omega-def}--\eqref{eq:exp_weighted_estimator}, we write
\begin{gather}
    \Omega_k=\gamma(I_d-\gamma\Sigma_k)^{-1},\qquad
    x_{jk}=\frac{(\hat\beta_j-\hat\beta_k)'\Omega_k(\hat\beta_j-\hat\beta_k)}{2\sigma^2},\qquad
    u_{jk}=e^{-x_{jk}},\label{eq:gaussian-kernel}\\
    \omega_{jk}=\frac{u_{jk}}{\sum_\ell u_{j\ell}},\qquad
    \Gamma_j=\gamma\sum_k\omega_{jk}\Sigma_k,\qquad H_j=(I_d-\Gamma_j)^{-1}.
    \label{eq:gaussian-pooling-weights}
\end{gather}
Subtracting \(\hat\beta_j\) from \eqref{eq:exp_weighted_estimator} gives
\begin{equation}
    \tilde\beta_j-\hat\beta_j=H_j\sum_k\omega_{jk}(\hat\beta_k-\hat\beta_j).
    \label{eq:gaussian-pooled-shift}
\end{equation}

\paragraph{Pooling within and across Groups.}
By \Cref{assm:dgp}(i), we have
\begin{equation}
    e_{jk}\coloneqq \hat\beta_k-\beta_j-\gamma\Sigma_k(\hat\beta_j-\beta_j)
    =\beta_k-\beta_j+\sigma(\xi_k-\gamma\Sigma_k\xi_j).
    \label{eq:debiased-errors}
\end{equation}
For \(g(j)=\{k\in[J]:\beta_k=\beta_j\}\), the identities in \eqref{eq:exp_weighted_estimator} and \eqref{eq:debiased-errors} give
\begin{equation}
    \begin{aligned}
        (I_d-\Gamma_j)(\tilde\beta_j-\beta_j)
        &=\sum_k\omega_{jk}(\hat\beta_k-\beta_j)-\Gamma_j(\hat\beta_j-\beta_j)\\
        &=\sum_k\omega_{jk}e_{jk}\\
        &=\sigma\underbrace{\sum_{k\in g(j)}\omega_{jk}(\xi_k-\gamma\Sigma_k\xi_j)}_{A_j}
          +\underbrace{\sum_{k\notin g(j)}\omega_{jk}e_{jk}}_{S_j}.
    \end{aligned}
    \label{eq:pooled-error-split}
\end{equation}
We call \(S_j\) the cross-group residual. With the own-group weights \(\tilde\omega_{jk}\), \(k\in g(j)\), which drop the cells outside \(g(j)\) from the denominator of \(\omega_{jk}\), we have
\[
    \tilde\omega_{jk}\coloneqq\frac{u_{jk}}{\sum_{\ell\in g(j)}u_{j\ell}},
    \qquad
    A_j=\Bigl(\sum_{\ell\in g(j)}\omega_{j\ell}\Bigr)\sum_{k\in g(j)}\tilde\omega_{jk}(\xi_k-\gamma\Sigma_k\xi_j).
\]

Suppose that distinct coefficients are at least \(\delta\) apart, that \(\max_k\|\hat\beta_k-\beta_k\|\le\delta/4\), and that \(\Omega_k\succeq\gamma I_d\) for all \(k\). For \(k\notin g(j)\), we then have
\begin{align*}
    \|\hat\beta_j-\hat\beta_k\|&\ge\|\beta_j-\beta_k\|-\|\hat\beta_j-\beta_j\|-\|\hat\beta_k-\beta_k\|
        \ge\delta/2,\\
    x_{jk}&\ge\gamma\|\hat\beta_j-\hat\beta_k\|^2/(2\sigma^2)\ge\gamma\delta^2/(8\sigma^2).
\end{align*}
Since \(u_{jj}=1\) by \eqref{eq:gaussian-kernel}, the denominator of \(\omega_{jk}\) in \eqref{eq:gaussian-pooling-weights} is at least one. Hence we obtain
\begin{equation}
    \sum_{k\notin g(j)}\omega_{jk}\le\sum_{k\notin g(j)}e^{-x_{jk}}
    \le J\exp\{-\gamma\delta^2/(8\sigma^2)\}.
    \label{eq:separated-weights}
\end{equation}

\paragraph{SURE and Realized Loss.}
With \(P_j=\partial\tilde\beta_j/\partial\hat\beta_j\) and \(r(\alpha)=\sum_j\|\check\beta_j(\alpha)-\beta_j\|^2\) as in \Cref{sec:theory-general}, let
\begin{equation}
    T=\sigma^2\sum_j\tr(\Sigma_j)=\E[r(0)],\qquad
    \mathcal D=\sigma^2\sum_j\tr\{\Sigma_j(P_j-I_d)\},\qquad
    \mathcal C=\langle\tilde\beta-\hat\beta,\hat\beta-\beta\rangle.
    \label{eq:gaussian-sure-terms}
\end{equation}
Thus we have
\begin{equation}
    \mathcal D+T=\sigma^2\sum_j\tr(\Sigma_jP_j).
    \label{eq:gen-trace-term}
\end{equation}
By \eqref{eq:beta-alpha}, the derivative in \eqref{eq:SURE} is \(I_d+\alpha(P_j-I_d)\). Expanding SURE and the loss in \eqref{eq:aggregate-loss} gives
\begin{align}
    \widehat r(\alpha)
    &=\alpha^2\|\tilde\beta-\hat\beta\|^2+2\sigma^2\sum_j\tr\bigl[\Sigma_j\{I_d+\alpha(P_j-I_d)\}\bigr]-T\notag\\
    &=\alpha^2\|\tilde\beta-\hat\beta\|^2+2\alpha\mathcal D+T,\label{eq:sure-quadratic}\\
    r(\alpha)&=\|\alpha(\tilde\beta-\hat\beta)+\hat\beta-\beta\|^2\notag\\
    &=\alpha^2\|\tilde\beta-\hat\beta\|^2+2\alpha\mathcal C+r(0).\notag
\end{align}
Subtracting the expansion of \(r(\alpha)\) from \eqref{eq:sure-quadratic} gives
\begin{equation}
    \widehat r(\alpha)-r(\alpha)
    =2\alpha\underbrace{(\mathcal D-\mathcal C)}_{R_1}+T-r(0).
    \label{eq:sure-loss-difference}
\end{equation}

\paragraph{Weight on the Naïve Estimator.}
If \(\tilde\beta=\hat\beta\), every \(\alpha\in[0,1]\) gives the same estimator. Otherwise, (a) follows by minimizing \eqref{eq:sure-quadratic} over \([0,1]\), and (b) follows since projection onto \([0,1]\) cannot increase the distance to one. Thus we obtain
\begin{equation}
    \begin{aligned}
        \check\alpha&\underset{\text{(a)}}{=}
        \min\{1,\max\{0,\widehat\alpha\}\},\qquad
        \widehat\alpha=-\frac{\mathcal D}{\|\tilde\beta-\hat\beta\|^2},\\
        (1-\check\alpha)\|\tilde\beta-\hat\beta\|^2
        &\underset{\text{(b)}}{\le}|1-\widehat\alpha|\,\|\tilde\beta-\hat\beta\|^2
        =|\mathcal D+\|\tilde\beta-\hat\beta\|^2|.
    \end{aligned}
    \label{eq:sure-projection}
\end{equation}
Since \(\tilde\beta-\hat\beta=(\tilde\beta-\beta)-(\hat\beta-\beta)\) and, by \eqref{eq:final-estimator}, \(\check\beta-\beta=(\tilde\beta-\beta)-(1-\check\alpha)(\tilde\beta-\hat\beta)\), the triangle inequality gives
\begin{equation}
    \begin{aligned}
        \bigl|\,\|\tilde\beta-\hat\beta\|-\sqrt{r(0)}\bigr|&\le\sqrt{r(1)},\\
        \sqrt{r(\check\alpha)}&\le\sqrt{r(1)}+(1-\check\alpha)\|\tilde\beta-\hat\beta\|.
    \end{aligned}
    \label{eq:pooling-loss}
\end{equation}

\paragraph{Covariance Bounds.}
By \Cref{assm:dgp}(ii)--(iii), \Cref{lem:gaussian-tilt} applies to each \(\Sigma_k\), and we have
\begin{equation}
    \begin{gathered}
        0\preceq\gamma\Sigma_k\preceq I_d,
        \qquad
        \lVert I_d-\gamma\Sigma_k\rVert_{\op}\le1,
        \qquad
        \Sigma_k(I_d-\gamma\Sigma_k)\preceq\bar\lambda I_d,\\
        \det(I_d-\gamma\Sigma_k)\ge(1-\gamma\bar\lambda)^d,
        \qquad
        \tr\{\Sigma_k(I_d-\gamma\Sigma_k)^{-1}\}\le\frac{d\bar\lambda}{1-\gamma\bar\lambda},
        \qquad
        k\in[J].
    \end{gathered}
    \label{eq:sigma-facts}
\end{equation}

%% file: appendix/gaussian-adaptivity.tex
\section{Proof of Theorem~\ref{thm:gaussian-adaptivity}}
\label{sec:theory-proofs}
\markboth{Proof of Theorem~\ref*{thm:gaussian-adaptivity}}{}

We start with a preliminary computation. For \(k\in g(j)\), we have \(\beta_k=\beta_j\), so \eqref{eq:gaussian-kernel} and \eqref{eq:debiased-errors} give
\begin{equation}
    e_{jk}=\sigma\underbrace{(\xi_k-\gamma\Sigma_k\xi_j)}_{z_{jk}},
    \qquad
    u_{jk}=\exp\Bigl\{-\frac{(\xi_j-\xi_k)'\Omega_k(\xi_j-\xi_k)}2\Bigr\}.
    \label{eq:within-group-errors}
\end{equation}
For \(k\in g(j)\setminus\{j\}\), \(\xi_k\) is independent of \(\xi_j\). Applying \eqref{eq:tilted-weight-mean} and \eqref{eq:tilted-law} in \Cref{lem:gaussian-tilt} with \(\xi=\xi_k\), \(t=\xi_j\), and \(\Sigma=\Sigma_k\) gives the conditional mean of \(u_{jk}\) and the first two moments of \(\xi_k\) weighted by \(u_{jk}\):
\begin{equation}
    \begin{aligned}
        \E[u_{jk}\mid\xi_j]&=\det(I_d-\gamma\Sigma_k)^{1/2}e^{-\gamma\lVert\xi_j\rVert^2/2},\\
        m_{jk}\coloneqq\frac{\E[u_{jk}\xi_k\mid\xi_j]}{\E[u_{jk}\mid\xi_j]}&=\gamma\Sigma_k\xi_j,\\
        \E[u_{jk}\lVert\xi_k-m_{jk}\rVert^2\mid\xi_j]&=\tr\{\Sigma_k(I_d-\gamma\Sigma_k)\}\E[u_{jk}\mid\xi_j].
    \end{aligned}
    \label{eq:within-group-centering}
\end{equation}
Thus, for \(k\ne j\), \(z_{jk}=\xi_k-m_{jk}\) and \(\E[u_{jk}z_{jk}\mid\xi_j]=0\): the term \(\Gamma_j\hat\beta_j\) in \eqref{eq:exp_weighted_estimator} subtracts from each \(\xi_k\) its mean under the weight \(u_{jk}\). With the own-group weights \(\tilde\omega_{jk}\) of Appendix~\ref{sec:proof-notation}, we define the within-group average
\begin{equation}
    \bar z_j \coloneqq \sum_{k\in g(j)}\tilde\omega_{jk}z_{jk}
    =\frac{\sum_{k\in g(j)}u_{jk}z_{jk}}{\sum_{k\in g(j)}u_{jk}}.
    \label{eq:within-group-average}
\end{equation}

\begin{proof}
The proof has two parts. Steps~1 and~2 use the decomposition in \eqref{eq:error-split} to show that the debiased exponentially weighted estimator satisfies \(r(1)=O_p(J/n)\). Step~3 shows that \(1-\check\alpha=O_p(J^{-1/2})\), so the recombination with the naïve estimator does not slow the rate.

For (a), we premultiply \eqref{eq:pooled-error-split} by \(H_j=(I_d-\Gamma_j)^{-1}\) and write \(A_j\) as the total weight \(\sum_{k\in g(j)}\omega_{jk}\) times \(\bar z_j\) from \eqref{eq:within-group-average}. For (b), we use the bound in \eqref{eq:H-bound} of \Cref{lem:inverse-bound} and \(\sum_{k\in g(j)}\omega_{jk}\le1\). This gives
\begin{equation}
    \begin{aligned}
        \tilde\beta_j-\beta_j
        &\underset{\text{(a)}}{=}H_j\Bigl\{\sigma\bar z_j\sum_{k\in g(j)}\omega_{jk}+S_j\Bigr\},\\
        \|\tilde\beta_j-\beta_j\|
        &\underset{\text{(b)}}{\lesssim}\sigma\|\bar z_j\|+\|S_j\|.
    \end{aligned}
    \label{eq:error-split}
\end{equation}

\emph{Step 1. Bounding the cross-group residual \(S_j\).}
Since \(J\log J/n\to0\), the event \(\mathcal E_n\) defined in \Cref{lem:other-group-weight} satisfies \(\P(\mathcal E_n)\to1\) by that lemma. On \(\mathcal E_n\), the bounds in \eqref{eq:other-group-bounds} and \(\log J+\log(n/J)=o(n/J)\) give
\begin{align}
    \sum_j\|S_j\|^2
    &\le J\max_{j,k}\|e_{jk}\|^2
        \Bigl(\max_j\sum_{k\notin g(j)}\omega_{jk}\Bigr)^2\notag\\
    &\lesssim J^3 e^{-8cn/J}
    =o(J/n).
    \label{eq:gaussian-other-group-loss}
\end{align}

\emph{Step 2. Bounding the within-group average \(\bar z_j\).}
By \Cref{assm:well-seperated}(i), open balls of radius \(\delta/2\) about distinct coefficients are disjoint and lie in the ball of radius \(\bar B+\delta/2\) about zero. We (a) apply \eqref{eq:within-group-second-moment} in \Cref{lem:within-group-ratio}, (b) count each group once, and (c) compare volumes. This gives
\begin{align*}
    \E\Bigl[\sigma^2\sum_j\|\bar z_j\|^2\Bigr]
    &\underset{\text{(a)}}{\lesssim}\sigma^2\sum_j\frac1{|g(j)|}
     \underset{\text{(b)}}{=}\sigma^2\bigl|\{\beta_1,\ldots,\beta_J\}\bigr|\\
    &\underset{\text{(c)}}{\le}\sigma^2(1+2\bar B/\delta)^d\lesssim J/n.
\end{align*}
By Markov's inequality, \(\sigma^2\sum_j\|\bar z_j\|^2=O_p(J/n)\). We square and sum the bound in \eqref{eq:error-split} and apply \eqref{eq:gaussian-other-group-loss} to obtain
\begin{equation}
    r(1)=\sum_{j=1}^J\lVert\tilde\beta_j-\beta_j\rVert^2=O_p(J/n).
    \label{eq:exp-weighted-rate}
\end{equation}

\emph{Step 3. Bounding the weight on the naïve estimator.}
Dividing the first inequality in \eqref{eq:pooling-loss} by \(\sqrt T\) and applying \eqref{eq:naive-rate} in \Cref{lem:naive-loss} and \eqref{eq:exp-weighted-rate} yields
\begin{equation}
    \frac{\|\tilde\beta-\hat\beta\|}{\sqrt T}=\sqrt{\frac{r(0)}T}+O_p(J^{-1/2})\to_p1.
    \label{eq:gaussian-shift-rate}
\end{equation}
For \(\tilde\beta\ne\hat\beta\), we use (a) the projection bound in \eqref{eq:sure-projection} and (b) the definition of \(R_1\) in \eqref{eq:sure-loss-difference} to obtain
\begin{equation}
    \begin{aligned}
        (1-\check\alpha)\|\tilde\beta-\hat\beta\|^2
        &\underset{\text{(a)}}{\le}|\mathcal D+\|\tilde\beta-\hat\beta\|^2|\\
        &\underset{\text{(b)}}{=}|R_1+\langle\tilde\beta-\hat\beta,\tilde\beta-\beta\rangle|\\
        &\le|R_1|+\|\tilde\beta-\hat\beta\|\sqrt{r(1)}.
    \end{aligned}
    \label{eq:recombination-amgm}
\end{equation}
By Chebyshev's inequality and \eqref{eq:gaussian-R1-moments} in \Cref{lem:sure-linear-bound}, \(R_1=O_p(\sigma^2\sqrt J)\). Dividing \eqref{eq:recombination-amgm} by \(\|\tilde\beta-\hat\beta\|^2\) and using \eqref{eq:exp-weighted-rate}, \eqref{eq:gaussian-shift-rate}, and \(T\asymp J\sigma^2\) yields
\begin{equation}
    1-\check\alpha=O_p\left(\frac{\sigma^2\sqrt J}{T}+\frac{\sigma}{\sqrt T}\right)
    =O_p(J^{-1/2}).
    \label{eq:sure-weight-rate}
\end{equation}
Substituting \eqref{eq:exp-weighted-rate}, \eqref{eq:gaussian-shift-rate}, and \eqref{eq:sure-weight-rate} in the second inequality of \eqref{eq:pooling-loss} gives
\[
    \sqrt{r(\check\alpha)}
    =O_p(\sigma+J^{-1/2}\sqrt T)
    =O_p\bigl(\sqrt{J/n}\bigr).
    \qedhere
\]
\end{proof}

\subsection{Supporting Lemmas}
\label{sec:adaptivity-lemmas}

\begin{lemma}[Negligible Weight on Other Groups]
\label{lem:other-group-weight}
Suppose \Cref{assm:dgp} and \Cref{assm:well-seperated}(i) hold. Set \(c=\gamma\delta^2/32\) and define
\[
    \mathcal E_n \coloneqq \Bigl\{\max_k\lVert\hat\beta_k-\beta_k\rVert\le\delta/4\Bigr\}.
\]
Then \(\P(\mathcal E_n^c)\lesssim Je^{-cn/J}\) and, on \(\mathcal E_n\), we have
\begin{equation}
    \max_j\sum_{k\notin g(j)}\omega_{jk}\le Je^{-4cn/J},
    \qquad
    \max_{j,k}\lVert e_{jk}\rVert\le 2\bar B+\delta/2.
    \label{eq:other-group-bounds}
\end{equation}
\end{lemma}

\begin{proof}
\emph{Step 1. Maximum sampling error.}
A union bound, Markov's inequality applied to \(e^{\gamma\|\xi_k\|^2/2}\), and the identity in \eqref{eq:gaussian-exponential-moment} of \Cref{lem:gaussian-tilt} with \eqref{eq:sigma-facts} give
\begin{align*}
    \P(\mathcal E_n^c)
    &\le \sum_k\P\bigl(\|\xi_k\|>\delta/(4\sigma)\bigr)\\
    &\le e^{-cn/J}\sum_k\E[e^{\gamma\lVert\xi_k\rVert^2/2}]
    \le J e^{-cn/J}(1-\gamma\bar\lambda)^{-d/2}.
\end{align*}

\emph{Step 2. Weights across groups.}
By \Cref{assm:well-seperated}(i), distinct coefficients are at least \(\delta\) apart, and \(\Omega_k\succeq\gamma I_d\) by \eqref{eq:Omega-bounds} in \Cref{lem:inverse-bound}. On \(\mathcal E_n\), the bound in \eqref{eq:separated-weights} therefore gives
\[
    \sum_{k\notin g(j)}\omega_{jk}
    \le J\exp\{-\gamma\delta^2/(8\sigma^2)\}=Je^{-4cn/J}.
\]
On \(\mathcal E_n\), for all \(j,k\), \eqref{eq:debiased-errors}, \Cref{assm:well-seperated}(i), and \(\gamma\|\Sigma_k\|_{\op}\le1\) from \eqref{eq:sigma-facts} give
\[
    \|e_{jk}\|\le\|\beta_k-\beta_j\|+(1+\gamma\|\Sigma_k\|_{\op})\delta/4
    \le2\bar B+\delta/2.\qedhere
\]
\end{proof}

\begin{lemma}[Moments of Averages with Independent Weights]
\label{lem:bounded-weight-ratios}
Let \(u_1,\ldots,u_N\) be independent random variables with values in \([0,1]\), and let \(D=\sum_k u_k\) and \(\mu=\E[D]>0\).

\noindent (i) For some absolute constant \(c>0\) and all \(k\), we have
\begin{align}
    \P(D\le\mu/2)&\le\P(D-u_k\le\mu/2)\lesssim e^{-c\mu},\label{eq:bounded-weight-tail}\\
    \E[(1+D)^{-2}]&\lesssim\min\{1,\mu^{-2}\}.\label{eq:bounded-weight-negative}
\end{align}

\noindent (ii) Suppose the pairs \((u_k,z_k)\), with \(z_k\in\mathbb R^p\), are independent across \(k\). Dependence within each pair is unrestricted. Set
\begin{equation}
    V \coloneqq \sum_k\E[u_k\lVert z_k\rVert^2],
    \qquad
    m \coloneqq \frac1\mu\sum_k\E[u_kz_k].
    \label{eq:weighted-moment-definitions}
\end{equation}
Suppose \(V<\infty\). Then, for any fixed \(z_*\in\mathbb R^p\), we have
\begin{equation}
    \E\Bigl[\Bigl\|\frac{z_*+\sum_k u_kz_k}{1+D}-m\Bigr\|^2\Bigr]
    \lesssim\frac{V}{\mu^2}+\frac{\|z_*\|^2}{\mu}.
    \label{eq:bounded-weight-ratio}
\end{equation}
All implied constants are absolute.
\end{lemma}

\begin{proof}
\emph{Step 1. Lower-tail and inverse-moment bounds for \(D\).}
Convexity gives \(2^{-x}\le1-x/2\) for \(0\le x\le1\). Hence we have
\begin{equation}
    \E[2^{-u_\ell}]\le1-\E[u_\ell]/2\le e^{-\E[u_\ell]/2}.
    \label{eq:weight-laplace-bound}
\end{equation}
Let \(c=(1-\log 2)/2>0\). The first inequality in \eqref{eq:bounded-weight-tail} follows from \(D-u_k\le D\). We then use (a) Markov's inequality for \(2^{-(D-u_k)}\) and independence, (b) the bound in \eqref{eq:weight-laplace-bound}, and (c) \(\E[u_k]\le1\) to obtain
\begin{align*}
    \P(D\le\mu/2)
    &\le \P(D-u_k\le\mu/2)
    \underset{\text{(a)}}{\le} 2^{\mu/2}\prod_{\ell\ne k}\E[2^{-u_\ell}]\\
    &\underset{\text{(b)}}{\le} 2^{\mu/2}\exp\{-(\mu-\E[u_k])/2\}
    \underset{\text{(c)}}{\le} e^{1/2}e^{-c\mu}.
\end{align*}
The bound by one in \eqref{eq:bounded-weight-negative} is immediate. For the \(\mu^{-2}\) bound, we (a) split at \(D=\mu/2\) and (b) use \eqref{eq:bounded-weight-tail} and \(\sup_{x>0}x^2e^{-cx}<\infty\) to obtain
\begin{equation}
    \mu^2\E[(1+D)^{-2}]
    \underset{\text{(a)}}{\le}4+\mu^2\P(D\le\mu/2)
    \underset{\text{(b)}}{\lesssim}1.
    \label{eq:denominator-facts}
\end{equation}

\emph{Step 2. Centering at \(m\).}
Let \(S=\sum_k u_k(z_k-m)\). By the definition of \(m\) in \eqref{eq:weighted-moment-definitions}, we have
\begin{equation}
    \E[S]=0,\qquad
    \sum_k\E[u_k\|z_k-m\|^2]=V-\mu\|m\|^2.
    \label{eq:weighted-centering}
\end{equation}
We use (a) independence and \(\E[S]=0\) and (b) \(u_k^2\le u_k\) and \eqref{eq:weighted-centering} to obtain
\begin{align}
    \E[\|S\|^2]
    &\underset{\text{(a)}}{=}\sum_k\Bigl(\E[u_k^2\|z_k-m\|^2]-\|\E[u_k(z_k-m)]\|^2\Bigr)\notag\\
    &\le\sum_k\E[u_k^2\|z_k-m\|^2]
    \underset{\text{(b)}}{\le} V-\mu\|m\|^2\le V.
    \label{eq:weighted-numerator-variance}
\end{align}
For (a), we bound \((1+D)^{-2}\) by \(4/\mu^2\) on \(D>\mu/2\). On \(D\le\mu/2\), the Cauchy--Schwarz inequality gives \(\|S\|^2\le D\sum_k u_k\|z_k-m\|^2\), and we use \(D/(1+D)^2\le1\). For (b), we apply \eqref{eq:weighted-numerator-variance} and enlarge the event to \(D-u_k\le\mu/2\), which is independent of \((u_k,z_k)\). For (c), we use \eqref{eq:bounded-weight-tail} and \eqref{eq:weighted-centering}. This yields
\begin{align}
    \E\Bigl[\frac{\|S\|^2}{(1+D)^2}\Bigr]
    &\underset{\text{(a)}}{\le}\frac{4\E[\|S\|^2]}{\mu^2}
       +\sum_k\E[\ind\{D\le\mu/2\}u_k\|z_k-m\|^2]\notag\\
    &\underset{\text{(b)}}{\le}\frac{4V}{\mu^2}
       +\sum_k\P(D-u_k\le\mu/2)\E[u_k\|z_k-m\|^2]\notag\\
    &\underset{\text{(c)}}{\lesssim}V(\mu^{-2}+e^{-c\mu})\lesssim V/\mu^2.
    \label{eq:weighted-centered-ratio}
\end{align}

\emph{Step 3. Adding \(z_*\) to the numerator.}
We use \eqref{eq:weighted-centered-ratio} to bound the contribution of \(S\), and \eqref{eq:bounded-weight-negative} with \(\min\{1,\mu^{-2}\}\le\mu^{-1}\) to bound that of \(z_*-m\). The final inequality uses \(\mu\|m\|^2\le V\) from \eqref{eq:weighted-centering}. We obtain
\begin{align*}
    \E\Bigl[\Bigl\|\frac{z_*+\sum_k u_kz_k}{1+D}-m\Bigr\|^2\Bigr]
    &=\E\Bigl[\frac{\|S+z_*-m\|^2}{(1+D)^2}\Bigr]\\
    &\lesssim\frac{V}{\mu^2}+\frac{\|z_*\|^2+\|m\|^2}{\mu}
    \lesssim\frac{V}{\mu^2}+\frac{\|z_*\|^2}{\mu}.\qedhere
\end{align*}
\end{proof}

\begin{lemma}[Second Moment of the Within-Group Average]
\label{lem:within-group-ratio}
Under \Cref{assm:dgp}, for every \(j\), the average in \eqref{eq:within-group-average} satisfies
\begin{equation}
    \E[\|\bar z_j\|^2]\lesssim\frac1{|g(j)|}.
    \label{eq:within-group-second-moment}
\end{equation}
\end{lemma}

\begin{proof}
If \(g(j)=\{j\}\), then \eqref{eq:within-group-errors}, \eqref{eq:within-group-average}, and \eqref{eq:sigma-facts} give
\[
    \E[\|\bar z_j\|^2]=\E[\|(I_d-\gamma\Sigma_j)\xi_j\|^2]
    \le\tr(\Sigma_j)\le d\bar\lambda.
\]

\emph{Step 1. Moments conditional on \(\xi_j\).}
Now let \(|g(j)|\ge2\). Below, every sum over \(k\) runs over \(k\in g(j)\setminus\{j\}\). Given \(\xi_j\), the pairs \((u_{jk},z_{jk})\) in \eqref{eq:within-group-errors} are independent across \(k\), and \eqref{eq:within-group-centering} gives the conditional moments of \(z_{jk}=\xi_k-m_{jk}\) weighted by \(u_{jk}\). Since \(|g(j)|-1\ge |g(j)|/2\), the bounds in \eqref{eq:sigma-facts} then give
\begin{equation}
    \underbrace{\sum_k\E[u_{jk}\mid\xi_j]}_{\mu}\gtrsim |g(j)|e^{-\gamma\lVert\xi_j\rVert^2/2},
    \qquad
    \sum_k\E[u_{jk}\lVert z_{jk}\rVert^2\mid\xi_j]\lesssim\mu.
    \label{eq:within-group-conditional-bounds}
\end{equation}

\emph{Step 2. Second moment of \(\bar z_j\).}
The first equality uses \(u_{jj}=1\). Step (a) applies \eqref{eq:bounded-weight-ratio} in \Cref{lem:bounded-weight-ratios}(ii) conditionally on \(\xi_j\), with \(z_*=z_{jj}\) and with \(m=0\) since \(\E[u_{jk}z_{jk}\mid\xi_j]=0\). For (b), we use \eqref{eq:within-group-conditional-bounds} and \(\|I_d-\gamma\Sigma_j\|_{\op}\le1\) from \eqref{eq:sigma-facts}. This gives
\begin{align*}
    \E[\|\bar z_j\|^2\mid\xi_j]
    &=\E\Bigl[\Bigl\|\frac{z_{jj}+\sum_k u_{jk}z_{jk}}{1+\sum_k u_{jk}}\Bigr\|^2\Bigm|\xi_j\Bigr]\\
    &\underset{\text{(a)}}{\lesssim}\frac{\sum_k\E[u_{jk}\|z_{jk}\|^2\mid\xi_j]}{\mu^2}
            +\frac{\|(I_d-\gamma\Sigma_j)\xi_j\|^2}{\mu}\\
    &\underset{\text{(b)}}{\lesssim}\frac{1+\|\xi_j\|^2}{\mu}.
\end{align*}
Taking expectations, we use (a) the lower bound on \(\mu\) in \eqref{eq:within-group-conditional-bounds}, (b) the identities in \eqref{eq:gaussian-exponential-moment} and \eqref{eq:gaussian-weighted-second-moment} in \Cref{lem:gaussian-tilt} with \eqref{eq:sigma-facts}, and (c) fixed \(d\) and \(\gamma\bar\lambda<1\) to obtain
\begin{align*}
    \E[\|\bar z_j\|^2]
    &\underset{\text{(a)}}{\lesssim} |g(j)|^{-1}\E\bigl[(1+\|\xi_j\|^2)e^{\gamma\|\xi_j\|^2/2}\bigr]\\
    &\underset{\text{(b)}}{\lesssim} |g(j)|^{-1}(1-\gamma\bar\lambda)^{-d/2}
        \left(1+\frac{d\bar\lambda}{1-\gamma\bar\lambda}\right)
    \underset{\text{(c)}}{\lesssim} |g(j)|^{-1}.\qedhere
\end{align*}
\end{proof}

The following lemma is not needed for the proof of \Cref{thm:gaussian-adaptivity}. It shows that the rate \(J/n\) in that theorem is the oracle rate. For comparison with the equally weighted oracle \(\hat\beta_j^{\mathrm{or}}\) in \Cref{sec:theory-general}, we define the precision-weighted oracle
\[
    \hat\beta_j^{\mathrm{pw}} \coloneqq Q_j^{-1}\sum_{k\in g(j)}\Sigma_k^{-1}\hat\beta_k,
    \qquad
    Q_j \coloneqq \sum_{k\in g(j)}\Sigma_k^{-1}.
\]

\begin{lemma}[Size of the Oracle Risk]
\label{lem:oracle-risk}
Under \Cref{assm:dgp}(i)--(ii), we have
\begin{equation}
    \sum_j\E[\|\hat\beta_j^{\mathrm{pw}}-\beta_j\|^2]
    =\sigma^2\sum_j\tr(Q_j^{-1})
    \asymp d\sigma^2\bigl|\{\beta_1,\ldots,\beta_J\}\bigr|.
    \label{eq:oracle-rate}
\end{equation}
The equally weighted oracle has the same rate. If the number of groups is bounded, both risks are of order \(J/n\).
\end{lemma}

\begin{proof}
\emph{Step 1. Covariance matrices of the oracles.}
Both oracles are unbiased. Independence of the estimates \(\hat\beta_k\), \(k\in g(j)\), gives
\begin{align}
    \Var(\hat\beta_j^{\mathrm{pw}})
    &=\sigma^2Q_j^{-1}\Bigl(\sum_{k\in g(j)}\Sigma_k^{-1}\Bigr)Q_j^{-1}
      =\sigma^2Q_j^{-1},\label{eq:precision-oracle-variance}\\
    \Var(\hat\beta_j^{\mathrm{or}})
    &=\frac{\sigma^2}{|g(j)|^2}\sum_{k\in g(j)}\Sigma_k.
    \label{eq:equal-oracle-variance}
\end{align}

\emph{Step 2. Aggregate risk.}
By \Cref{assm:dgp}(ii), the covariance matrices in \eqref{eq:precision-oracle-variance} and \eqref{eq:equal-oracle-variance} have eigenvalues in \([\sigma^2\underline\lambda/|g(j)|,\sigma^2\bar\lambda/|g(j)|]\). Because both oracles are unbiased, the risk in cell \(j\) equals the trace of the corresponding covariance matrix and is therefore of order \(d\sigma^2/|g(j)|\). Summing over \(j\) and counting each group once gives the common rate
\[
    d\sigma^2\sum_j|g(j)|^{-1}=d\sigma^2\bigl|\{\beta_1,\ldots,\beta_J\}\bigr|.
\]
With a bounded number of groups, the rate in \eqref{eq:oracle-rate} is of order \(J/n\) since \(d\) is fixed and \(\sigma^2=J/n\).
\end{proof}

%% file: appendix/gaussian-sure.tex
\section{Uniform Consistency of SURE and Proof of Theorem~\ref{thm:weak-domination}}
\markboth{Uniform Consistency of SURE}{}
\label{sec:sure-oracle-proofs}

\begin{prop}[Uniform Consistency of SURE]
\label{prop:sure-oracle}
Suppose \Cref{assm:dgp} holds.

\noindent (i) For each fixed \(\alpha\in[0,1]\), SURE is unbiased for the aggregate quadratic risk:
\[
    \E[\widehat r(\alpha)]=\E[r(\alpha)].
\]
\noindent (ii) The error of SURE in approximating the realized loss satisfies
\begin{equation}
    \E\Bigl[\sup_{\alpha\in[0,1]}\lvert\widehat r(\alpha)-r(\alpha)\rvert\Bigr]
    \lesssim\sigma^2\sqrt J=\frac{J^{3/2}}{n}.
    \label{eq:sure-uniform-error}
\end{equation}
\noindent (iii) The loss at the selected weight satisfies
\begin{equation}
    r(\check\alpha)\le\inf_{\alpha\in[0,1]}r(\alpha)+O_p\Bigl(\frac{J^{3/2}}{n}\Bigr).
    \label{eq:sure-oracle-bound}
\end{equation}
\end{prop}

\begin{proof}[Proof of \Cref{prop:sure-oracle}]
By \eqref{eq:sure-loss-difference}, for every \(\alpha\in[0,1]\) we have
\begin{equation}
    \lvert\widehat r(\alpha)-r(\alpha)\rvert
    \le2\lvert\mathcal D-\mathcal C\rvert+\lvert T-r(0)\rvert.
    \label{eq:sure-sup-bound}
\end{equation}
By \eqref{eq:sure-quadratic} and \eqref{eq:shift-jacobian-bound} in \Cref{lem:shift-jacobian}, SURE is bounded for fixed \(n\), so its expectation is finite. Since \(\E[\mathcal D]=\E[\mathcal C]\) by \Cref{lem:sure-linear-bound} and \(\E[r(0)]=T\), taking expectations in \eqref{eq:sure-loss-difference} gives (i). The differences inside the absolute values on the right of \eqref{eq:sure-sup-bound} are therefore centered. The variance bounds in \eqref{eq:sure-variance-bounds} then give (ii):
\[
    \E\Bigl[\sup_{\alpha\in[0,1]}\lvert\widehat r(\alpha)-r(\alpha)\rvert\Bigr]
    \le2\{\Var(\mathcal D)^{1/2}+\Var(\mathcal C)^{1/2}\}+\Var\{r(0)\}^{1/2}
    \lesssim\sigma^2\sqrt J.
\]
For (iii), since \(\check\alpha\) minimizes \eqref{eq:SURE} over \([0,1]\), for every \(\alpha\in[0,1]\) we have
\begin{equation}
    \begin{aligned}
        r(\check\alpha)
        &=\widehat r(\check\alpha)+\{r(\check\alpha)-\widehat r(\check\alpha)\}\\
        &\le\widehat r(\alpha)+\{r(\check\alpha)-\widehat r(\check\alpha)\}\\
        &=r(\alpha)+\{\widehat r(\alpha)-r(\alpha)\}+\{r(\check\alpha)-\widehat r(\check\alpha)\}\\
        &\le r(\alpha)+2\sup_{a\in[0,1]}\lvert\widehat r(a)-r(a)\rvert.
    \end{aligned}
    \label{eq:sure-comparison}
\end{equation}
By part (ii) and Markov's inequality, the supremum is \(O_p(J^{3/2}/n)\). Taking \(\alpha\) to be a minimizer of \(r\) over \([0,1]\) gives (iii).
\end{proof}

\begin{proof}[Proof of \Cref{thm:weak-domination}]
By \Cref{prop:sure-oracle}(iii), \(r(\check\alpha)\le r(0)+O_p(J^{3/2}/n)\). Using \(r(0)/T\to_p1\) and \(T\asymp J^2/n\) from \eqref{eq:naive-rate} in \Cref{lem:naive-loss}, we obtain
\[
    \frac{r(\check\alpha)}{r(0)}
    \le1+\frac{O_p(J^{3/2}/n)}{r(0)}
    =1+O_p(J^{-1/2})=1+o_p(1).\qedhere
\]
\end{proof}

\subsection{Variance Bounds}
\label{sec:sure-lemmas}

\begin{lemma}[Means and Variances of \(\mathcal D\), \(\mathcal C\), and \(r(0)\)]
\label{lem:sure-linear-bound}
Under \Cref{assm:dgp}, the terms in \eqref{eq:gaussian-sure-terms} satisfy \(\E[\mathcal D]=\E[\mathcal C]\) and
\begin{equation}
    \Var(\mathcal D)\lesssim J\sigma^4,\qquad
    \Var(\mathcal C)\lesssim J\sigma^4,\qquad
    \Var\{r(0)\}\lesssim J\sigma^4.
    \label{eq:sure-variance-bounds}
\end{equation}
Consequently, \(R_1=\mathcal D-\mathcal C\) in \eqref{eq:sure-loss-difference} satisfies
\begin{equation}
    \E[R_1]=0,
    \qquad
    \Var(R_1)\lesssim\sigma^4J.
    \label{eq:gaussian-R1-moments}
\end{equation}
\end{lemma}

\begin{proof}
The bound on \(\Var\{r(0)\}\) is in \Cref{lem:naive-loss}, and \eqref{eq:gaussian-R1-moments} follows from \(\E[\mathcal D]=\E[\mathcal C]\) and the first two bounds in \eqref{eq:sure-variance-bounds}. We prove these using Stein's identity and the Gaussian Poincar\'e inequality in \Cref{lem:gaussian-stein}.

\emph{Step 1. Gaussian representation.}
By \Cref{assm:dgp}(i), we can write
\[
    \hat\beta=\beta+\sigma BZ,\qquad
    B=\diag(\Sigma_1^{1/2},\dots,\Sigma_J^{1/2}),\qquad Z\sim N(0,I_{Jd}).
\]
We write \(s=\tilde\beta-\hat\beta\) as in \eqref{eq:pooled-shift} and \(\nabla\) for the gradient with respect to \(\hat\beta\). The full Jacobian \(P=\partial\tilde\beta/\partial\hat\beta\) has diagonal blocks \(P_j\), and \(ds/d\hat\beta=P-I_{Jd}\). For continuously differentiable \(F:(\R^d)^J\to\R\), let \(f(z)=F(\beta+\sigma Bz)\), so that \(\nabla f(Z)=\sigma B\nabla F(\hat\beta)\). Since \(\|B\|_{\op}^2\le\bar\lambda\), \eqref{eq:gaussian-poincare} gives
\begin{equation}
    \Var\{F(\hat\beta)\}\le\sigma^2\bar\lambda\,\E[\|\nabla F(\hat\beta)\|^2].
    \label{eq:poincare-beta}
\end{equation}

\emph{Step 2. Means.}
For \(\hat\beta=\beta+\sigma Bz\), let \(h(z)=\sigma Bs\). By \Cref{lem:gen-weight-derivatives} and \eqref{eq:shift-jacobian-bound} in \Cref{lem:shift-jacobian}, \(h\) is smooth with bounded Jacobian \(Dh=\sigma^2B(P-I_{Jd})B\). Since \(Z'h(Z)=\mathcal C\) and \(\tr\{Dh(Z)\}=\sigma^2\sum_j\tr\{\Sigma_j(P_j-I_d)\}=\mathcal D\), \eqref{eq:stein-identity} gives \(\E[\mathcal C]=\E[\mathcal D]\).

\emph{Step 3. Variance of \(\mathcal D\).}
By \Cref{lem:gen-weight-derivatives}, \(\mathcal D\) is smooth in \(\hat\beta\). Applying \eqref{eq:poincare-beta} and the first bound in \eqref{eq:shift-gradient-bound} in \Cref{lem:shift-jacobian} gives
\[
    \Var(\mathcal D)\le\sigma^2\bar\lambda\,\E[\|\nabla\mathcal D\|^2]\lesssim J\sigma^4.
\]

\emph{Step 4. Variance of \(\mathcal C\).}
Differentiating \(\mathcal C=\langle s,\hat\beta-\beta\rangle\) gives
\begin{equation}
    \nabla\mathcal C=(P-I_{Jd})'(\hat\beta-\beta)+(\tilde\beta-\hat\beta).
    \label{eq:cross-gradient}
\end{equation}
With \(M_{rj}\) as in Appendix~\ref{sec:derivatives}, we use (a) the second bound in \eqref{eq:shift-gradient-bound} with \(t=\hat\beta-\beta=\sigma\xi\) and \eqref{eq:shift-jacobian-bound}, (b) the Cauchy--Schwarz inequality with \(M_{4j}^2\le M_{8j}\) and \(\E[\|\xi_j\|^4]\lesssim1\), and (c) the Cauchy--Schwarz inequality for the sum over \(j\) and \eqref{eq:softmax-column-moment} with \(r=8\) to obtain
\begin{equation}
    \begin{aligned}
        \E[\|\nabla\mathcal C\|^2]
        &\underset{\text{(a)}}{\lesssim}\sigma^2\sum_j\E[M_{4j}\|\xi_j\|^2]+J\sigma^2\\
        &\underset{\text{(b)}}{\lesssim}\sigma^2\sum_j\{\E[M_{8j}]\}^{1/2}+J\sigma^2
          \underset{\text{(c)}}{\lesssim}J\sigma^2.
    \end{aligned}
    \label{eq:cross-gradient-moment}
\end{equation}
Applying \eqref{eq:poincare-beta} with \(F=\mathcal C\) gives \(\Var(\mathcal C)\lesssim J\sigma^4\).
\end{proof}

%% file: appendix/gaussian-tools.tex
\section{Gaussian Identities and Naïve Loss}
\label{sec:gaussian-tools}

\begin{lemma}[Gaussian Tilt and Exponential Moments]
\label{lem:gaussian-tilt}
Let \(\xi\sim N(0,\Sigma)\) with \(\Sigma\succ0\) and \(0<\gamma\lambda_{\max}(\Sigma)<1\). For \(t\in\mathbb R^d\), set
\begin{gather*}
    \Omega \coloneqq \gamma(I_d-\gamma\Sigma)^{-1},
    \qquad
    \Psi \coloneqq \Sigma(I_d-\gamma\Sigma),\\
    u(t) \coloneqq \exp\Bigl\{-\frac{(t-\xi)'\Omega(t-\xi)}2\Bigr\}.
\end{gather*}
Then \(0\prec\Psi\preceq\Sigma\), \(\Omega\succ0\), and \(\Psi\Omega=\gamma\Sigma\).

\noindent (i) The unnormalized weight \(u(t)\) has mean
\begin{equation}
    \E[u(t)]=\det(I_d-\gamma\Sigma)^{1/2}e^{-\gamma\lVert t\rVert^2/2}.
    \label{eq:tilted-weight-mean}
\end{equation}
\noindent (ii) Reweighting the law of \(\xi\) by \(u(t)\) gives a Gaussian law. If \(Y_t\sim N(\gamma\Sigma t,\Psi)\), then for every measurable \(q\) with \(\E[\|q(Y_t)\|]<\infty\), we have
\begin{equation}
    \frac{\E[q(\xi)u(t)]}{\E[u(t)]}=\E[q(Y_t)].
    \label{eq:tilted-law}
\end{equation}
For random \(t\) independent of \(\xi\), the identities in \eqref{eq:tilted-weight-mean} and \eqref{eq:tilted-law} hold conditionally on \(t\) whenever the expectations exist.

\noindent (iii) The exponential moments satisfy
\begin{align}
    \E\bigl[e^{\gamma\lVert\xi\rVert^2/2}\bigr]
    &=\det(I_d-\gamma\Sigma)^{-1/2},\label{eq:gaussian-exponential-moment}\\
    \E\bigl[\lVert\xi\rVert^2e^{\gamma\lVert\xi\rVert^2/2}\bigr]
    &=\det(I_d-\gamma\Sigma)^{-1/2}\tr\{\Sigma(I_d-\gamma\Sigma)^{-1}\}.
    \label{eq:gaussian-weighted-second-moment}
\end{align}
\end{lemma}

\begin{proof}
\emph{Step 1. The weighted Gaussian density.}
The matrix \(I_d-\gamma\Sigma\) commutes with \(\Sigma\) and has eigenvalues in \((0,1]\), so \(0\prec\Psi\preceq\Sigma\) and \(\Omega\succ0\). We also have
\[
    \Psi\Omega=\gamma\Sigma,\qquad
    \Psi^{-1}=\Sigma^{-1}+\Omega,\qquad
    \Omega-\Omega\Psi\Omega=\gamma I_d.
\]
Completing the square gives
\begin{align*}
    x'\Sigma^{-1}x+(t-x)'\Omega(t-x)
    &=(x-\Psi\Omega t)'\Psi^{-1}(x-\Psi\Omega t)
       +t'(\Omega-\Omega\Psi\Omega)t\\
    &=(x-\gamma\Sigma t)'\Psi^{-1}(x-\gamma\Sigma t)+\gamma\|t\|^2.
\end{align*}
For \(q\) as in \eqref{eq:tilted-law}, including \(q=1\), we integrate \(q(x)\) against the \(N(0,\Sigma)\) density multiplied by \(\exp\{-(t-x)'\Omega(t-x)/2\}\). Using \(\det\Psi/\det\Sigma=\det(I_d-\gamma\Sigma)\) to compare the normalizing constants gives
\[
    \E[q(\xi)u(t)]
    =\underbrace{\det(I_d-\gamma\Sigma)^{1/2}e^{-\gamma\|t\|^2/2}}_{\E[u(t)]}\E[q(Y_t)].
\]
For random \(t\) independent of \(\xi\), conditioning on \(t\) gives \eqref{eq:tilted-weight-mean} and \eqref{eq:tilted-law}.

\emph{Step 2. Exponential moments.}
Weighting the density of \(\xi\) by \(e^{\gamma\|x\|^2/2}\) and normalizing gives a centered Gaussian law with precision \(\Sigma^{-1}-\gamma I_d\succ0\). The ratio of normalizing constants gives the mean weight. Under the new law, the mean squared norm equals the trace of the covariance. It follows that
\begin{align*}
    \E[e^{\gamma\|\xi\|^2/2}]
    &=\left(\frac{\det(\Sigma^{-1})}{\det(\Sigma^{-1}-\gamma I_d)}\right)^{1/2}
    =\det(I_d-\gamma\Sigma)^{-1/2},\\
    \frac{\E[\|\xi\|^2e^{\gamma\|\xi\|^2/2}]}{\E[e^{\gamma\|\xi\|^2/2}]}
    &=\tr\{(\Sigma^{-1}-\gamma I_d)^{-1}\}
     =\tr\{\Sigma(I_d-\gamma\Sigma)^{-1}\}.
    \qedhere
\end{align*}
\end{proof}

\begin{lemma}[Stein's Identity and the Gaussian Poincar\'e Inequality]
\label{lem:gaussian-stein}
Let \(Z\sim N(0,I_p)\).

\noindent (i) If \(h:\mathbb R^p\to\mathbb R^p\) is continuously differentiable with bounded Jacobian \(Dh\), then both expectations below are finite, and we have
\begin{equation}
    \E[Z'h(Z)]=\E[\tr\{Dh(Z)\}].
    \label{eq:stein-identity}
\end{equation}
\noindent (ii) If \(f:\mathbb R^p\to\mathbb R\) is continuously differentiable, then we have
\begin{equation}
    \Var(f(Z))\le\E[\lVert\nabla f(Z)\rVert^2].
    \label{eq:gaussian-poincare}
\end{equation}
\end{lemma}

\begin{proof}
For (i), \(h\) is Lipschitz since \(Dh\) is bounded, so both expectations are finite. By Lemma~2 of \citet{Stein-1981}, we have
\[
    \E[Z'h(Z)]=\sum_{i=1}^p\E[Z_i h_i(Z)]
    =\sum_{i=1}^p\E[\partial_i h_i(Z)]
    =\E[\tr\{Dh(Z)\}].
\]
Part (ii) is Theorem~3.20 of \citet{Boucheron-Lugosi-Massart-2013}.
\end{proof}

\begin{lemma}[Concentration of the Naïve Loss]
\label{lem:naive-loss}
Let \(\hat\beta_j=\beta_j+\sigma\xi_j\) with independent, mean-zero errors \(\xi_j\) of covariance \(\Sigma_j\), and let \(r(0)=\sum_j\|\hat\beta_j-\beta_j\|^2\) and \(T=\sigma^2\sum_j\tr(\Sigma_j)\). Suppose
\begin{equation}
    \sum_j\tr(\Sigma_j)\asymp Jd,\qquad
    \sum_j\E[\|\xi_j\|^4]\lesssim Jd^2.
    \label{eq:naive-moment-conditions}
\end{equation}
Then for fixed or growing \(d\), we have
\begin{equation}
    \E[r(0)]=T\asymp Jd\sigma^2,\qquad
    \Var\{r(0)\}\lesssim Jd^2\sigma^4,\qquad
    r(0)=T\{1+O_p(J^{-1/2})\}.
    \label{eq:naive-rate}
\end{equation}
In particular, under \Cref{assm:dgp}(i)--(ii), \(T\asymp J^2/n\), \(\Var\{r(0)\}\lesssim J\sigma^4\), and \(r(0)-T=O_p(\sigma^2\sqrt J)\).
\end{lemma}

\begin{proof}
Since \(r(0)=\sigma^2\sum_j\|\xi_j\|^2\), independence and the fourth-moment bound in \eqref{eq:naive-moment-conditions} give
\begin{align*}
    \E[r(0)]&=\sigma^2\sum_j\tr(\Sigma_j)=T\asymp Jd\sigma^2,\\
    \Var\{r(0)\}&=\sigma^4\sum_j\Var(\|\xi_j\|^2)
       \le\sigma^4\sum_j\E[\|\xi_j\|^4]\\
    &\lesssim Jd^2\sigma^4\asymp T^2/J.
\end{align*}
Chebyshev's inequality gives \eqref{eq:naive-rate}. Under \Cref{assm:dgp}(i)--(ii), the eigenvalue bounds give \(\sum_j\tr(\Sigma_j)\asymp Jd\). Diagonalizing \(\Sigma_j\) gives the Gaussian fourth moment below, so \eqref{eq:naive-moment-conditions} holds and \eqref{eq:naive-rate} applies with fixed \(d\). Thus we obtain
\begin{align*}
    \E[\|\xi_j\|^4]&=\{\tr(\Sigma_j)\}^2+2\tr(\Sigma_j^2)\lesssim d^2,\\
    T&\asymp J\sigma^2=J^2/n,\qquad r(0)-T=O_p(\sigma^2\sqrt J).\qedhere
\end{align*}
\end{proof}

%% file: appendix/gaussian-derivatives.tex
\section{Derivative Calculations for Both Models}
\label{sec:derivatives}

The gradients in the proof of \Cref{lem:sure-linear-bound} require differentiating \(\tilde\beta\) and \(\mathcal D\) with respect to \(\hat\beta\) at fixed \(\Sigma\). In the regression model, we also vary the covariance matrices to bound the effect of estimating \(\Sigma\).

We write \(b=(b_1,\ldots,b_J)\) for the preliminary estimates and \(V=(V_1,\ldots,V_J)\) for the symmetric covariance matrices in units of \(\sigma^2\). Replacing \(\hat\beta\) by \(b\) and \(\widehat\Sigma\) by \(V\) in \eqref{eq:omega-def}--\eqref{eq:exp_weighted_estimator} gives
\begin{equation}
    \Omega_k=\gamma(I_d-\gamma V_k)^{-1},\qquad
    x_{jk}=\frac{(b_j-b_k)'\Omega_k(b_j-b_k)}{2\sigma^2},\qquad
    \Gamma_j=\gamma\sum_k\omega_{jk}V_k.
    \label{eq:pooled-kernel}
\end{equation}
As in \eqref{eq:gaussian-kernel} and \eqref{eq:gaussian-pooling-weights}, \(u_{jk}=e^{-x_{jk}}\), \(\omega_{jk}=u_{jk}/\sum_\ell u_{j\ell}\), and \(H_j=(I_d-\Gamma_j)^{-1}\). We call \(s_j\) the shift and write \eqref{eq:gaussian-pooled-shift} as
\begin{equation}
    s_j(b,V)=\tilde\beta_j(b,V)-b_j=H_j\sum_k\omega_{jk}(b_k-b_j).
    \label{eq:pooled-shift}
\end{equation}
Replacing \((\hat\beta,\Sigma)\) by \((b,V)\) in \eqref{eq:gaussian-sure-terms}--\eqref{eq:sure-loss-difference} gives
\begin{equation}
    P_j=I_d+\frac{\partial s_j}{\partial b_j},\qquad
    \mathcal D=\sigma^2\sum_j\tr\{V_j(P_j-I_d)\},\qquad
    \mathcal C=\langle s,b-\beta\rangle,\qquad
    R_1=\mathcal D-\mathcal C.
    \label{eq:shift-sure-terms}
\end{equation}
We suppress the arguments \((b,V)\) when clear. For a vector function \(f=(f_1,\ldots,f_J)\) of \(b\), the Jacobian \(df/db\) has blocks \(\partial f_j/\partial b_i\). For a scalar function \(F\), \(\nabla_{b_i}F\) denotes its gradient in block \(i\), and \(\nabla_bF\) stacks these blocks.

We hold \(\gamma,\sigma>0\) fixed when differentiating. For the bounds we assume
\begin{equation}
    0\preceq V_k\preceq\lambda_V I_d,\quad k\in[J],
    \qquad \gamma\lambda_V<1.
    \label{eq:covariance-input-range}
\end{equation}
The Gaussian calculation uses \(V=\Sigma\) and \(\lambda_V=\bar\lambda\). In the regression model, \(V\) ranges over the set \(\mathcal N^J\) of Appendix~\ref{sec:general-notation}, which contains the segment from \(\Sigma\) to \(\widehat\Sigma\) on \(\mathcal E_\Sigma\), and \(\lambda_V=2\bar\lambda\). Except in \Cref{lem:shift-jacobian} and its proof, the implicit constants depend only on \(\gamma\lambda_V\) and are bounded uniformly when \(\gamma\lambda_V\le1/2\).

\begin{lemma}[Eigenvalue Bounds for \(\Omega_k\), \(\Gamma_j\), and \(H_j\)]
\label{lem:inverse-bound}
For all \(j,k\in[J]\), we have
\begin{gather}
    \gamma I_d\preceq\Omega_k\preceq\frac{\gamma}{1-\gamma\lambda_V}I_d,
    \label{eq:Omega-bounds}\\
    0\preceq\Gamma_j\preceq\gamma\lambda_VI_d,\qquad
    \lVert H_j\rVert_{\op}\le\frac1{1-\gamma\lambda_V}.
    \label{eq:H-bound}
\end{gather}
\end{lemma}

\begin{proof}
By \eqref{eq:covariance-input-range}, averaging \((1-\gamma\lambda_V)I_d\preceq I_d-\gamma V_k\preceq I_d\) gives
\[
    (1-\gamma\lambda_V)I_d\preceq
    \sum_k\omega_{jk}(I_d-\gamma V_k)=I_d-\Gamma_j\preceq I_d.
\]
The display gives the bound on \(\Gamma_j\) in \eqref{eq:H-bound}. Inverting the bounds on \(I_d-\gamma V_k\) and \(I_d-\Gamma_j\) gives \eqref{eq:Omega-bounds} and the bound on \(H_j\).
\end{proof}

\subsection{Changes in the Estimates and Covariance Matrices}

For fixed \(j\), let \(g_{jk}=\sigma^{-2}\Omega_k(b_k-b_j)\). Multiplying \eqref{eq:pooled-shift} by \((\sum_k u_{jk})(I_d-\Gamma_j)\) gives
\begin{equation}
    \sum_k u_{jk}\underbrace{\{b_k-b_j-(I_d-\gamma V_k)s_j\}}_{\theta_k}=0.
    \label{eq:shift-equation}
\end{equation}

\begin{lemma}[Derivatives along a Path and the Jacobian]
\label{lem:gen-weight-derivatives}
For symmetric \(V_k\), the weights \(\omega_{jk}\), the debiased exponentially weighted estimator \(\tilde\beta_j\), and the coefficients in \eqref{eq:sure-quadratic} are smooth in \((b,V)\) wherever the required inverses exist.

\noindent (i) Along any differentiable path of such inputs, with dots denoting derivatives, we have
\begin{align}
    \dot\Omega_k&=\Omega_k\dot V_k\Omega_k,
    \label{eq:gen-Omega-path-deriv}\\
    \dot x_{jk}&=g_{jk}'(\dot b_k-\dot b_j)+\tfrac{\sigma^2}2 g_{jk}'\dot V_k g_{jk},
    \label{eq:gen-exponent-path-deriv}\\
    \dot\omega_{jk}&=-\omega_{jk}\Bigl(\dot x_{jk}-\sum_\ell\omega_{j\ell}\dot x_{j\ell}\Bigr),
    \label{eq:gen-weight-path-identity}\\
    (I_d-\Gamma_j)\dot s_j
    &=\sum_k\omega_{jk}\{\dot b_k-\dot b_j+\gamma\dot V_k s_j-\dot x_{jk}\theta_k\}.
    \label{eq:shift-path}
\end{align}
\noindent (ii) With \(V\) fixed, the Jacobian of \(\tilde\beta_j\) with respect to \(b_j\) is
\begin{align}
    P_j&=I_d-(1-\omega_{jj})H_j+H_j\sum_k\omega_{jk}\theta_k g_{jk}'\notag\\
    &=H_j\Bigl(\omega_{jj}I_d-\Gamma_j+\sum_k\omega_{jk}\theta_k g_{jk}'\Bigr).
    \label{eq:gen-Pj-split}
\end{align}
\end{lemma}

\begin{proof}
\emph{Step 1. Weights.}
Inversion is smooth wherever it is defined, and the weight denominators are positive. Differentiating the identity \(\Omega_k^{-1}=\gamma^{-1}I_d-V_k\), the exponent \(x_{jk}\), and \(\log\omega_{jk}\) gives \eqref{eq:gen-Omega-path-deriv}--\eqref{eq:gen-weight-path-identity}, respectively. In detail, we have
\begin{align*}
    \dot\Omega_k&=-\Omega_k(-\dot V_k)\Omega_k=\Omega_k\dot V_k\Omega_k,\\
    2\sigma^2\dot x_{jk}
    &=2(b_k-b_j)'\Omega_k(\dot b_k-\dot b_j)
       +(b_k-b_j)'\dot\Omega_k(b_k-b_j)\\
    &=2\sigma^2g_{jk}'(\dot b_k-\dot b_j)+\sigma^4g_{jk}'\dot V_k g_{jk},\\
    \frac{\dot\omega_{jk}}{\omega_{jk}}
    &=-\dot x_{jk}+\frac{\sum_\ell u_{j\ell}\dot x_{j\ell}}{\sum_\ell u_{j\ell}}
      =-\dot x_{jk}+\sum_\ell\omega_{j\ell}\dot x_{j\ell}.
\end{align*}

\emph{Step 2. Computing \(\dot s_j\) and \(P_j\).}
By the product rule and \eqref{eq:gen-Omega-path-deriv}, we have
\begin{equation}
    \begin{aligned}
        \dot\theta_k&=\dot b_k-\dot b_j+\gamma\dot V_k s_j-(I_d-\gamma V_k)\dot s_j,\\
        \dot g_{jk}&=\Omega_k\dot V_k g_{jk}+\sigma^{-2}\Omega_k(\dot b_k-\dot b_j).
    \end{aligned}
    \label{eq:shift-path-factors}
\end{equation}
Differentiating \eqref{eq:shift-equation} and dividing by \(\sum_k u_{jk}\) gives
\[
    0=\sum_k\omega_{jk}(\dot\theta_k-\dot x_{jk}\theta_k).
\]
Substituting \(\dot\theta_k\) from \eqref{eq:shift-path-factors} and collecting terms in \(\dot s_j\) gives \eqref{eq:shift-path}. When only \(b_j\) varies with velocity \(v\), \(\dot s_j=(P_j-I_d)v\). By \eqref{eq:gen-exponent-path-deriv}, \(\dot x_{jk}=-g_{jk}'v\) even for \(k=j\), since \(g_{jj}=0\). Substituting into \eqref{eq:shift-path} gives
\[
    (I_d-\Gamma_j)(P_j-I_d)v
    =-(1-\omega_{jj})v+\sum_k\omega_{jk}\theta_k g_{jk}'v.
\]
Multiplying by \(H_j\) and using \(H_j(I_d-\Gamma_j)=I_d\) gives both forms of \eqref{eq:gen-Pj-split}.
\end{proof}

\subsection{Derivatives with Respect to the Preliminary Estimates}

With \(V\) fixed, \(D_i\) denotes differentiation in a unit direction in block \(i\). Repeated derivatives in the same block may be taken in different directions. In the bounds below, we take suprema over unit directions, so that, for example, \(\|D_iD_h s_j\|=\|\partial_{b_i}\partial_{b_h}s_j\|_{\op}\). Let
\[
    \eta=\sqrt\gamma/\sigma,\qquad
    y_{jk}=(1+x_{jk})^{1/2},\qquad
    M_{rj}=\sum_k\omega_{jk}y_{jk}^r,\quad r\ge0.
\]
For \(p,q\ge0\) with \(p+q>0\), Jensen's inequality under the weights \(\omega_{jk}\) gives
\begin{equation}
    M_{pj}M_{qj}\le M_{p+q,j}^{p/(p+q)} M_{p+q,j}^{q/(p+q)}=M_{p+q,j}.
    \label{eq:moment-association}
\end{equation}

\begin{lemma}[Derivatives of the Shift through Third Order]
\label{lem:softmax-derivatives}
For derivatives of \(s_j\) of order \(q\) in \(b_i\) and order \(r-1\) in \(b_j\), with \(r,q\in\{1,2\}\), write
\begin{equation}
    m_{ji}^{(r,q)}=
    \begin{cases}
        M_{r+q,j},&i=j,\\
        \omega_{ji}y_{ji}^{q}(y_{ji}^{r}+M_{rj}),&i\ne j.
    \end{cases}
    \label{eq:derivative-coefficients}
\end{equation}
Then, for every \(i,j,k\), we have
\begin{align}
    \eta\|b_k-b_j\|+\eta^{-1}\|g_{jk}\|&\lesssim\sqrt{x_{jk}},
    &\eta\|s_j\|&\lesssim M_{1j},
    \label{eq:N-bound}\\
    \|D_i s_j\|&\lesssim m_{ji}^{(1,1)},
    &\|D_iD_j s_j\|&\lesssim\eta m_{ji}^{(2,1)},
    \label{eq:s-derivative-bounds}\\
    \|D_i^2 s_j\|&\lesssim\eta m_{ji}^{(1,2)},
    &\|D_i^2D_j s_j\|&\lesssim\eta^2 m_{ji}^{(2,2)}.
    \label{eq:gen-scaled-third}
\end{align}
\end{lemma}

\begin{proof}
\emph{Step 1. Distances and weights.}
We use \eqref{eq:Omega-bounds} in \Cref{lem:inverse-bound} to bound \(\|b_k-b_j\|\) and \(\|g_{jk}\|\). We then apply \eqref{eq:H-bound} to \eqref{eq:pooled-shift} to bound \(\|s_j\|\), and substitute these bounds into the definition of \(\theta_k\) in \eqref{eq:shift-equation} to bound \(\|\theta_k\|\). This gives
\begin{align}
    \eta\|b_k-b_j\|&\le\sqrt{2x_{jk}},
    &\|g_{jk}\|&\lesssim\eta^2\|b_k-b_j\|,\notag\\
    \eta\|s_j\|&\lesssim\sum_k\omega_{jk}\sqrt{2x_{jk}}\lesssim M_{1j},
    &\eta\|\theta_k\|&\lesssim y_{jk}+M_{1j}.
    \label{eq:shift-theta-bound}
\end{align}
The bounds on \(b_k-b_j\), \(g_{jk}\), and \(s_j\) give \eqref{eq:N-bound}. For \(D_i,D_h\) in directions \(v,w\), respectively, differentiating \(x_{jk}\) in \eqref{eq:pooled-kernel} gives
\begin{align*}
    D_i x_{jk}&=(\ind\{i=k\}-\ind\{i=j\})g_{jk}'v,\\
    D_hD_i x_{jk}
    &=\sigma^{-2}(\ind\{i=k\}-\ind\{i=j\})
        (\ind\{h=k\}-\ind\{h=j\})v'\Omega_kw.
\end{align*}
Thus \(|D_i x_{jk}|\lesssim\eta y_{jk}\), \(|D_hD_i x_{jk}|\lesssim\eta^2\), and \(D_\ell D_hD_i x_{jk}=0\). By the chain and product rules, we have
\begin{align*}
    D_i u_{jk}&=-u_{jk}D_i x_{jk},\\
    D_hD_i u_{jk}&=u_{jk}\{(D_h x_{jk})D_i x_{jk}-D_hD_i x_{jk}\},\\
    D_\ell D_hD_i u_{jk}
    &=-(D_hD_i u_{jk})D_\ell x_{jk}
      +u_{jk}\{(D_\ell D_h x_{jk})D_i x_{jk}+(D_h x_{jk})D_\ell D_i x_{jk}\}.
\end{align*}
Since \(y_{jk}\ge1\) and \(u_{jk}\) depends only on \(b_j,b_k\), we have
\begin{equation}
    |D_{h_1}\cdots D_{h_p}u_{jk}|
    \lesssim u_{jk}(\eta y_{jk})^p\ind\{h_1,\ldots,h_p\in\{j,k\}\},
       \qquad p=1,2,3.
    \label{eq:gen-shift-exp-derivs}
\end{equation}

\emph{Step 2. First derivatives.}
When only \(b_i\) varies, both \(D_i(b_k-b_j)\) and \(D_i x_{jk}\) vanish unless \(i\in\{j,k\}\). Applying \eqref{eq:shift-path} in \Cref{lem:gen-weight-derivatives} with the bound on \(\theta_k\) in \eqref{eq:shift-theta-bound} gives
\begin{align}
    \|D_i s_j\|
    &\lesssim\sum_{k:\,i\in\{j,k\}}\omega_{jk}y_{jk}(y_{jk}+M_{1j})\notag\\
    &=\begin{cases}
        M_{2j}+M_{1j}^2,&i=j,\\
        \omega_{ji}y_{ji}(y_{ji}+M_{1j}),&i\ne j.
    \end{cases}\label{eq:shift-first-cases}
\end{align}
Extending the sum in \eqref{eq:shift-first-cases} to all \(k\) gives \(\|D_i s_j\|\lesssim M_{2j}+M_{1j}^2\le2M_{2j}\) by \eqref{eq:moment-association}.

\emph{Step 3. Second derivatives.}
Since the differences \(b_k-b_j\) are linear in \(b\), differentiating the definition of \(\theta_k\) in \eqref{eq:shift-equation} gives
\begin{align}
    D_i\theta_k&=D_i(b_k-b_j)-(I_d-\gamma V_k)D_i s_j,\label{eq:theta-first-derivative}\\
    D_hD_i\theta_k&=-(I_d-\gamma V_k)D_hD_i s_j.
    \label{eq:theta-second-derivative}
\end{align}
For every \(h,i\), differentiating \eqref{eq:shift-equation} twice with the weights unnormalized gives
\begin{equation}
    \begin{aligned}
    \sum_k u_{jk}(I_d-\gamma V_k)D_hD_i s_j
    &=\sum_k (D_hD_i u_{jk})\theta_k\\
    &\quad+\sum_k\{(D_i u_{jk})D_h\theta_k+(D_h u_{jk})D_i\theta_k\}.
    \end{aligned}
    \label{eq:gen-shift-recursion}
\end{equation}
Dividing \eqref{eq:gen-shift-recursion} by \(\sum_k u_{jk}\) gives \(I_d-\Gamma_j=H_j^{-1}\) as the coefficient of \(D_hD_i s_j\). For \(h=i=j\), the bounds from \eqref{eq:shift-first-cases} and \eqref{eq:theta-first-derivative} give \(\|D_j\theta_k\|\le1+\|D_j s_j\|\lesssim M_{2j}\). In (a), we combine this bound with \eqref{eq:H-bound}, \eqref{eq:shift-theta-bound}, and \eqref{eq:gen-shift-exp-derivs}. In (b), we apply \eqref{eq:moment-association}. We obtain
\begin{align}
    \eta^{-1}\|D_j^2 s_j\|
    &\underset{\text{(a)}}{\lesssim} \sum_k\omega_{jk}
       \{y_{jk}^2(y_{jk}+M_{1j})+y_{jk}M_{2j}\}\notag\\
    &=M_{3j}+2M_{1j}M_{2j}\underset{\text{(b)}}{\le}3M_{3j}.
    \label{eq:shift-diagonal-second}
\end{align}

For \(h=i\ne j\), only \(k=i\) contributes on the right of \eqref{eq:gen-shift-recursion} by \eqref{eq:gen-shift-exp-derivs}. Applying \eqref{eq:shift-theta-bound} and the \(i\ne j\) case of \eqref{eq:shift-first-cases} gives
\begin{align}
    \eta^{-1}\|D_i^2 s_j\|
    &\lesssim\omega_{ji}y_{ji}
       \{y_{ji}(y_{ji}+M_{1j})+1+\|D_i s_j\|\}\notag\\
    &\lesssim\omega_{ji}y_{ji}^2(y_{ji}+M_{1j}).
    \label{eq:shift-offdiagonal-second}
\end{align}
For \(h=j\) and \(i\ne j\), the sum in \eqref{eq:gen-shift-recursion} also includes \((D_j u_{jk})D_i\theta_k\) for \(k\ne i\). In (a), we use \eqref{eq:shift-theta-bound}, \eqref{eq:gen-shift-exp-derivs}, and \(\|D_i\theta_k\|\le\|D_i s_j\|\) for \(k\ne i\) by \eqref{eq:theta-first-derivative}. We then use (b) the bound in \eqref{eq:shift-first-cases} and (c) \(M_{1j}^2\le M_{2j}\) to obtain
\begin{align}
    \eta^{-1}\|D_jD_i s_j\|
    &\underset{\text{(a)}}{\lesssim}\omega_{ji}y_{ji}\{y_{ji}(y_{ji}+M_{1j})+M_{2j}\}
       +M_{1j}\|D_i s_j\|\notag\\
    &\underset{\text{(b)}}{\lesssim}\omega_{ji}y_{ji}\{(y_{ji}+M_{1j})^2+M_{2j}\}\notag\\
    &\underset{\text{(c)}}{\lesssim}\omega_{ji}y_{ji}(y_{ji}^2+M_{2j}).
    \label{eq:shift-mixed-second}
\end{align}

\emph{Step 4. Third derivatives.}
In \eqref{eq:gen-shift-recursion} with \(h=i\), let \(D_i,E_i\) denote the two derivatives in block \(i\). They commute because \(s_j\) is smooth by \Cref{lem:gen-weight-derivatives}. Differentiating \eqref{eq:gen-shift-recursion} once more in block \(j\) by the product rule gives
\begin{align}
    \sum_k u_{jk}(I_d-\gamma V_k)D_j E_iD_i s_j
    &=-\sum_k (D_j u_{jk})(I_d-\gamma V_k)E_iD_i s_j\notag\\
    &\quad+\sum_k\{(D_j E_iD_i u_{jk})\theta_k+(E_iD_i u_{jk})D_j\theta_k\}\notag\\
    &\quad+\sum_k\{(D_jD_i u_{jk})E_i\theta_k+(D_i u_{jk})D_j E_i\theta_k\}\notag\\
    &\quad+\sum_k\{(D_j E_i u_{jk})D_i\theta_k+(E_i u_{jk})D_jD_i\theta_k\}.
    \label{eq:shift-third-recursion}
\end{align}
In \eqref{eq:shift-third-recursion}, every \(k\ne j\) may contribute to the first sum on the right. The term with \(k=j\) vanishes because \(u_{jj}=1\). In the last three sums, each summand contains a derivative of \(u_{jk}\) in block \(i\) and vanishes unless \(i\in\{j,k\}\) by \eqref{eq:gen-shift-exp-derivs}. Multiplying by \(H_j/\sum_k u_{jk}\) and taking suprema over directions, we use \(\|D_i\theta_k\|\lesssim M_{2j}\) and \(\|D_jD_i\theta_k\|\le\|D_jD_i s_j\|\) from \eqref{eq:shift-first-cases}--\eqref{eq:theta-second-derivative} together with \eqref{eq:gen-shift-exp-derivs} to obtain
\begin{align}
    \|D_i^2D_j s_j\|
    &\lesssim \eta M_{1j}\|D_i^2s_j\|\notag\\
    &\quad+\sum_{k:\,i\in\{j,k\}}\omega_{jk}
    \bigl\{\eta^3 y_{jk}^3\|\theta_k\|
          +\eta^2 y_{jk}^2 M_{2j}
          +\eta y_{jk}\|D_iD_j s_j\|\bigr\}.
    \label{eq:shift-third-bound}
\end{align}
For \(i=j\) in \eqref{eq:shift-third-bound}, we use (a) the bounds in \eqref{eq:shift-theta-bound} and \eqref{eq:shift-diagonal-second}, and (b) the inequality in \eqref{eq:moment-association} to obtain
\[
    \eta^{-2}\|D_j^3s_j\|
    \underset{\text{(a)}}{\lesssim} M_{4j}+M_{1j}M_{3j}+M_{2j}^2
    \underset{\text{(b)}}{\le}3M_{4j}.
\]
For \(i\ne j\), the sum in \eqref{eq:shift-third-bound} reduces to \(k=i\). In (a), we use \eqref{eq:shift-offdiagonal-second}, \eqref{eq:shift-mixed-second}, and the bound on \(\theta_i\) in \eqref{eq:shift-theta-bound}. In (b), we use \(M_{1j}^2\le M_{2j}\) and \(\omega_{ji}\le1\). This gives
\begin{align*}
    \eta^{-2}\|D_i^2D_j s_j\|
    &\underset{\text{(a)}}{\lesssim}\omega_{ji}y_{ji}^2
       \{(y_{ji}+M_{1j})^2+M_{2j}+\omega_{ji}(y_{ji}^2+M_{2j})\}\\
    &\underset{\text{(b)}}{\lesssim}\omega_{ji}y_{ji}^2(y_{ji}^2+M_{2j}).
    \qedhere
\end{align*}
\end{proof}

\begin{lemma}[Summing Derivative Bounds across Cells]
\label{lem:softmax-moments}
For \(r,q\in\{1,2\}\), \(j\in[J]\), and \(t_1,\ldots,t_J\in\mathbb R\), we have
\begin{align}
    \sum_i m_{ji}^{(r,q)} &\le 3M_{r+q,j},
    \label{eq:derivative-row}\\
    \sum_i\Bigl(\sum_j m_{ji}^{(r,1)}t_j\Bigr)^2
    &\le 2\sum_j M_{r+1,j}^2t_j^2
    +8\Bigl(\max_i\sum_j\omega_{ji}y_{ji}^2\Bigr)\sum_j M_{2r,j}t_j^2.
    \label{eq:derivative-sum}
\end{align}
For \(\mathcal D\) in \eqref{eq:shift-sure-terms}, \(i\in[J]\), and \(q\in\{1,2\}\), we have
\begin{equation}
    \|\partial_{b_i}^q\mathcal D\|_{\op}
    \lesssim\sigma^2d\lambda_V\eta^q\sum_jm_{ji}^{(2,q)}.
    \label{eq:trace-block}
\end{equation}
\end{lemma}

\begin{proof}
\emph{Step 1. Row sums.}
Using \eqref{eq:derivative-coefficients} in \Cref{lem:softmax-derivatives}, we (a) separate \(m_{jj}^{(r,q)}=M_{r+q,j}\) and extend the remaining sum to all \(i\), then (b) apply \eqref{eq:moment-association} to obtain
\begin{align*}
    \sum_i m_{ji}^{(r,q)}
    &\underset{\text{(a)}}{\le} M_{r+q,j}+\sum_i\omega_{ji}y_{ji}^q(y_{ji}^r+M_{rj})\\
    &=2M_{r+q,j}+M_{qj}M_{rj}\underset{\text{(b)}}{\le}3M_{r+q,j}.
\end{align*}

\emph{Step 2. Weighted sums.}
By \eqref{eq:moment-association}, we have
\begin{equation}
    \sum_i\omega_{ji}(y_{ji}^r+M_{rj})^2
    =M_{2r,j}+3M_{rj}^2\le4M_{2r,j}.
    \label{eq:weighted-row-squares}
\end{equation}
For (a), we apply Cauchy--Schwarz to the sum over \(j\ne i\) for each \(i\) and extend both sums to all \(j\). For (b), we replace \(\sum_j\omega_{ji}y_{ji}^2\) by its maximum over \(i\) and apply \eqref{eq:weighted-row-squares} to the remaining sum over \(i\). We obtain
\begin{align*}
    \sum_i\Bigl(\sum_{j\ne i}m_{ji}^{(r,1)}t_j\Bigr)^2
    &\underset{\text{(a)}}{\le}\sum_i\Bigl(\sum_j\omega_{ji}y_{ji}^2\Bigr)
        \sum_j\omega_{ji}(y_{ji}^r+M_{rj})^2t_j^2\\
    &\underset{\text{(b)}}{\le}4\Bigl(\max_i\sum_j\omega_{ji}y_{ji}^2\Bigr)\sum_j M_{2r,j}t_j^2.
\end{align*}
Adding back the diagonal term \(m_{ii}^{(r,1)}t_i=M_{r+1,i}t_i\) inside the square and applying \((x+y)^2\le2x^2+2y^2\) gives \eqref{eq:derivative-sum}.

\emph{Step 3. Derivatives of \(\mathcal D\).}
In \eqref{eq:shift-sure-terms}, \(P_j-I_d=\partial_{b_j}s_j\), so we use (a) \(|\tr(V_j W)|\le d\lambda_V\|W\|_{\op}\) for each choice of unit directions and (b) the bounds in \eqref{eq:s-derivative-bounds}--\eqref{eq:gen-scaled-third} in \Cref{lem:softmax-derivatives} with \(r=2\) to obtain
\begin{align*}
    \|\partial_{b_i}^q\mathcal D\|_{\op}
    &\underset{\text{(a)}}{\le}\sigma^2 d\lambda_V\sum_j\|\partial_{b_i}^q\partial_{b_j}s_j\|_{\op}\\
    &\underset{\text{(b)}}{\lesssim}\sigma^2d\lambda_V\eta^q\sum_jm_{ji}^{(2,q)}.\qedhere
\end{align*}
\end{proof}

\subsection{Bounds for Fixed Dimension}

\begin{lemma}[Aggregate Size of the Shift and Its Derivatives]
\label{lem:shift-jacobian}
Fix \(d,\gamma,\lambda_V\). For each fixed \(r\ge0\), we have
\begin{equation}
    \max_k\sum_j\omega_{jk}y_{jk}^r\lesssim1,
    \qquad \sum_j M_{rj}\lesssim J,
    \label{eq:softmax-column-moment}
\end{equation}
where the constants may depend on \(r\). Consequently, we have
\begin{equation}
    \|s\|^2+|\mathcal D|\lesssim J\sigma^2,\qquad
    \Bigl\lVert\frac{ds}{db}\Bigr\rVert_F^2\lesssim J,
    \label{eq:shift-jacobian-bound}
\end{equation}
where \(\|\cdot\|_F\) is the Frobenius norm. Moreover, for all \(t=(t_1,\ldots,t_J)\in(\R^d)^J\), we have
\begin{equation}
    \|\nabla_b\mathcal D\|^2\lesssim J\sigma^2,\qquad
    \Bigl\lVert\Bigl(\frac{ds}{db}\Bigr)'t\Bigr\rVert^2\lesssim\sum_jM_{4j}\|t_j\|^2.
    \label{eq:shift-gradient-bound}
\end{equation}
\end{lemma}

\begin{proof}
\emph{Step 1. Column sums.}
For fixed \(k\), let \(J_m\) denote the number of estimates in the cube \(b_k+\sigma(m+[0,1)^d)\), \(m\in\mathbb Z^d\). If \(b_j\) lies in cube \(m\), all \(J_m\) estimates are within \(\sigma\sqrt d\) of \(b_j\), and the triangle inequality gives
\[
    \|m\|\le\sigma^{-1}\|b_j-b_k\|+\sqrt d.
\]
To bound the denominator of \(\omega_{jk}\) from below, we keep only the \(J_m\) estimates in cube \(m\). Applying \eqref{eq:Omega-bounds} in \Cref{lem:inverse-bound} to \(x_{j\ell}\) and \(x_{jk}\) gives
\begin{align}
    \sum_\ell e^{-x_{j\ell}}
    &\ge J_m\exp\left\{-\frac{\gamma d}{2(1-\gamma\lambda_V)}\right\},\label{eq:cube-weight-denominator}\\
    x_{jk}&\ge\frac\gamma{2\sigma^2}\|b_j-b_k\|^2
       \ge\frac\gamma2\bigl(\|m\|^2/2-d\bigr).
    \label{eq:cube-exponent-bound}
\end{align}
We use (a) the lower bound in \eqref{eq:cube-weight-denominator} and \((1+x)^{r/2}e^{-x}\lesssim e^{-x/2}\) for \(x\ge0\), and (b) the bound in \eqref{eq:cube-exponent-bound}. In (c), summing over the \(J_m\) estimates in each occupied cube cancels \(J_m^{-1}\). This yields
\begin{align*}
    \omega_{jk}y_{jk}^r
    &\underset{\text{(a)}}{\lesssim} J_m^{-1}e^{-x_{jk}/2}
    \underset{\text{(b)}}{\lesssim} J_m^{-1}e^{-\gamma\|m\|^2/8},\\
    \sum_j\omega_{jk}y_{jk}^r
    &\underset{\text{(c)}}{\lesssim} \sum_{m\in\mathbb Z^d}e^{-\gamma\|m\|^2/8}
    =\left(\sum_{\ell\in\mathbb Z}e^{-\gamma\ell^2/8}\right)^d<\infty.
\end{align*}
Summing the column bound in \eqref{eq:softmax-column-moment} over \(k\) gives \(\sum_j M_{rj}\lesssim J\).

\emph{Step 2. Bounds on \(s\), \(\mathcal D\), and \(ds/db\).}
We use (a) the bound on \(s_j\) in \eqref{eq:N-bound} of \Cref{lem:softmax-derivatives} and \(|\tr(V_jW)|\le d\lambda_V\|W\|_{\op}\), (b) \(M_{1j}^2\le M_{2j}\) and \eqref{eq:s-derivative-bounds} in \Cref{lem:softmax-derivatives} with \(i=j\), and (c) the moment bound in \eqref{eq:softmax-column-moment} with \(r=2\) to obtain
\begin{align*}
    \|s\|^2+|\mathcal D|
    &\underset{\text{(a)}}{\lesssim}\eta^{-2}\sum_j M_{1j}^2
       +\sigma^2d\lambda_V\sum_j\|\partial_{b_j}s_j\|_{\op}\\
    &\underset{\text{(b)}}{\lesssim}\sigma^2\sum_j M_{2j}
       \underset{\text{(c)}}{\lesssim}J\sigma^2.
\end{align*}
For \(ds/db\), we use (a) \(\|W\|_F\le\sqrt d\|W\|_{\op}\) for each block, (b) \eqref{eq:s-derivative-bounds} in \Cref{lem:softmax-derivatives}, (c) \eqref{eq:derivative-row} in \Cref{lem:softmax-moments}, and (d) \(M_{2j}^2\le M_{4j}\) and \eqref{eq:softmax-column-moment} with \(r=4\) to obtain
\begin{align*}
    \Bigl\|\frac{ds}{db}\Bigr\|_F^2
    &\underset{\text{(a)}}{\le}d\sum_{j,i}\|\partial_{b_i}s_j\|_{\op}^2
      \underset{\text{(b)}}{\lesssim}\sum_j\Bigl(\sum_i m_{ji}^{(1,1)}\Bigr)^2
      \underset{\text{(c)}}{\lesssim}\sum_j M_{2j}^2
      \underset{\text{(d)}}{\lesssim}J.
\end{align*}

\emph{Step 3. Bounds on \(\nabla_b\mathcal D\) and \((ds/db)'t\).}
We use (a) the bound \eqref{eq:trace-block} in \Cref{lem:softmax-moments} with \(q=1\) and \(\sigma^4\eta^2=\gamma\sigma^2\), (b) the inequality \eqref{eq:derivative-sum} with \(r=2\) and \(t_j=1\), and (c) \(M_{3j}^2\le M_{6j}\) and \eqref{eq:softmax-column-moment} to obtain
\begin{align*}
    \|\nabla_b\mathcal D\|^2
    &\underset{\text{(a)}}{\lesssim}\sigma^2\sum_i\Bigl(\sum_jm_{ji}^{(2,1)}\Bigr)^2\\
    &\underset{\text{(b)}}{\lesssim}\sigma^2\Bigl\{\sum_jM_{3j}^2
       +\Bigl(\max_i\sum_j\omega_{ji}y_{ji}^2\Bigr)\sum_jM_{4j}\Bigr\}
      \underset{\text{(c)}}{\lesssim}J\sigma^2.
\end{align*}
Block \(i\) of \((ds/db)'t\) is \(\sum_j(\partial_{b_i}s_j)'t_j\). We use (a) the bound \eqref{eq:s-derivative-bounds} in \Cref{lem:softmax-derivatives}, (b) the inequality \eqref{eq:derivative-sum} with \(r=1\) and \(\|t_j\|\) in place of \(t_j\), and (c) the column bound in \eqref{eq:softmax-column-moment} and \(M_{2j}\le M_{2j}^2\le M_{4j}\) to obtain
\begin{align*}
    \Bigl\lVert\Bigl(\frac{ds}{db}\Bigr)'t\Bigr\rVert^2
    &\underset{\text{(a)}}{\lesssim}\sum_i\Bigl(\sum_jm_{ji}^{(1,1)}\|t_j\|\Bigr)^2\\
    &\underset{\text{(b)}}{\lesssim}\sum_jM_{2j}^2\|t_j\|^2
       +\Bigl(\max_i\sum_j\omega_{ji}y_{ji}^2\Bigr)\sum_jM_{2j}\|t_j\|^2
      \underset{\text{(c)}}{\lesssim}\sum_jM_{4j}\|t_j\|^2.\qedhere
\end{align*}
\end{proof}

%% file: appendix/general-proofs.tex
\input{appendix/general-notation}
\input{appendix/general-main-proofs}
\input{appendix/general-support}
\input{appendix/general-perturbation}

%% file: appendix/general-notation.tex
\section{Notation for the General Model}
\label{sec:general-notation}

We condition on the covariates and treat the approximation errors as fixed.

\paragraph{Conventions.}
We follow the conventions of Appendix~\ref{sec:proof-notation} and write \(\|\cdot\|_F\) for the Frobenius norm. The constants are also uniform in \(d\). \Cref{thm:gen-adaptivity,thm:gen-weak-domination} both assume \(d\to\infty\) and \(\log J\lesssim d\). Lemmas that require \(\log J\lesssim d\) (that is, \(\log J\le Cd\) for a fixed \(C\)) state this explicitly. Their implicit constants may then depend on \(C\).

\paragraph{Cell Regressions.}
In cell \(j\), we stack \(X_i'\), \(\eps_i\), and \(r_i\) into \(X_j\), \(\eps_j\), and \(r_j\), respectively. With \(G_j=X_j'X_j\), substituting \eqref{eq:model} into \eqref{eq:naive-estimator} yields
\begin{equation}
    \hat\beta_j
    =\beta_j+\underbrace{G_j^{-1}X_j'\eps_j}_{\sigma\xi_j}
             +\underbrace{G_j^{-1}X_j'r_j}_{a_j}
    =\hat\beta_j^\circ+a_j,\qquad
    \hat\beta_j^\circ\coloneqq\beta_j+\sigma\xi_j.
    \label{eq:gen-cell-regression}
\end{equation}
Here \(\xi_j\) is the scaled sampling error and \(a_j\) is the conditional bias due to approximation error. We also write \(\nu_i\coloneqq\eps_i/\tau_i\) for the standardized regression error.
Stacking the \(a_j\) across cells into \(a\), we have \(\|a\|^2=\sum_j\|a_j\|^2\).

\paragraph{Covariance Matrices.}
Let
\[
    \mathcal N \coloneqq \Bigl\{V\in\R^{d\times d}:V=V',\ \frac{\underline\lambda}2I_d\preceq V\preceq2\bar\lambda I_d\Bigr\}.
\]
By \Cref{ass:gen-basic}(ii), we have \(\Sigma_j\in\mathcal N\). Since \(\gamma=\kappa/d\to0\), we can apply \eqref{eq:Omega-bounds} and \eqref{eq:H-bound} in \Cref{lem:inverse-bound} with \(\lambda_V=2\bar\lambda\) for large \(n\) to obtain
\begin{equation}
    \gamma I_d\preceq\Omega_\ell(V)\preceq2\gamma I_d,
    \qquad
    \lVert H_j(b,V)\rVert_{\op}\lesssim1,
    \qquad
    (b,V)\in(\R^d)^J\times\mathcal N^J,\ j,\ell\in[J].
    \label{eq:gen-range-bounds}
\end{equation}
Let
\begin{equation}
    \Delta_n \coloneqq \max_{j\in[J]}\lVert\widehat\Sigma_j-\Sigma_j\rVert_{\op},
    \qquad
    \mathcal E_\Sigma \coloneqq \Bigl\{\Delta_n\le\frac{\underline\lambda}2\Bigr\}.
    \label{eq:gen-cov-event}
\end{equation}
On \(\mathcal E_\Sigma\) in \eqref{eq:gen-cov-event}, every matrix on the segment from \(\Sigma_j\) to \(\widehat\Sigma_j\) lies in \(\mathcal N\). Indeed, for \(0\le t\le1\), we have
\[
    \tfrac12\underline\lambda I_d\preceq\Sigma_j-\Delta_n I_d
    \preceq\Sigma_j+t(\widehat\Sigma_j-\Sigma_j)
    \preceq\Sigma_j+\Delta_n I_d\preceq2\bar\lambda I_d.
\]

\paragraph{Infeasible and Feasible Estimators.}
A superscript \(\circ\) indicates that the quantities in \eqref{eq:pooled-kernel}--\eqref{eq:shift-sure-terms} are evaluated at \((b,V)=(\hat\beta^\circ,\Sigma)\). Since \(\hat\beta_j^\circ=\beta_j+\sigma\xi_j\) by \eqref{eq:gen-cell-regression}, the decomposition in \eqref{eq:debiased-errors}--\eqref{eq:pooled-error-split} holds without Gaussianity. We write \(e_{jk}=\beta_k-\beta_j+\sigma(\xi_k-\gamma\Sigma_k\xi_j)\) for the quantity in \eqref{eq:debiased-errors} evaluated at \(\hat\beta^\circ\), and \(A_j^\circ\) and \(S_j^\circ\) for the two sums in \eqref{eq:pooled-error-split} with weights \(\omega_{jk}^\circ\). The debiased exponentially weighted estimator and the losses at \(\alpha=0,1\) satisfy
\begin{align*}
    \tilde\beta_j^\circ&=\hat\beta_j^\circ+s_j^\circ,\qquad
    s_j^\circ=s_j(\hat\beta^\circ,\Sigma),\\
    r^\circ(0)&=\sum_j\|\hat\beta_j^\circ-\beta_j\|^2=\sigma^2\sum_j\|\xi_j\|^2,\\
    r^\circ(1)&=\sum_j\|\tilde\beta_j^\circ-\beta_j\|^2.
\end{align*}
Since \(\xi_j\) has mean zero and variance \(\Sigma_j\), we have \(\E[r^\circ(0)]=\sigma^2\sum_j\tr(\Sigma_j)=T\).

For the feasible estimator, we omit the superscript and use \((\hat\beta,\widehat\Sigma)\). On \(\mathcal E_\Sigma\), the bound in \eqref{eq:gen-range-bounds} ensures that \(\widehat\Omega_k\) and \(H_j\) exist for large \(n\). In \eqref{eq:separated-weights}--\eqref{eq:pooling-loss}, we replace \(\Sigma_j\) by \(\widehat\Sigma_j\) and use \(\widehat T=\sigma^2\sum_j\tr(\widehat\Sigma_j)\) in place of \(T\) in the SURE expansion. Elsewhere, \(T\) continues to denote \(\sigma^2\sum_j\tr(\Sigma_j)\). Applying \eqref{eq:sure-loss-difference} to the feasible and infeasible estimators, respectively, yields
\begin{align}
    \widehat r(\alpha)-r(\alpha)&=2\alpha R_1+\widehat T-r(0),\label{eq:gen-sure-loss}\\
    \widehat r^\circ(\alpha)-r^\circ(\alpha)&=2\alpha R_1^\circ+T-r^\circ(0).\label{eq:gen-infeasible-sure-loss}
\end{align}

\paragraph{Rates.}
Let \(\rho_n \coloneqq J^{-1/2}+\sigma\). By \eqref{eq:gen-Rn-scale} below, the rate in \eqref{eq:gen-adaptivity-rate} is of order \(T\rho_n^2\), and we state our bounds in this form. By \Cref{ass:gen-basic}(ii), each Gram matrix is invertible, so \(n_j\ge d\) and we obtain
\begin{equation}
    Jd\le n,
    \qquad
    \sigma\le1,
    \qquad
    \rho_n\lesssim1.
    \label{eq:gen-cell-sizes}
\end{equation}
The within-cell leverages \(X_i'G_j^{-1}X_i\), \(i\in\calI_j\), sum to \(d\), so \Cref{ass:gen-basic}(iii) gives
\[
    d=\sum_{i\in\calI_j}X_i'G_j^{-1}X_i\le n_jh_n\lesssim n_jd\sigma^2.
\]
Thus \(n_j\gtrsim\sigma^{-2}\). For the upper bound, we use the independence of the errors and \Cref{ass:gen-basic}(i)--(ii), specifically (a) \(\Sigma_j\succeq\underline\lambda I_d\), (b) \(\tau_i^2\le\bar\tau^2\), and (c) \(G_j\succeq c_Gn_j I_d\). This gives
\begin{align*}
    \sigma^2\underline\lambda I_d
    &\underset{\text{(a)}}{\preceq}\Var(\hat\beta_j)
    =G_j^{-1}\Bigl(\sum_{i\in\calI_j}\tau_i^2 X_iX_i'\Bigr)G_j^{-1}\\
    &\underset{\text{(b)}}{\preceq}\bar\tau^2G_j^{-1}
    \underset{\text{(c)}}{\preceq}\frac{\bar\tau^2}{c_G n_j}I_d.
\end{align*}
Comparing the two ends of this display gives \(n_j\le\bar\tau^2/(c_G\underline\lambda\sigma^2)\). Combining this upper bound with \(n_j\gtrsim\sigma^{-2}\) yields
\begin{equation}
    n_j\asymp\sigma^{-2}\qquad\text{uniformly in }j.
    \label{eq:gen-cell-count}
\end{equation}
By \Cref{ass:gen-basic}(ii), \(\tr(\Sigma_j)\asymp d\) uniformly in \(j\). Since also \(\sigma^2=J/n\) and \(\rho_n^2\asymp J^{-1}+\sigma^2\), we obtain
\begin{align}
    T&\asymp Jd\sigma^2=\frac{dJ^2}n,
    \label{eq:gen-T-scale}\\
    T\rho_n^2&\asymp Jd\sigma^2(J^{-1}+\sigma^2)
        =d\Bigl(\frac Jn+\frac{J^3}{n^2}\Bigr).
    \label{eq:gen-Rn-scale}
\end{align}
Under the hypotheses of both theorems, \(J\to\infty\) and \(Jd^2/n\to0\), so we have
\begin{equation}
    d\sigma=\Bigl(\frac{Jd^2}n\Bigr)^{1/2}\to0,
    \qquad
    \rho_n\le J^{-1/2}+d\sigma\to0.
    \label{eq:gen-small-noise}
\end{equation}

%% file: appendix/general-main-proofs.tex
\section{Proofs of Theorems~\ref{thm:gen-adaptivity} and~\ref{thm:gen-weak-domination}}
\label{sec:theory-general-proofs}
\markboth{Proofs of Theorems~\ref*{thm:gen-adaptivity} and~\ref*{thm:gen-weak-domination}}{}

\subsection{Proof of Theorem~\ref{thm:gen-adaptivity}}

\begin{proof}
\emph{Step 1. Bounding \(r^\circ(1)\).}
We evaluate \eqref{eq:pooled-error-split} at \((\hat\beta^\circ,\Sigma)\) and premultiply by \(H_j^\circ\). Since \(\|H_j^\circ\|_{\op}\lesssim1\) by \eqref{eq:gen-range-bounds}, taking squared norms and summing over \(j\) yields
\begin{equation}
    r^\circ(1)
    \lesssim\sigma^2\sum_j\|A_j^\circ\|^2+\sum_j\|S_j^\circ\|^2.
    \label{eq:gen-oracle-split}
\end{equation}
For the first sum, \eqref{eq:gen-group-vector-average} in \Cref{lem:gen-within-group-average}(i) bounds \(\E[\|A_j^\circ\|^2]\). Summing over \(j\), using \eqref{eq:gen-Rn-scale}, and applying Markov's inequality yields
\begin{equation}
    \sigma^2\sum_j\E[\|A_j^\circ\|^2]\lesssim Jd\sigma^2(J^{-1}+\sigma^2)\asymp T\rho_n^2,
    \qquad \sigma^2\sum_j\|A_j^\circ\|^2=O_p(T\rho_n^2).
    \label{eq:gen-pooling-within}
\end{equation}
To bound the cross-group residuals \(S_j^\circ\), we first use \(\|\beta_k-\beta_j\|\le2\bar B\sqrt d\) from \Cref{ass:gen-wellsep}(i) in \eqref{eq:debiased-errors}. On the event \(\mathcal E_\xi\) defined in \eqref{eq:gen-xi-max-tail} of \Cref{lem:gen-preliminary-estimates}, applying \eqref{eq:gen-xi-event-bound} to the sampling errors in both cells yields
\begin{equation}
    \max_{j,k}\|e_{jk}\|\lesssim\sqrt d+\sigma\sqrt{d+\log(Jd)}\lesssim\sqrt d.
    \label{eq:gen-pooling-error-max}
\end{equation}
Combining \eqref{eq:gen-pooling-error-max} with \eqref{eq:gen-cross-group-weight-bound} and \eqref{eq:gen-cross-group-negligible} in \Cref{lem:gen-cross-group-weights}, applied with \(C_1=C_\xi\) and \(m=1/2\), we obtain
\begin{align}
    \sum_j\|S_j^\circ\|^2&\lesssim Jd\Bigl(\max_j\sum_{k\notin g(j)}\omega_{jk}^\circ\Bigr)^2\notag\\
    &\le Jd\bigl\{J\exp(-cn/(Jd))\bigr\}^2=o(dJ/n).\label{eq:gen-pooling-outside}
\end{align}
By \eqref{eq:gen-xi-max-tail} in \Cref{lem:gen-preliminary-estimates}, \(\P(\mathcal E_\xi)\to1\), so \eqref{eq:gen-pooling-outside} and \eqref{eq:gen-Rn-scale} give \(\sum_j\|S_j^\circ\|^2=o_p(T\rho_n^2)\). Substituting the bounds from \eqref{eq:gen-pooling-within} and \eqref{eq:gen-pooling-outside} into \eqref{eq:gen-oracle-split} yields
\begin{equation}
    r^\circ(1)=O_p(T\rho_n^2).
    \label{eq:gen-oracle-group-risk}
\end{equation}

\emph{Step 2. Bounding \(\mathcal D^\circ+T\).}
By \eqref{eq:sure-projection}, \(\check\alpha\) is close to one when \(-\mathcal D\) and \(\|\tilde\beta-\hat\beta\|^2\) are both close to \(T\). We start with \(\mathcal D^\circ\). Applying \eqref{eq:gen-oracle-trace-multiplier} in \Cref{lem:gen-oracle-trace-multiplier} and then bounding \(\sqrt{r^\circ(1)/T}\) by \eqref{eq:gen-oracle-group-risk} gives
\begin{equation}
    \frac{\mathcal D^\circ+T}{T}
    =O_p\left(\frac1J+\frac{\rho_n}{d}+\frac1d\sqrt{\frac{r^\circ(1)}{T}}\right)
    =O_p(J^{-1}+\rho_n/d)=O_p(\rho_n).
    \label{eq:gen-infeasible-sure-slope}
\end{equation}

\emph{Step 3. Passing from \((\hat\beta^\circ,\Sigma)\) to \((\hat\beta,\widehat\Sigma)\).}
By \eqref{eq:gen-cov-raw-rate} in \Cref{prop:gen-cov-raw}, \(\P(\mathcal E_\Sigma)\to1\). On this event, the feasible estimator is well defined for large \(n\), and \eqref{eq:gen-cov-approx-groups} in \Cref{prop:gen-cov-approx}(ii) bounds the changes in \(\tilde\beta\) and \(\mathcal D\). Substituting the bounds on \(r^\circ(1)\) in \eqref{eq:gen-oracle-group-risk} and on \(\mathcal D^\circ+T\) in \eqref{eq:gen-infeasible-sure-slope} yields
\begin{equation}
    \begin{aligned}
        \sqrt{r(1)}&\le\sqrt{r^\circ(1)}+\|\tilde\beta-\tilde\beta^\circ\|=O_p(\sqrt T\,\rho_n),\\
        \mathcal D&=\mathcal D^\circ+O_p(T\rho_n)=-T+O_p(T\rho_n).
    \end{aligned}
    \label{eq:gen-feasible-pooling}
\end{equation}
By \eqref{eq:gen-cell-regression}, \(\hat\beta-\hat\beta^\circ=a\). Applying the reverse triangle inequality and using \eqref{eq:gen-feasible-pooling} for \(r(1)\) and \eqref{eq:gen-cov-approx-groups} for \(\|a\|\) yields
\begin{equation}
    \bigl|\,\|\tilde\beta-\hat\beta\|-\sqrt{r^\circ(0)}\,\bigr|
    \le\sqrt{r(1)}+\|a\|=O_p(\sqrt T\,\rho_n).
    \label{eq:gen-distance-comparison}
\end{equation}
By \eqref{eq:gen-Q0-rate} in \Cref{lem:gen-preliminary-estimates}, \(r^\circ(0)=T+O_p(T/\sqrt J)\). Substituting this expansion for \(r^\circ(0)\) into \eqref{eq:gen-distance-comparison} and squaring yields
\begin{equation}
    \|\tilde\beta-\hat\beta\|^2=T+O_p(T\rho_n).
    \label{eq:gen-pooled-distance}
\end{equation}

\emph{Step 4. Loss at the selected weight.}
We apply the projection bound in \eqref{eq:sure-projection} and then bound \(|\mathcal D+T|\) by \eqref{eq:gen-feasible-pooling} and the second absolute value below by \eqref{eq:gen-pooled-distance}. This gives
\begin{align}
    (1-\check\alpha)\|\tilde\beta-\hat\beta\|^2
    &\le|\mathcal D+\|\tilde\beta-\hat\beta\|^2|\notag\\
    &\le|\mathcal D+T|+\bigl|\,\|\tilde\beta-\hat\beta\|^2-T\bigr|=O_p(T\rho_n).\label{eq:gen-weight-projection}
\end{align}
Dividing \eqref{eq:gen-weight-projection} by \(\|\tilde\beta-\hat\beta\|^2=T\{1+o_p(1)\}\) from \eqref{eq:gen-pooled-distance} gives \(1-\check\alpha=O_p(\rho_n)\). Combining this rate with \eqref{eq:gen-pooled-distance} and \eqref{eq:gen-feasible-pooling} in \eqref{eq:pooling-loss} yields
\[
    \sqrt{r(\check\alpha)}\le\sqrt{r(1)}+(1-\check\alpha)\|\tilde\beta-\hat\beta\|=O_p(\sqrt T\,\rho_n).
\]
Squaring and using \eqref{eq:gen-Rn-scale} proves \eqref{eq:gen-adaptivity-rate}.
\end{proof}

\begin{remark}[Slowly Growing Dimension]
\label{rem:gen-log-dimension}
In \Cref{thm:gen-adaptivity}, retain \(d\to\infty\) and replace \(\log J\lesssim d\) and \(Jd^2/n\to0\) by
\[
    \frac{Jd(d+\log(Jd))}{n}\to0
    \qquad\text{and}\qquad
    \frac{J(1+\log(Jd)/d)^5}{n}\to0.
\]
Then we have
\[
    \sum_{j=1}^J\|\check\beta_j-\beta_j\|^2
    =O_p\!\left(
        d\left\{\frac Jn+(1+\log(Jd)/d)^5\frac{J^3}{n^2}\right\}
        +J(1+\log(Jd)/d)^3\max_{j\le J}\bar r_{2,j}^2
    \right).
\]
When \(\log J\lesssim d\), we have \(1+\log(Jd)/d\asymp1\), so \Cref{ass:gen-approx-r} reduces this bound to \eqref{eq:gen-adaptivity-rate}.
\end{remark}

\begin{proof}[Proof of the Rate in \Cref{rem:gen-log-dimension}]
\emph{Step 1. Separation and weight moments.}
Let \(b(t)=\hat\beta^\circ+ta\) for \(0\le t\le1\). On \(\mathcal E_\xi\), the bounds in \eqref{eq:gen-xi-event-bound} and \eqref{eq:gen-approx-Ma} in \Cref{lem:gen-approx-error} give
\begin{align*}
    \sup_t\max_j\|b_j(t)-\beta_j\|
    &\le \sigma\max_j\|\xi_j\|+\max_j\|a_j\|\\
    &\lesssim\sigma\sqrt{d+\log(Jd)}+\sigma\sqrt d\,\rho_n
      \lesssim\sigma\sqrt{d+\log(Jd)}.
\end{align*}
Since \(Jd(d+\log(Jd))/n\to0\), we can apply \Cref{lem:gen-cross-group-weights} along the entire segment. For each fixed \(m>0\), the inequalities in \eqref{eq:gen-cross-group-weight-bound} and \eqref{eq:gen-cross-group-negligible} bound the total weight outside \(g(j)\), and \eqref{eq:gen-group-envelope} bounds the weighted fourth moment \(M_{4j}\). Uniformly in \(j\), \(t\), and \(V\in\mathcal N^J\), we obtain
\begin{equation}
    \sum_{k\notin g(j)}\omega_{jk}(b(t),V)
    \le J e^{-cn/(Jd)}=o(n^{-m}),\qquad
    M_{4j}(b(t),V)\lesssim(1+\log(Jd)/d)^2.
    \label{eq:slow-weight-bounds}
\end{equation}

\emph{Step 2. The infeasible estimator.}
The bound in \eqref{eq:gen-pooling-within} does not require \(\log J\lesssim d\). For the cross-group residuals, combining \eqref{eq:gen-pooling-error-max} with \eqref{eq:slow-weight-bounds} at \(t=0\), \(V=\Sigma\), and \(m=1/2\) yields \eqref{eq:gen-pooling-outside}. We substitute both bounds into \eqref{eq:gen-oracle-split} to bound \(r^\circ(1)\). Applying \eqref{eq:gen-oracle-trace-multiplier} in \Cref{lem:gen-oracle-trace-multiplier} then bounds \(\mathcal D^\circ+T\). Thus we obtain
\begin{equation}
    r^\circ(1)=O_p(T\rho_n^2),\qquad
    \mathcal D^\circ=-T+O_p(T\rho_n).
    \label{eq:slow-infeasible}
\end{equation}

\emph{Step 3. Covariance estimation.}
Since \(Jd(d+\log J)/n\le Jd(d+\log(Jd))/n\to0\), the bound in \eqref{eq:gen-cov-raw-rate} in \Cref{prop:gen-cov-raw} gives
\begin{equation}
    \Delta_n=O_p\bigl(\sigma\sqrt{d(d+\log J)}\bigr)
    =O_p(d\sigma\sqrt{1+\log(Jd)/d})=o_p(1).
    \label{eq:slow-covariance}
\end{equation}

\emph{Step 4. Bounding \(s-s^\circ\) and \(\mathcal D-\mathcal D^\circ\).}
On \(\mathcal E_\xi\cap\mathcal E_\Sigma\), the second inequality in \eqref{eq:slow-weight-bounds} gives \(M_{4j}(b(t),V(t))\lesssim(1+\log(Jd)/d)^2\) along the segment in \eqref{eq:gen-cov-path}. Let \(\eta_n\coloneqq\max_j\bar r_{2,j}/(\sigma\sqrt d)\). By \eqref{eq:gen-a-r-bound} in \Cref{lem:gen-approx-error}, \Cref{ass:gen-approx-r}, and \eqref{eq:slow-covariance}, we have
\begin{equation}
    \frac{\max_j\|a_j\|}{\sigma\sqrt d}\lesssim \eta_n\lesssim\rho_n,\qquad
    \Delta_n/d=O_p(\sigma\sqrt{1+\log(Jd)/d}).
    \label{eq:slow-input-bounds}
\end{equation}
By \eqref{eq:gen-within-group-self-weight-L2} in \Cref{lem:gen-within-group-weight-bounds} with \(q=0\), we have \(\sum_j\omega_{jj}^\circ=O_p(1)\). For \(B_P\) and \(B_\Sigma\) as in \eqref{eq:gen-cov-approx-D-split}, we apply \eqref{eq:gen-cov-approx-shift-step}--\eqref{eq:gen-cov-approx-start-step} using the bound on \(M_{4j}\) above. Substituting the bound on \(\sum_j\omega_{jj}^\circ\) and the bounds in \eqref{eq:slow-input-bounds} gives
\begin{equation}
    \begin{aligned}
        \frac{\|s-s^\circ\|}{\sqrt T}
        &=O_p\!\left(\eta_n(1+\log(Jd)/d)+\sigma(1+\log(Jd)/d)^2\right),\\
        |B_P|/T
        &=O_p\!\left[\left(1+\frac{d+\log(Jd)}{d^2}\right)\!\left(\eta_n\sqrt{1+\log(Jd)/d}+\sigma(1+\log(Jd)/d)^{3/2}\right)\right],\\
        |B_\Sigma|/T
        &=O_p\!\left(\frac{d\sigma}{J}\sqrt{1+\log(Jd)/d}+\sigma(1+\log(Jd)/d)^{3/2}\right).
    \end{aligned}
    \label{eq:slow-change-bounds}
\end{equation}
Since \(\eta_n\lesssim\rho_n\) by \eqref{eq:slow-input-bounds}, \(1+\log(Jd)/d\lesssim1+\log J\), and \(J(1+\log(Jd)/d)^5/n\to0\), we have
\begin{equation}
    \begin{aligned}
        u_n&\coloneqq J^{-1/2}+\eta_n(1+\log(Jd)/d)^{3/2}+\sigma(1+\log(Jd)/d)^{5/2}\\
        &\lesssim J^{-1/2}(1+\log J)^{3/2}+\sqrt{J/n}\,(1+\log(Jd)/d)^{5/2}\to0.
    \end{aligned}
    \label{eq:slow-rate}
\end{equation}
Since \(1+(d+\log(Jd))/d^2\le2(1+\log(Jd)/d)\) and \(d\sigma\sqrt{1+\log(Jd)/d}=o(1)\), each bound in \eqref{eq:slow-change-bounds} is \(O_p(u_n)\) for \(u_n\) in \eqref{eq:slow-rate}. In (a), we apply the triangle inequality to \eqref{eq:gen-cov-approx-D-split}. In (b), we also use \eqref{eq:gen-cov-trace-adapt} in \Cref{prop:gen-cov-trace} to bound \(|\widehat T-T|/T\) by \(o_p(\rho_n)\). This gives
\begin{equation}
    \frac{\|s-s^\circ\|}{\sqrt T}=O_p(u_n),\qquad
    \frac{|\mathcal D-\mathcal D^\circ|}{T}
    \underset{\text{(a)}}{\le}\frac{|\widehat T-T|+|B_P|+|B_\Sigma|}{T}
    \underset{\text{(b)}}{=}O_p(u_n).
    \label{eq:slow-changes}
\end{equation}

\emph{Step 5. Loss at the selected weight.}
By \eqref{eq:gen-a-r-bound} in \Cref{lem:gen-approx-error}, \(\|a\|/\sqrt T\lesssim \eta_n\). Writing \(\tilde\beta-\tilde\beta^\circ=a+s-s^\circ\) and combining \eqref{eq:slow-infeasible} with \eqref{eq:slow-changes} yields
\begin{equation}
    \begin{aligned}
        \sqrt{r(1)}&\le\sqrt{r^\circ(1)}+\|a\|+\|s-s^\circ\|=O_p(\sqrt T\,u_n),\\
        \mathcal D&=\mathcal D^\circ+O_p(Tu_n)=-T+O_p(Tu_n).
    \end{aligned}
    \label{eq:slow-feasible}
\end{equation}
Applying the reverse triangle inequality as in \eqref{eq:gen-distance-comparison}, with \eqref{eq:slow-feasible} for \(r(1)\) and \eqref{eq:gen-Q0-rate} for \(r^\circ(0)\), yields \(\|\tilde\beta-\hat\beta\|^2=T+O_p(Tu_n)\). Applying the projection inequality as in \eqref{eq:gen-weight-projection}, with these bounds in place of \eqref{eq:gen-feasible-pooling} and \eqref{eq:gen-pooled-distance}, then gives \(1-\check\alpha=O_p(u_n)\). Substituting these bounds into the second inequality in \eqref{eq:pooling-loss} yields \(r(\check\alpha)=O_p(Tu_n^2)\). By (a) the Cauchy--Schwarz inequality and \(T\asymp Jd\sigma^2\), and (b) the definitions of \(\eta_n\) and \(\sigma^2\), we obtain
\begin{align*}
    Tu_n^2&\underset{\text{(a)}}{\lesssim} Jd\sigma^2\{J^{-1}+\eta_n^2(1+\log(Jd)/d)^3+\sigma^2(1+\log(Jd)/d)^5\}\\
    &\underset{\text{(b)}}{=} d\{J/n+(1+\log(Jd)/d)^5J^3/n^2\}+J(1+\log(Jd)/d)^3\max_j\bar r_{2,j}^2.
    \qedhere
\end{align*}
\end{proof}

\subsection{Proof of Theorem~\ref{thm:gen-weak-domination}}

As in Appendix~\ref{sec:sure-oracle-proofs}, we first bound the difference between SURE and the realized loss uniformly in \(\alpha\).

\begin{prop}[Uniform Consistency of SURE in the General Model]
\label{prop:gen-sure-uniform}
Under the assumptions of \Cref{thm:gen-weak-domination}, we have
\begin{equation}
    \sup_{\alpha\in[0,1]}\lvert\widehat r(\alpha)-r(\alpha)\rvert=o_p(T),
    \qquad
    r(0)=T+o_p(T).
    \label{eq:gen-sure-uniform}
\end{equation}
\end{prop}

Dividing the first bound in \eqref{eq:gen-sure-uniform} by \(r(0)\) gives the uniform consistency of SURE stated after \Cref{thm:gen-weak-domination}.

\begin{proof}[Proof of \Cref{thm:gen-weak-domination}]
The comparison in \eqref{eq:sure-comparison} uses only that \(\check\alpha\) minimizes \(\widehat r\) over \([0,1]\). Setting \(\alpha=0\) there and applying \eqref{eq:gen-sure-uniform} gives
\[
    r(\check\alpha)
    \le r(0)+2\sup_{\alpha\in[0,1]}\lvert\widehat r(\alpha)-r(\alpha)\rvert
    =r(0)+o_p(T)=\{1+o_p(1)\}r(0),
\]
which is \eqref{eq:gen-weak-domination}.
\end{proof}

\begin{proof}[Proof of \Cref{prop:gen-sure-uniform}]
By \eqref{eq:gen-sure-loss}, for every \(\alpha\in[0,1]\) we have
\begin{equation}
    \lvert\widehat r(\alpha)-r(\alpha)\rvert
    \le2\lvert R_1\rvert+\lvert\widehat T-T\rvert+\lvert T-r(0)\rvert.
    \label{eq:gen-sure-sup-bound}
\end{equation}
In the Gaussian sequence model, Stein's identity centers \(R_1\), and the Gaussian Poincar\'e inequality bounds its variance. Here \Cref{lem:gen-approx-stein,lem:gen-efron-stein-smooth} replace these two results.

\emph{Step 1. Bounding the second moment of \(R_1^\circ/T\).}
Since \(J\{d^2+\log^4(Jd)\}/n\to0\), we have
\begin{equation}
    d\sigma\to0,\qquad \sigma^2\log^4(Jd)\to0.
    \label{eq:gen-weak-log-rate}
\end{equation}
We bound the mean of \(R_1^\circ\) by \eqref{eq:gen-observation-stein-bias} in \Cref{lem:gen-oracle-observation-stein}, using \(\log^3(Jd)\le\log^4(Jd)\) for large \(n\), and its variance by \eqref{eq:gen-oracle-sure-fluct-bound} in \Cref{lem:gen-oracle-sure-fluct}. The last step below uses \eqref{eq:gen-weak-log-rate} and \(\log^3(Jd)/(d\sqrt J)\le\log^3(Jd)/\sqrt{Jd}\to0\). This gives
\begin{align}
    \E\Bigl[\Bigl(\frac{R_1^\circ}{T}\Bigr)^2\Bigr]
    &=\Bigl(\frac{\E[R_1^\circ]}{T}\Bigr)^2+\frac{\Var(R_1^\circ)}{T^2}\notag\\
    &\lesssim\sigma^2\log^4(Jd)+\frac{\log^3(Jd)}{d\sqrt J}
    =o(1).\label{eq:gen-weak-second-moment}
\end{align}
Markov's inequality applied to \eqref{eq:gen-weak-second-moment} gives \(R_1^\circ=o_p(T)\).

\emph{Step 2. Bounding \(R_1\), \(r(0)-T\), and \(\widehat T-T\).}
Since \(\sigma^2\log^3 J\to0\) by \eqref{eq:gen-weak-log-rate}, \Cref{prop:gen-cov-approx}(i) applies, and \eqref{eq:gen-cov-approx-weak} bounds both \(R_1-R_1^\circ\) and \(r(0)-r^\circ(0)\) by \(o_p(T)\). Using \eqref{eq:gen-weak-second-moment} for \(R_1^\circ\) and \eqref{eq:gen-Q0-rate} in \Cref{lem:gen-preliminary-estimates} for \(r^\circ(0)\) then gives
\begin{equation}
    \begin{aligned}
        R_1&=R_1^\circ+o_p(T)=o_p(T),\\
        r(0)&=r^\circ(0)+o_p(T)=T+o_p(T).
    \end{aligned}
    \label{eq:gen-feasible-sure-loss}
\end{equation}
By \eqref{eq:gen-cov-raw-rate} in \Cref{prop:gen-cov-raw}, \(\Delta_n=o_p(1)\), so \(\mathcal E_\Sigma\) has probability tending to one. On this event, \eqref{eq:gen-T-scale} gives
\[
    \lvert\widehat T-T\rvert\le Jd\sigma^2\Delta_n=o_p(T).
\]
Substituting this bound and \eqref{eq:gen-feasible-sure-loss} into \eqref{eq:gen-sure-sup-bound} gives \eqref{eq:gen-sure-uniform}.
\end{proof}

%% file: appendix/general-support.tex
\section{Supporting Lemmas with True Covariances}
\label{sec:gen-supporting-lemmas}

Except in \Cref{lem:gen-cross-group-weights}, we evaluate the estimator at \((\hat\beta^\circ,\Sigma)\), setting the approximation errors to zero and using the true covariances. We write
\[
    g_-(j)\coloneqq g(j)\setminus\{j\},\qquad
    \pi_j\coloneqq\sum_{k\in g(j)}\omega_{jk}^\circ,
\]
so that \(g_-(j)\) collects the other cells in cell \(j\)'s group and \(\pi_j\) is the total weight that cell \(j\) places on its own group. After \Cref{lem:gen-preliminary-estimates}, we assume \(d\to\infty\). Since \(\gamma=\kappa/d\) by \Cref{ass:gen-basic}(iv), this gives \(2\gamma\bar\lambda\le1/2\) for large \(n\).

\subsection{The Preliminary Estimates}
\label{sec:gen-preliminary-estimates}

\begin{lemma}[Sampling Errors and Within-Cell Design]
\label{lem:gen-preliminary-estimates}
Suppose parts (i)--(iii) of \Cref{ass:gen-basic} hold. All bounds are uniform over cells \(j\) and observations \(i\in\calI_j\).

(i) The \(\xi_j\) are independent with mean zero and variance \(\Sigma_j\). For some constants \(K_\xi>0\) and \(C_\xi\ge1\), we have
\begin{align}
    \sup_{\|u\|=1}\|u'\xi_j\|_{\psi_2}&\le K_\xi,
    \qquad
    \E[\lVert\xi_j\rVert^4]\lesssim d^2,
    \label{eq:gen-xi-subg}\\
    \P(\mathcal E_\xi^c)&\le\frac{2}{Jd},
    \qquad
    \mathcal E_\xi \coloneqq \Bigl\{\max_{k\in[J]}\|\xi_k\|\le C_\xi\sqrt{d+\log(Jd)}\Bigr\}.
    \label{eq:gen-xi-max-tail}
\end{align}
The loss of \(\hat\beta^\circ\) satisfies
\begin{equation}
    \E[r^\circ(0)]=T,\qquad r^\circ(0)-T=O_p(TJ^{-1/2}).
    \label{eq:gen-Q0-rate}
\end{equation}
(ii) For each fixed \(q\ge2\), we have
\begin{equation}
    \lVert G_j^{-1}\rVert_{\op}\lesssim\sigma^2,
    \qquad
    \lVert G_j^{-1}X_i\rVert^2\lesssim d\sigma^4,
    \qquad
    \sum_{i\in\calI_j}\lVert G_j^{-1}X_i\rVert^q\lesssim d^{q/2}\sigma^{2q-2},
    \label{eq:gen-design-sum}
\end{equation}
where the constant for the sum in \eqref{eq:gen-design-sum} may also depend on \(q\).

(iii) For each fixed \(p>0\), we have
\begin{equation}
    \E[\lvert\nu_i\rvert^p]+\E[\lvert\eps_i\rvert^p]\lesssim1,
    \label{eq:gen-error-moments}
\end{equation}
where the constant may also depend on \(p\).
\end{lemma}

\begin{proof}
\emph{Step 1. Sampling errors and loss.} By the least squares decomposition in \eqref{eq:gen-cell-regression} and \Cref{ass:gen-basic}(i)--(ii), the \(\xi_j\) are independent with \(\E[\xi_j]=0\) and \(\Var(\xi_j)=\Sigma_j\).

For a unit vector \(u\), we bound the sub-Gaussian norm of \(u'\xi_j\). In (a), we apply Proposition~2.6.1 of \citet{Vershynin-2018} to the linear combination of independent standardized errors. We then use (b) \(\Var(u'\xi_j)=u'\Sigma_ju\) and (c) \(\Sigma_j\preceq\bar\lambda I_d\) from \Cref{ass:gen-basic}(ii) to obtain
\begin{align*}
    u'\xi_j&=\sigma^{-1}\sum_{i\in\calI_j}\tau_i(u'G_j^{-1}X_i)\nu_i,\\
    \|u'\xi_j\|_{\psi_2}^2
    &\underset{\text{(a)}}{\lesssim} K_\eps^2\sigma^{-2}\sum_{i\in\calI_j}\tau_i^2(u'G_j^{-1}X_i)^2
    \underset{\text{(b)}}{=}K_\eps^2 u'\Sigma_ju\underset{\text{(c)}}{\le} K_\eps^2\bar\lambda.
\end{align*}
Hence the first bound in \eqref{eq:gen-xi-subg} holds with \(K_\xi\coloneqq C'K_\eps\bar\lambda^{1/2}\) for an absolute constant \(C'\). For the fourth moment of \(\xi_j\), we apply \eqref{eq:gen-subg-max-moment} in \Cref{lem:gen-subg-vectors} with \(N=1\) and \(p=4\). For the maximum over cells, we apply \eqref{eq:gen-subg-max-tail} in the same lemma with \(N=J\) and \(x=\log(Jd)\). The two applications give the bounds below. For the second bound, we use \(\log J\le\log(Jd)\) and choose \(C_\xi\ge\max\{1,\sqrt2 CK_\xi\}\), where \(C=2\sqrt{\log5}\) is the constant in \Cref{lem:gen-subg-vectors}:
\[
    \E[\|\xi_j\|^4]\lesssim K_\xi^4d^2,\qquad
    \P(\mathcal E_\xi^c)\le 2e^{-\log(Jd)}=\frac{2}{Jd}.
\]
By \eqref{eq:gen-T-scale} and \eqref{eq:gen-xi-subg}, the moment conditions \eqref{eq:naive-moment-conditions} in \Cref{lem:naive-loss} hold. Applying \eqref{eq:naive-rate} to \(\hat\beta^\circ\) gives \eqref{eq:gen-Q0-rate}.

\emph{Step 2. Within-cell design.} By \Cref{ass:gen-basic}(ii) and \(n_j\asymp\sigma^{-2}\) from \eqref{eq:gen-cell-count}, we have \(\|G_j^{-1}\|_{\op}\le(c_Gn_j)^{-1}\lesssim\sigma^2\). We use (a) \(G_j^{-2}\preceq\|G_j^{-1}\|_{\op}G_j^{-1}\), (b) the definition of \(h_n\), and (c) its bound in \Cref{ass:gen-basic}(iii). This gives
\[
    \|G_j^{-1}X_i\|^2
    \underset{\text{(a)}}{\le}\|G_j^{-1}\|_{\op}X_i'G_j^{-1}X_i
    \underset{\text{(b)}}{\lesssim}\sigma^2 h_n
    \underset{\text{(c)}}{\lesssim}d\sigma^4.
\]
For \(q\ge2\), this bound and \eqref{eq:gen-cell-count} give
\[
    \sum_{i\in\calI_j}\|G_j^{-1}X_i\|^q
    \le n_j\max_{i\in\calI_j}\|G_j^{-1}X_i\|^q
    \lesssim\sigma^{-2}(\sqrt d\,\sigma^2)^q=d^{q/2}\sigma^{2q-2}.
\]

\emph{Step 3. Error moments.} Since \(|\eps_i|\le\bar\tau|\nu_i|\), it suffices to bound the moments of \(\nu_i\). We use (a) \(|z|^p\lesssim e^{z^2}\) with \(z=\nu_i/K_\eps\) and (b) \Cref{ass:gen-basic}(i). This gives
\[
    \E[|\nu_i|^p]\underset{\text{(a)}}{\lesssim} K_\eps^p\,\E[\exp(\nu_i^2/K_\eps^2)]
    \underset{\text{(b)}}{\le}2K_\eps^p.\qedhere
\]
\end{proof}

On the event \(\mathcal E_\xi\) defined in \eqref{eq:gen-xi-max-tail} of \Cref{lem:gen-preliminary-estimates}, the decomposition \eqref{eq:gen-cell-regression} gives
\begin{equation}
    \max_{j\in[J]}\|\hat\beta_j^\circ-\beta_j\|\le C_\xi\sigma\sqrt{d+\log(Jd)}.
    \label{eq:gen-xi-event-bound}
\end{equation}

\subsection{Weights under Group Structure}
\label{sec:gen-group-weights}

When \(\log J\lesssim d\), we have \(1+\log(Jd)/d\asymp1\), and the condition \(Jd(d+\log(Jd))/n\to0\) in \Cref{rem:gen-log-dimension} reduces to \(Jd^2/n\to0\). On \(\mathcal E_\xi\), \eqref{eq:gen-xi-event-bound} verifies the bound on \(b\) in \Cref{lem:gen-cross-group-weights} with \(b=\hat\beta^\circ\) and \(C_1=C_\xi\).

\begin{lemma}[Weights within and across Groups]
\label{lem:gen-cross-group-weights}
Suppose \Cref{ass:gen-basic}(iv) and \Cref{ass:gen-wellsep} hold and \(Jd(d+\log(Jd))/n\to0\). Fix \(C_1\ge1\). The constants implicit in \(\lesssim\) and the threshold for large \(n\) may depend on \(C_1\). In this lemma, we evaluate \(x_{jk}\), \(\omega_{jk}\), and \(M_{4j}\) at \((b,V)\). The following bounds hold for large \(n\), uniformly over \(j\) and all \((b,V)\) satisfying
\[
    \max_{k\in[J]}\|b_k-\beta_k\|\le C_1\sigma\sqrt{d+\log(Jd)},\qquad V\in\mathcal N^J.
\]
(i) For some \(c>0\), we have
\begin{equation}
    x_{jk}\ge\frac{cn}{Jd}\quad(k\notin g(j)),\qquad
    \sum_{k\notin g(j)}\omega_{jk}\le J\exp\Bigl(-\frac{cn}{Jd}\Bigr).
    \label{eq:gen-cross-group-weight-bound}
\end{equation}
(ii) We have
\begin{equation}
    x_{jk}\lesssim1+\log(Jd)/d\quad(k\in g(j)),\qquad
    \max_k\omega_{jk}\lesssim J^{-1},
    \label{eq:gen-own-group-weights}
\end{equation}
where the bound on \(\max_k\omega_{jk}\) requires \(\log J\lesssim d\).

(iii) The weighted fourth moment \(M_{4j}=\sum_k\omega_{jk}y_{jk}^4\) of \(y_{jk}=\sqrt{1+x_{jk}}\) satisfies
\begin{equation}
    M_{4j}\lesssim(1+\log(Jd)/d)^2.
    \label{eq:gen-group-envelope}
\end{equation}
(iv) With \(c\) as in (i), for each fixed \(m>0\), we have
\begin{equation}
    n^mJ\exp\Bigl(-\frac{cn}{Jd}\Bigr)\to0.
    \label{eq:gen-cross-group-negligible}
\end{equation}
\end{lemma}

\begin{proof}
We write \(w=d\sigma^2=Jd/n\), so \(w(d+\log(Jd))\to0\). The hypothesis on \(b\) bounds \(\|b_\ell-\beta_\ell\|\), and the eigenvalue bounds in \eqref{eq:gen-range-bounds} bound \(x_{jk}\) on both sides. We obtain
\[
    \max_\ell\|b_\ell-\beta_\ell\|\le C_1\sqrt{w(1+\log(Jd)/d)}=o(1),\qquad
    \frac{\kappa}{2w}\|b_j-b_k\|^2\le x_{jk}\le\frac{\kappa}{w}\|b_j-b_k\|^2.
\]

\emph{Step 1. Cells in different groups.} For large \(n\), we have \(\max_\ell\|b_\ell-\beta_\ell\|\le\delta/4\). By \Cref{ass:gen-wellsep}(i), \(b_j\) and \(b_k\) are then at least \(\delta/2\) apart for \(k\notin g(j)\). Since \(\Omega_k(V)\succeq\gamma I_d\) by \eqref{eq:gen-range-bounds}, we can apply \eqref{eq:separated-weights} with \((b,V)\) in place of \((\hat\beta,\Sigma)\). Setting \(c=\kappa\delta^2/8\), so that \(\gamma\delta^2/(8\sigma^2)=c/w\), gives
\[
    x_{jk}\ge c/w\quad(k\notin g(j)),\qquad
    \sum_{k\notin g(j)}\omega_{jk}\le Je^{-c/w}.
\]
Since \(c/w=cn/(Jd)\), this proves \eqref{eq:gen-cross-group-weight-bound}.
Since \(w\log(Jd)\le w(d+\log(Jd))\to0\) and \(J\le n\), for any fixed \(c',m>0\), we have
\begin{align}
    w\log n&=w\log(Jd)-w\log w\to0,\notag\\
    n^mJ e^{-c'/w}&\le\exp\{[(m+1)w\log n-c']/w\}\to0.
    \label{eq:gen-separation-decay}
\end{align}
Taking \(c'=c\) gives \eqref{eq:gen-cross-group-negligible}.

\emph{Step 2. Bounding \(M_{4j}\) and \(\max_k\omega_{jk}\).} For \(k\in g(j)\), we have \(\beta_k=\beta_j\), so we obtain
\[
    \|b_j-b_k\|\le2C_1\sqrt{w(1+\log(Jd)/d)},\qquad
    x_{jk}\le4\kappa C_1^2(1+\log(Jd)/d).
\]
For (a), we use \(x_{jk}\lesssim1+\log(Jd)/d\) within \(g(j)\) and \(\omega_{jk}\le e^{-x_{jk}}\) with \(x_{jk}\ge c/w\) outside \(g(j)\). We then use (b) \((1+x)^2e^{-x}\lesssim e^{-x/2}\) and (c) the decay bound \eqref{eq:gen-separation-decay} with \(c'=c/2\) to obtain
\begin{align*}
    M_{4j}
    &=\sum_{k\in g(j)}\omega_{jk}(1+x_{jk})^2
       +\sum_{k\notin g(j)}\omega_{jk}(1+x_{jk})^2\\
    &\underset{\text{(a)}}{\lesssim}(1+\log(Jd)/d)^2+J\sup_{x\ge c/w}(1+x)^2e^{-x}\\
    &\underset{\text{(b)}}{\lesssim}(1+\log(Jd)/d)^2+Je^{-c/(2w)}\underset{\text{(c)}}{\lesssim}(1+\log(Jd)/d)^2.
\end{align*}
For the bound on \(\max_k\omega_{jk}\) in (ii), suppose \(\log J\lesssim d\), so that \(1+\log(Jd)/d\lesssim1\). Bounding the numerator of \(\omega_{jk}\) by one, restricting the sum in its denominator to \(\ell\in g(j)\), and using \(x_{j\ell}\lesssim1\) for \(\ell\in g(j)\) and \Cref{ass:gen-wellsep}(ii), we obtain
\[
    \omega_{jk}
    \le\Bigl(\sum_{\ell\in g(j)}e^{-x_{j\ell}}\Bigr)^{-1}
    \lesssim|g(j)|^{-1}
    \lesssim J^{-1}.\qedhere
\]
\end{proof}

\subsection{Lindeberg Replacement within Groups}
\label{sec:gen-lindeberg}

For fixed \(a,q\ge0\), every \(k\), and \(n\) sufficiently large, we combine \eqref{eq:gen-xi-subg} in \Cref{lem:gen-preliminary-estimates} under \Cref{ass:gen-basic} with \eqref{eq:gen-subg-exp-moment} in \Cref{lem:gen-subg-vectors} to obtain
\begin{equation}
    \E\Bigl[\Bigl(1+\frac{\lVert\xi_k\rVert^2}{d}\Bigr)^q\exp\{a\gamma(d+\lVert\xi_k\rVert^2)\}\Bigr]\lesssim1.
    \label{eq:gen-xi-exp-moment}
\end{equation}
The constant and the threshold for \(n\) may also depend on \(a\) and \(q\).

For \(k\in[J]\) and \(t\in\R^d\), we define
\begin{align*}
    \Omega_k&=\gamma(I_d-\gamma\Sigma_k)^{-1},
    &u_k(t)&\coloneqq\exp\{-(t-\xi_k)'\Omega_k(t-\xi_k)/2\},\\
    \bar u_k(t)&\coloneqq\E[u_k(t)],
    &\E_{k,t}[f(\xi_k)]&\coloneqq\frac{\E[f(\xi_k)u_k(t)]}{\bar u_k(t)}.
\end{align*}
That is, \(\E_{k,t}\) denotes expectation under the law of \(\xi_k\) tilted by \(u_k(t)\). For \(k\in g(j)\), we have \(\beta_k=\beta_j\), so \eqref{eq:gen-cell-regression} and the definition of \(x_{jk}^\circ\) give
\[
    \hat\beta_k^\circ-\hat\beta_j^\circ=\sigma(\xi_k-\xi_j),
    \qquad e^{-x_{jk}^\circ}=u_k(\xi_j).
\]

\begin{lemma}[Moments under the Tilted Law]
\label{lem:gen-tilted-kernel-subg}
Suppose \Cref{ass:gen-basic} holds. Let \(C_0=\max\{1,\bar\lambda\}\). For \(n\) large, uniformly over \(k\) and \(t\in\R^d\), we have
\begin{equation}
    \bar u_k(t)\ge\exp\{-C_0\gamma(d+\lVert t\rVert^2)\},
    \label{eq:gen-kernel-lower}
\end{equation}
and, for every fixed \(p>0\), we have
\begin{equation}
    \E_{k,t}\bigl[\lVert\xi_k\rVert^{2p}\bigr]\lesssim(d+\gamma\lVert t\rVert^2)^p,
    \label{eq:gen-kernel-tilted-moments}
\end{equation}
where the constant may also depend on \(p\).
\end{lemma}

\begin{proof}
\emph{Step 1. A lower bound on \(\bar u_k(t)\).}
We use (a) Jensen's inequality for \(-\log\), (b) \(\E[\xi_k]=0\) and \(\Var(\xi_k)=\Sigma_k\) from \Cref{lem:gen-preliminary-estimates}(i), and (c) \(\Omega_k\preceq2\gamma I_d\) from \eqref{eq:gen-range-bounds} and \(\Sigma_k\preceq C_0 I_d\). This gives
\begin{align*}
    \log(1/\bar u_k(t))
    &\underset{\text{(a)}}{\le} \tfrac12\E[(t-\xi_k)'\Omega_k(t-\xi_k)]\\
    &\underset{\text{(b)}}{=}\tfrac12\{t'\Omega_kt+\tr(\Omega_k\Sigma_k)\}
    \underset{\text{(c)}}{\le} C_0\gamma(d+\|t\|^2).
\end{align*}

\emph{Step 2. Moments under the tilted law.}
Since \(u_k(t)\le1\), the tilted probability of any event is at most its original probability divided by \(\bar u_k(t)\). Applying \eqref{eq:gen-subg-norm-tail} in \Cref{lem:gen-subg-vectors} with \(K=K_\xi\) from \eqref{eq:gen-xi-subg} and \(x=z+\log(1/\bar u_k(t))\) cancels this denominator. For \(z\ge0\), we have
\[
    \E_{k,t}\bigl[\ind\{\|\xi_k\|^2>C^2 K_\xi^2(d+\log(1/\bar u_k(t))+z)\}\bigr]
    \le \frac{2e^{-z}\bar u_k(t)}{\bar u_k(t)}=2e^{-z}.
\]
In (a), we integrate this tail bound using \eqref{eq:gen-exp-tail-power} in \Cref{lem:gen-exp-tail-moments}. In (b), we bound \(\log(1/\bar u_k(t))\) by \eqref{eq:gen-kernel-lower} and use \(\gamma d=\kappa\). This gives
\[
    \E_{k,t}[\|\xi_k\|^{2p}]
    \underset{\text{(a)}}{\lesssim}\{d+\log(1/\bar u_k(t))\}^p
    \underset{\text{(b)}}{\lesssim}(d+\gamma\|t\|^2)^p.
    \qedhere
\]
\end{proof}

\begin{lemma}[An Approximate Gaussian Tilt]
\label{lem:gen-gaussian-comparison}
Suppose \Cref{ass:gen-basic} holds. For \(k\in[J]\), \(t\in\R^d\), and \(W\in\R^{d\times d}\), define
\begin{equation}
    \zeta_k(t;W) \coloneqq (\xi_k-t)'\Omega_kW(\xi_k-\gamma\Sigma_kt)-\gamma\tr(W\Sigma_k).
    \label{eq:gen-zeta-definition}
\end{equation}
For \(n\) large, uniformly over \(k\), \(t\), and \(W\), we have
\begin{align}
    \lVert\E_{k,t}[\xi_k]-\gamma\Sigma_kt\rVert
    &\lesssim\sigma(d^{1/2}+\lVert t\rVert)\exp\{C_0\gamma(d+\lVert t\rVert^2)\},
    \label{eq:gen-tilted-mean-comparison}\\
    \bigl\lvert\E_{k,t}[\zeta_k(t;W)]\bigr\rvert
    &\lesssim\|W\|_{\op}\sigma(1+\sqrt\gamma\lVert t\rVert)\exp\{C_0\gamma(d+\lVert t\rVert^2)\},
    \label{eq:gen-tilted-quadratic-comparison}\\
    \E_{k,t}\bigl[\zeta_k(t;W)^2\bigr]
    &\lesssim\|W\|_{\op}^2(1+\gamma\lVert t\rVert^2)^2,
    \label{eq:gen-tilted-quadratic-second}
\end{align}
and we have the pointwise bound
\begin{equation}
    \lvert\zeta_k(t;W)\rvert
    \lesssim\gamma\lVert W\rVert_{\op}(\lVert\xi_k\rVert+\lVert t\rVert)^2+\gamma\lvert\tr(W\Sigma_k)\rvert.
    \label{eq:gen-zeta-pointwise}
\end{equation}
\end{lemma}

\begin{proof}
\emph{Step 1. Pointwise and second-moment bounds for \(\zeta_k(t;W)\).} Cauchy--Schwarz with \(\|\Omega_k\|_{\op}\le2\gamma\) and \(\|\gamma\Sigma_k\|_{\op}\le1\) gives \eqref{eq:gen-zeta-pointwise}. By linearity in \(W\), we may take \(\|W\|_{\op}=1\). For (a), we square \eqref{eq:gen-zeta-pointwise} using \(\gamma|\tr(W\Sigma_k)|\le\kappa\bar\lambda\). We then use (b) the moment bound \eqref{eq:gen-kernel-tilted-moments} in \Cref{lem:gen-tilted-kernel-subg} with \(p=2\) and (c) \(\gamma d=\kappa\) to obtain
\begin{align*}
    \E_{k,t}[\zeta_k(t;W)^2]
    &\underset{\text{(a)}}{\lesssim} 1+\gamma^2\|t\|^4+\gamma^2\E_{k,t}[\|\xi_k\|^4]\\
    &\underset{\text{(b)}}{\lesssim} 1+\gamma^2\|t\|^4+\gamma^2(d+\gamma\|t\|^2)^2
    \underset{\text{(c)}}{\lesssim}(1+\gamma\|t\|^2)^2.
\end{align*}

\emph{Step 2. Gaussian replacement.} Writing \(\xi_k=\sigma^{-1}\sum_{i\in\calI_k}G_k^{-1}X_i\eps_i\) as in \eqref{eq:gen-cell-regression}, we replace the errors one at a time by Gaussian errors \(\eps_i^G\sim N(0,\tau_i^2)\) that are independent of each other and of the data. Each replacement preserves the summand's mean and covariance. A superscript \(G\) denotes evaluation after all replacements. To bound \(m_3\) in \Cref{lem:gen-tilted-lindeberg-replacement}, we use (a) the moment bound \eqref{eq:gen-error-moments} in \Cref{lem:gen-preliminary-estimates} with \(p=3\) for \(\eps_i\) and \(\tau_i\le\bar\tau\) for \(\eps_i^G\), and (b) the design bound \eqref{eq:gen-design-sum} in the same lemma with \(q=3\). This gives
\begin{align}
    m_3&=\sigma^{-3}\sum_{i\in\calI_k}\|G_k^{-1}X_i\|^3
    \bigl(\E[|\eps_i|^3]+\E[|\eps_i^G|^3]\bigr)\notag\\
    &\underset{\text{(a)}}{\lesssim}\sigma^{-3}\sum_{i\in\calI_k}\|G_k^{-1}X_i\|^3
    \underset{\text{(b)}}{\lesssim}\sigma d^{3/2}.
    \label{eq:gen-replacement-third-moment}
\end{align}
We bound the changes in the three expectations \(\bar u_k\), \(\E[\xi_ku_k]\), and \(\E[u_k\zeta_k]\) caused by the replacements using \eqref{eq:gen-tilted-lindeberg-R}--\eqref{eq:gen-tilted-lindeberg-quadratic} in \Cref{lem:gen-tilted-lindeberg-replacement}. By \eqref{eq:gen-range-bounds} and \(\Sigma_k\preceq\bar\lambda I_d\), we may take \(\Omega=\Omega_k\) and \((c_\Omega,C_\Omega,C_\Sigma)=(1,2,\bar\lambda)\). Substituting \(\gamma m_3\lesssim\sigma\sqrt d\) and \(\gamma^{3/2}m_3\lesssim\sigma\) from \eqref{eq:gen-replacement-third-moment} and suppressing the arguments \(t\) and \(W\) (recall the normalization \(\|W\|_{\op}=1\) from Step 1) gives
\begin{align}
    |\bar u_k-\E[u_k^G]|&\lesssim\sigma,
    \label{eq:gen-comparison-kernel}\\
    \|\E[\xi_ku_k]-\E[\xi_k^Gu_k^G]\|&\lesssim\sigma(\sqrt d+\|t\|),
    \label{eq:gen-comparison-linear}\\
    |\E[u_k\zeta_k]-\E[u_k^G\zeta_k^G]|&\lesssim\sigma(1+\sqrt\gamma\|t\|).
    \label{eq:gen-comparison-quadratic}
\end{align}

\emph{Step 3. Means under the tilted laws.} Let \(m=\gamma\Sigma_kt\). Since \(\xi_k^G\sim N(0,\Sigma_k)\) and \(\gamma\bar\lambda<1\), the identity in \eqref{eq:tilted-law} in \Cref{lem:gaussian-tilt} gives (a) the mean and (b) the covariance of \(\xi_k^G\) under the tilt by \(u_k^G\). For the covariance, we can replace \(\xi_k^G-t\) by \(\xi_k^G-m\) since \(\xi_k^G-m\) has tilted mean zero. In (c), we use \(\Omega_k=\gamma(I_d-\gamma\Sigma_k)^{-1}\). This gives
\begin{align*}
    \frac{\E[u_k^G\xi_k^G]}{\E[u_k^G]}&\underset{\text{(a)}}{=}m,\\
    \frac{\E[u_k^G(\xi_k^G-m)(\xi_k^G-t)']}{\E[u_k^G]}
    &\underset{\text{(b)}}{=}\Sigma_k(I_d-\gamma\Sigma_k),\\
    \frac{\E[u_k^G\zeta_k^G]}{\E[u_k^G]}
    &=\tr\{W(\underbrace{\Sigma_k(I_d-\gamma\Sigma_k)\Omega_k}_{\gamma\Sigma_k}-\gamma\Sigma_k)\}
    \underset{\text{(c)}}{=}0.
\end{align*}
Since \(\E[u_k^G(\xi_k^G-m)]=0\) and \(\E[u_k^G\zeta_k^G]=0\), applying \eqref{eq:gen-comparison-kernel}--\eqref{eq:gen-comparison-quadratic} with \(\|m\|\le\|t\|\) gives
\begin{align*}
    \bar u_k\|\E_{k,t}[\xi_k]-m\|
    &\le\|\E[\xi_ku_k]-\E[\xi_k^Gu_k^G]\|+\|m\|\,|\E[u_k^G]-\bar u_k|\\
    &\lesssim\sigma(\sqrt d+\|t\|),\\
    \bar u_k|\E_{k,t}[\zeta_k]|&=|\E[u_k\zeta_k]|\lesssim\sigma(1+\sqrt\gamma\|t\|).
\end{align*}
Dividing by \(\bar u_k\) and using \eqref{eq:gen-kernel-lower} in \Cref{lem:gen-tilted-kernel-subg} proves \eqref{eq:gen-tilted-mean-comparison} and \eqref{eq:gen-tilted-quadratic-comparison}.
\end{proof}

For \(j\in[J]\) and \(t\in\R^d\), let
\[
    D_j(t) \coloneqq \sum_{k\in g_-(j)}u_k(t),
    \qquad
    \bar D_j(t) \coloneqq \sum_{k\in g_-(j)}\bar u_k(t).
\]
Separating the term \(u_j(\xi_j)=1\) from the rest of the denominator of \(\omega_{jk}^\circ\) gives
\begin{equation}
    \omega_{jk}^\circ=\frac{u_k(\xi_j)}{1+D_j(\xi_j)+\sum_{\ell\notin g(j)}\exp(-x_{j\ell}^\circ)},
    \qquad k\in g(j).
    \label{eq:gen-wg-weight-identity}
\end{equation}

\begin{lemma}[The Within-Group Denominator]
\label{lem:gen-within-group-denominators}
Suppose \Cref{ass:gen-basic} and \Cref{ass:gen-wellsep}(ii) hold. For \(n\) large, uniformly over \(j\) and \(t\in\R^d\), we have
\begin{equation}
    \bar D_j(t)\gtrsim J e^{-C_0\gamma\|t\|^2},
    \qquad
    \E[(1+D_j(t))^{-2}]\lesssim\bar D_j(t)^{-2}.
    \label{eq:gen-wg-denom-neg}
\end{equation}
For any fixed \(r,q\ge0\) and \(n\) large, uniformly over \(j\), we have
\begin{equation}
    \E\Bigl[\Bigl(1+\frac{\|\xi_j\|^2}{d}\Bigr)^q\bar D_j(\xi_j)^{-r}\Bigr]\lesssim J^{-r},
    \label{eq:gen-wg-denom-full}
\end{equation}
where the constant may also depend on \(r\) and \(q\).
\end{lemma}

\begin{proof}
We use (a) the lower bound \eqref{eq:gen-kernel-lower} in \Cref{lem:gen-tilted-kernel-subg}, (b) \(|g_-(j)|\asymp J\) and \(\gamma d=\kappa\), and (c) the negative moment bound \eqref{eq:bounded-weight-negative} in \Cref{lem:bounded-weight-ratios} for the independent weights \(u_k(t)\) to obtain
\begin{align*}
    \bar D_j(t)&\underset{\text{(a)}}{\ge}|g_-(j)|e^{-C_0\gamma(d+\|t\|^2)}
    \underset{\text{(b)}}{\gtrsim}J e^{-C_0\gamma\|t\|^2},\\
    \E[(1+D_j(t))^{-2}]&\underset{\text{(c)}}{\lesssim}\bar D_j(t)^{-2}.
\end{align*}
To bound the negative moments of \(\bar D_j(\xi_j)\), we apply the lower bound in \eqref{eq:gen-wg-denom-neg} at \(t=\xi_j\), raise both sides to the power \(-r\), and use \eqref{eq:gen-xi-exp-moment} with \(a=rC_0\). This proves \eqref{eq:gen-wg-denom-full}.
\end{proof}

For each \(j\), let \(\mathcal F_j\) be the \(\sigma\)-field generated by the errors in cell \(j\). For \(k\in g_-(j)\), let \(\phi_k\) be a vector depending measurably on \(\xi_k\) and the errors in cell \(j\). When evaluating \(\E_{k,\xi_j}[\phi_k]\), we hold the errors in cell \(j\) fixed and integrate over \(\xi_k\) under the tilted law at \(t=\xi_j\). By \Cref{ass:gen-basic}(i), whenever \(u_k(\xi_j)\phi_k\) is integrable, we have
\begin{equation}
    \E[u_k(\xi_j)\phi_k\mid\mathcal F_j]=\bar u_k(\xi_j)\E_{k,\xi_j}[\phi_k],
    \qquad
    \E[u_k(\xi_j)\mid\mathcal F_j]=\bar u_k(\xi_j).
    \label{eq:gen-centering-fubini}
\end{equation}
The weighted average of the tilted means is
\begin{equation}
    \bar\phi_j\coloneqq\sum_{k\in g_-(j)}\bar\omega_{jk}\E_{k,\xi_j}[\phi_k],
    \qquad \bar\omega_{jk}\coloneqq\frac{\bar u_k(\xi_j)}{\bar D_j(\xi_j)}.
    \label{eq:gen-tilted-weight-average}
\end{equation}

\begin{lemma}[Concentration around the Tilted Mean]
\label{lem:gen-conditional-centering}
Suppose \Cref{ass:gen-basic} and \Cref{ass:gen-wellsep}(ii) hold. Let the \(\phi_k\) in \eqref{eq:gen-centering-fubini} have a common dimension. If, for some \(A>0\) and fixed \(q\ge0\), we have
\begin{equation}
    \max_{k\in g_-(j)}\E_{k,\xi_j}[\|\phi_k\|^2]
    \le A\Bigl(1+\frac{\|\xi_j\|^2}{d}\Bigr)^q\qquad\text{almost surely},
    \label{eq:gen-centering-hypothesis}
\end{equation}
then, for \(n\) large, we have
\begin{equation}
    \E\Bigl[\Bigl\|\sum_{k\in g_-(j)}\omega_{jk}^\circ\phi_k-\pi_j\bar\phi_j\Bigr\|^2\Bigr]
    \lesssim\frac AJ.
    \label{eq:gen-centering-rate}
\end{equation}
The constant may depend on \(q\) but not on \(j\), \(A\), or the \(\phi_k\).
\end{lemma}

\begin{proof}
\emph{Step 1. Conditional moments.} Throughout the proof, sums and maxima over \(k\) run over \(k\in g_-(j)\), and we suppress the argument \(\xi_j\) in \(u_k\), \(\bar u_k\), \(D_j\), and \(\bar D_j\). The moment bound \eqref{eq:gen-centering-hypothesis}, \(u_k\le1\), and \eqref{eq:gen-xi-exp-moment} ensure that \(u_k\|\phi_k\|^2\) is integrable. Applying \eqref{eq:gen-centering-fubini} to \(\phi_k\) and to \(\|\phi_k\|^2\), and then using \eqref{eq:gen-tilted-weight-average}, gives
\begin{align}
    \E[D_j\mid\mathcal F_j]&=\bar D_j,\qquad
    \sum_k\E[u_k\phi_k\mid\mathcal F_j]=\bar D_j\bar\phi_j,\label{eq:gen-centering-means}\\
    \sum_k\E[u_k\|\phi_k\|^2\mid\mathcal F_j]
    &=\sum_k\bar u_k\E_{k,\xi_j}[\|\phi_k\|^2]
      \le\bar D_j\max_k\E_{k,\xi_j}[\|\phi_k\|^2].
    \label{eq:gen-centering-second}
\end{align}

\emph{Step 2. Factoring out \(\pi_j\).}
By \eqref{eq:gen-wg-weight-identity}, \(\pi_j=(1+D_j)\omega_{jj}^\circ\) and \(\omega_{jk}^\circ=u_k\omega_{jj}^\circ\) for \(k\in g_-(j)\). Hence we have
\[
    \sum_k\omega_{jk}^\circ\phi_k-\pi_j\bar\phi_j
    =\pi_j\Bigl(\frac{\sum_ku_k\phi_k}{1+D_j}-\bar\phi_j\Bigr).
\]
Since \(\pi_j\le1\), it suffices to bound the conditional second moment of \(\sum_ku_k\phi_k/(1+D_j)-\bar\phi_j\). Given \(\mathcal F_j\), the pairs \((u_k,\phi_k)\) are independent across \(k\). We apply \eqref{eq:bounded-weight-ratio} in \Cref{lem:bounded-weight-ratios} to the ratio with \(z_*=0\), \(\mu=\bar D_j\), and \(m=\bar\phi_j\). Substituting \eqref{eq:gen-centering-means}--\eqref{eq:gen-centering-second} gives
\begin{equation}
    \E\Bigl[\Bigl\|\sum_k\omega_{jk}^\circ\phi_k-\pi_j\bar\phi_j\Bigr\|^2\Bigm|\mathcal F_j\Bigr]
    \lesssim\frac{\max_k\E_{k,\xi_j}[\|\phi_k\|^2]}{\bar D_j}.
    \label{eq:gen-centering-conditional}
\end{equation}
Taking expectations in \eqref{eq:gen-centering-conditional}, we use \eqref{eq:gen-centering-hypothesis} and \eqref{eq:gen-wg-denom-full} in \Cref{lem:gen-within-group-denominators} with \(r=1\) to obtain
\[
    \E\Bigl[\Bigl\|\sum_k\omega_{jk}^\circ\phi_k-\pi_j\bar\phi_j\Bigr\|^2\Bigr]
    \lesssim A\,\E\Bigl[\frac{(1+\|\xi_j\|^2/d)^q}{\bar D_j}\Bigr]\lesssim\frac AJ.\qedhere
\]
\end{proof}

\begin{lemma}[Moments of the Within-Group Weights]
\label{lem:gen-within-group-weight-bounds}
Suppose \Cref{ass:gen-basic} and \Cref{ass:gen-wellsep}(ii) hold. For fixed \(q\ge0\) and \(n\) large, uniformly over \(j\), we have
\begin{align}
    \E\Bigl[\Bigl(1+\frac{\|\xi_j\|^2}{d}\Bigr)^q(\omega_{jj}^\circ)^2\Bigr]&\lesssim J^{-2},
    \label{eq:gen-within-group-self-weight-L2}\\
    \E\Bigl[\Bigl(\sum_{k\in g_-(j)}\omega_{jk}^\circ\|\xi_k\|^2\Bigr)^2\Bigr]&\lesssim d^2.
    \label{eq:gen-within-group-weighted-first}
\end{align}
The constant in \eqref{eq:gen-within-group-self-weight-L2} may depend on \(q\). Moreover, \eqref{eq:gen-within-group-self-weight-L2} with \(q=0\) implies \(\sum_j\omega_{jj}^\circ=O_p(1)\).
\end{lemma}

\begin{proof}
For \(k=j\) in \eqref{eq:gen-wg-weight-identity}, dropping the summands outside \(g(j)\) from the denominator gives an upper bound on \(\omega_{jj}^\circ\). By independence across cells, we can apply \eqref{eq:gen-wg-denom-neg} in \Cref{lem:gen-within-group-denominators} conditionally on \(\xi_j\) at \(t=\xi_j\) to obtain
\[
    \E[(\omega_{jj}^\circ)^2\mid\xi_j]
    \le\E[(1+D_j(\xi_j))^{-2}\mid\xi_j]\lesssim\bar D_j(\xi_j)^{-2}.
\]
Multiplying by \((1+\|\xi_j\|^2/d)^q\) and integrating, we obtain \eqref{eq:gen-within-group-self-weight-L2} by \eqref{eq:gen-wg-denom-full} in \Cref{lem:gen-within-group-denominators} with \(r=2\).

The bound \(\sum_j\omega_{jj}^\circ=O_p(1)\) follows from Markov's inequality, since \eqref{eq:gen-within-group-self-weight-L2} with \(q=0\) gives
\[
    \E\Bigl[\sum_j\omega_{jj}^\circ\Bigr]
    \le\sum_j\{\E[(\omega_{jj}^\circ)^2]\}^{1/2}
    \lesssim\sum_j J^{-1}=1.
\]
For \eqref{eq:gen-within-group-weighted-first}, we use (a) Cauchy--Schwarz with \(\sum_{k\in g_-(j)}\omega_{jk}^\circ\le1\) and (b) \(\omega_{jk}^\circ=u_k(\xi_j)\omega_{jj}^\circ\le\omega_{jj}^\circ\), which follows from \eqref{eq:gen-wg-weight-identity} and \(u_k\le1\). This gives
\[
    \Bigl(\sum_{k\in g_-(j)}\omega_{jk}^\circ\|\xi_k\|^2\Bigr)^2
    \underset{\text{(a)}}{\le}\sum_{k\in g_-(j)}\omega_{jk}^\circ\|\xi_k\|^4
    \underset{\text{(b)}}{\le}\sum_{k\in g_-(j)}\omega_{jj}^\circ\|\xi_k\|^4.
\]
After taking expectations, we use Cauchy--Schwarz in (a). In (b), we use the bound \eqref{eq:gen-within-group-self-weight-L2} with \(q=0\), the moment bound \eqref{eq:gen-subg-max-moment} in \Cref{lem:gen-subg-vectors} with \(N=1\) and \(p=8\), and \(|g_-(j)|\le J\). This gives
\[
    \sum_{k\in g_-(j)}\E[\omega_{jj}^\circ\|\xi_k\|^4]
    \underset{\text{(a)}}{\le}\sum_{k\in g_-(j)}\{\E[(\omega_{jj}^\circ)^2]\E[\|\xi_k\|^8]\}^{1/2}
    \underset{\text{(b)}}{\lesssim} d^2.\qedhere
\]
\end{proof}

\begin{lemma}[Second Moments of Within-Group Averages]
\label{lem:gen-within-group-average}
Suppose \Cref{ass:gen-basic} and \Cref{ass:gen-wellsep}(ii) hold. For \(n\) large, uniformly over \(j\), we have
\begin{align}
    \text{(i)}\quad
    \E\Bigl[\Bigl\|\sum_{k\in g(j)}\omega_{jk}^\circ(\xi_k-\gamma\Sigma_k\xi_j)\Bigr\|^2\Bigr]
    &\lesssim d\rho_n^2,\label{eq:gen-group-vector-average}\\
    \text{(ii)}\quad
    \E\Bigl[\Bigl|\sum_{k\in g_-(j)}\omega_{jk}^\circ\zeta_k(\xi_j;W)\Bigr|^2\Bigr]
    &\lesssim \rho_n^2
    \label{eq:gen-group-quadratic-average}
\end{align}
for every \(\mathcal F_j\)-measurable \(W\) with \(\|W\|_{\op}\le C_W\). The constant in (ii) may depend on \(C_W\).
\end{lemma}

\begin{proof}
\emph{Step 1. Sums over \(g_-(j)\) in (i) and (ii).}
For \(k\in g_-(j)\), we take
\[
    \phi_k=\frac{\xi_k-\gamma\Sigma_k\xi_j}{\sqrt d}
    \qquad\text{or}\qquad
    \phi_k=\zeta_k(\xi_j;W),
\]
with \(W\) as in (ii).

We first verify the second-moment condition \eqref{eq:gen-centering-hypothesis} for both choices of \(\phi_k\). For (i), we apply \eqref{eq:gen-kernel-tilted-moments} in \Cref{lem:gen-tilted-kernel-subg} with \(p=1\). For (ii), we apply \eqref{eq:gen-tilted-quadratic-second} in \Cref{lem:gen-gaussian-comparison} with \(\|W\|_{\op}\le C_W\). Since \(\gamma d=\kappa\), we obtain
\begin{align*}
    d^{-1}\E_{k,\xi_j}[\|\xi_k-\gamma\Sigma_k\xi_j\|^2]
    &\lesssim d^{-1}(d+\gamma\|\xi_j\|^2+\gamma^2\|\xi_j\|^2)
      \lesssim1+\|\xi_j\|^2/d,\\
    \E_{k,\xi_j}[\zeta_k(\xi_j;W)^2]&\lesssim(1+\|\xi_j\|^2/d)^2.
\end{align*}
For either choice, we add and subtract \(\pi_j\bar\phi_j\) in (a) and use \eqref{eq:gen-centering-rate} in \Cref{lem:gen-conditional-centering} with \(A=C\) and \(q=2\), together with \(\pi_j\le1\). In (b), we use that \(\bar\phi_j\) is a convex combination of the tilted means by \eqref{eq:gen-tilted-weight-average}. To bound their norms uniformly over \(k\in g_-(j)\), we use \eqref{eq:gen-tilted-mean-comparison} for (i) and \eqref{eq:gen-tilted-quadratic-comparison} for (ii), both in \Cref{lem:gen-gaussian-comparison}. In (c), we integrate over \(\xi_j\) using \eqref{eq:gen-xi-exp-moment} with \(q=1\) and \(a=2C_0\) to obtain
\begin{align}
    \E\Bigl[\Bigl\|\sum_{k\in g_-(j)}\omega_{jk}^\circ\phi_k\Bigr\|^2\Bigr]
    &\underset{\text{(a)}}{\lesssim} J^{-1}+\E[\|\bar\phi_j\|^2]\notag\\
    &\underset{\text{(b)}}{\lesssim} J^{-1}+\sigma^2\E\bigl[(1+\|\xi_j\|^2/d)e^{2C_0\gamma(d+\|\xi_j\|^2)}\bigr]\notag\\
    &\underset{\text{(c)}}{\lesssim} J^{-1}+\sigma^2\asymp\rho_n^2.
    \label{eq:gen-group-average-rate}
\end{align}
For \(\phi_k=\zeta_k(\xi_j;W)\), this proves \eqref{eq:gen-group-quadratic-average}.

\emph{Step 2. Adding cell \(j\) in (i).} For the vector sum in \eqref{eq:gen-group-vector-average}, we split off the summand with \(k=j\), which leaves a sum over \(g_-(j)\). In (a), we multiply \eqref{eq:gen-group-average-rate} by \(d\) to undo the normalization by \(\sqrt d\) and use \(\|I_d-\gamma\Sigma_j\|_{\op}\le1\) for \(k=j\). In (b), we apply \eqref{eq:gen-within-group-self-weight-L2} in \Cref{lem:gen-within-group-weight-bounds} with \(q=1\) to obtain
\begin{align*}
    \E\Bigl[\Bigl\|\sum_{k\in g(j)}\omega_{jk}^\circ(\xi_k-\gamma\Sigma_k\xi_j)\Bigr\|^2\Bigr]
    &\underset{\text{(a)}}{\lesssim} d\rho_n^2+\E[(\omega_{jj}^\circ)^2\|\xi_j\|^2]\\
    &\underset{\text{(b)}}{\lesssim} d\rho_n^2+d/J^2\lesssim d\rho_n^2.
    \qedhere
\end{align*}
\end{proof}

\subsection{The Linear Coefficient of SURE under Group Structure}
\label{sec:gen-trace-groups}

At \((\hat\beta^\circ,\Sigma)\), the coefficient of \(\alpha\) in \eqref{eq:sure-quadratic} is \(2\mathcal D^\circ\). We show that \(\mathcal D^\circ\) is close to \(-T\) by bounding \(\mathcal D^\circ+T\). To do so, we approximate \(H_j^\circ\) by a matrix that depends only on \(\xi_j\), which lets us apply \eqref{eq:gen-group-quadratic-average} in \Cref{lem:gen-within-group-average}.

\begin{lemma}[Concentration of \(H_j^\circ\)]
\label{lem:gen-covariance-average}
Suppose \Cref{ass:gen-basic,ass:gen-wellsep} hold and \(Jd(d+\log(Jd))/n\to0\). With \(\bar\omega_{jk}\) as in \eqref{eq:gen-tilted-weight-average}, let
\[
    \bar\Gamma_j \coloneqq \gamma\sum_{k\in g_-(j)}\bar\omega_{jk}\Sigma_k,
    \qquad
    \bar H_j \coloneqq (I_d-\bar\Gamma_j)^{-1}.
\]
Then, for \(n\) large, \(\bar H_j\) exists for every \(j\), and we have
\begin{equation}
    \sum_{j=1}^J\lVert H_j^\circ-\bar H_j\rVert_F^2=O_p(d^{-1}).
    \label{eq:gen-cov-inverse-rate}
\end{equation}
\end{lemma}

\begin{proof}
\emph{Step 1. Decomposing \(\Gamma_j^\circ-\bar\Gamma_j\).} Both \(\bar\Gamma_j\) and \(\Gamma_j^\circ\) are convex combinations of the matrices \(\gamma\Sigma_k\), which satisfy \(0\preceq\gamma\Sigma_k\preceq I_d/2\) for \(n\) large. Thus \(H_j^\circ\) and \(\bar H_j\) exist, have operator norm at most two, and satisfy
\begin{equation}
    \|H_j^\circ-\bar H_j\|_F
    =\|H_j^\circ(\Gamma_j^\circ-\bar\Gamma_j)\bar H_j\|_F
    \le4\|\Gamma_j^\circ-\bar\Gamma_j\|_F.
    \label{eq:gen-inverse-difference}
\end{equation}
For every \(k\), set \(\phi_k=\gamma(\Sigma_k-\Sigma_j)\), so that \(\phi_j=0\). For \(k\in g_-(j)\), we have \(\E_{k,\xi_j}[\phi_k]=\phi_k\) in \eqref{eq:gen-centering-fubini}. Thus \eqref{eq:gen-tilted-weight-average} gives \(\bar\phi_j=\bar\Gamma_j-\gamma\Sigma_j\).
Separating cells in \(g(j)\) from the others and using \(\sum_{k\in g(j)}\omega_{jk}^\circ=\pi_j\) gives
\begin{align*}
    \Gamma_j^\circ-\bar\Gamma_j
    &=\sum_k\omega_{jk}^\circ(\phi_k-\bar\phi_j)\\
    &=\underbrace{\sum_{k\in g_-(j)}\omega_{jk}^\circ\phi_k-\pi_j\bar\phi_j}_{\Delta_{1j}}
    +\underbrace{\sum_{k\notin g(j)}\omega_{jk}^\circ(\phi_k-\bar\phi_j)}_{\Delta_{2j}}.
\end{align*}

\emph{Step 2. Bounding \(\Delta_{1j}\) and \(\Delta_{2j}\).} Stacking the entries of \(\phi_k\) gives a vector whose squared Euclidean norm is \(\|\phi_k\|_F^2\lesssim d\gamma^2\lesssim1/d\). Applying \eqref{eq:gen-centering-rate} in \Cref{lem:gen-conditional-centering} with \(A=C/d\) and \(q=0\) and summing over \(j\) gives
\begin{equation}
    \sum_j\E[\|\Delta_{1j}\|_F^2]
    \lesssim\sum_j\frac1{Jd}=\frac1d.
    \label{eq:gen-cov-average-centering}
\end{equation}
To bound \(\Delta_{2j}\), we use \(\|\phi_k-\bar\phi_j\|_F\lesssim d^{-1/2}\) and \(\sum_{k\notin g(j)}\omega_{jk}^\circ=1-\pi_j\). On \(\mathcal E_\xi\), the bounds in \eqref{eq:gen-cross-group-weight-bound} and \eqref{eq:gen-cross-group-negligible} in \Cref{lem:gen-cross-group-weights} with \(C_1=C_\xi\) and \(m=1/2\) give
\begin{equation}
    \sum_j\|\Delta_{2j}\|_F^2
    \lesssim \frac1d\sum_j(1-\pi_j)^2
    \le\frac Jd\max_j(1-\pi_j)^2=o(1/d).
    \label{eq:gen-cov-outside-group}
\end{equation}
By \eqref{eq:gen-inverse-difference}, Markov's inequality applied to \eqref{eq:gen-cov-average-centering}, and \eqref{eq:gen-cov-outside-group} with \(\P(\mathcal E_\xi)\to1\), we obtain
\[
    \sum_j\|H_j^\circ-\bar H_j\|_F^2
    \le32\sum_j(\|\Delta_{1j}\|_F^2+\|\Delta_{2j}\|_F^2)
    =O_p(d^{-1}).
    \qedhere
\]
\end{proof}

\begin{lemma}[Bound on \(\mathcal D^\circ+T\)]
\label{lem:gen-oracle-trace-multiplier}
Suppose \Cref{ass:gen-basic,ass:gen-wellsep} hold and \(Jd(d+\log(Jd))/n\to0\). Then we have
\begin{equation}
    \frac{\mathcal D^\circ+T}{T}
    =\frac{\sigma^2}{T}\sum_{j=1}^J\tr(\Sigma_jP_j^\circ)
    =O_p\left(\frac1J+\frac{\rho_n}{d}+\frac1d\sqrt{\frac{r^\circ(1)}{T}}\right).
    \label{eq:gen-oracle-trace-multiplier}
\end{equation}
\end{lemma}

\begin{proof}
The first equality in \eqref{eq:gen-oracle-trace-multiplier} follows from \eqref{eq:gen-trace-term} with \(V=\Sigma\). By \Cref{ass:gen-basic}(ii), the bounds in \eqref{eq:gen-range-bounds}, and Step~1 of the proof of \Cref{lem:gen-covariance-average}, we have
\begin{equation}
    \|\Sigma_j\|_{\op}\le\bar\lambda,\quad
    \|I_d-\gamma\Sigma_k\|_{\op}\le1,\quad \|\Omega_k\|_{\op}\le2\gamma,\quad
    \|H_j^\circ\|_{\op}+\|\bar H_j\|_{\op}\le4.
    \label{eq:gen-trace-mult-norms}
\end{equation}

\emph{Step 1. Expanding \(\tr(\Sigma_jP_j^\circ)\).} We evaluate \(g_{jk}\) and \(\theta_k\) from Appendix~\ref{sec:derivatives} at \((\hat\beta^\circ,\Sigma)\). By \eqref{eq:debiased-errors} and \eqref{eq:shift-equation}, we have
\begin{align*}
    g_{jk}&=\sigma^{-2}\Omega_k(\hat\beta_k^\circ-\hat\beta_j^\circ),\\
    \theta_k&=\hat\beta_k^\circ-\hat\beta_j^\circ-(I_d-\gamma\Sigma_k)s_j^\circ
    =e_{jk}-(I_d-\gamma\Sigma_k)(\tilde\beta_j^\circ-\beta_j).
\end{align*}
We substitute the second formula for \(P_j^\circ\) in \eqref{eq:gen-Pj-split} of \Cref{lem:gen-weight-derivatives} into \(\sigma^2\tr(\Sigma_jP_j^\circ)\). Expanding \(\Gamma_j^\circ\), using \(\tr(W\theta_kg_{jk}')=g_{jk}'W\theta_k\), and separating the term \(k=j\), for which \(g_{jj}=0\), gives
\begin{equation}
    \begin{aligned}
        \sigma^2\tr(\Sigma_jP_j^\circ)
        &=\sigma^2\omega_{jj}^\circ\tr\{\Sigma_jH_j^\circ(I_d-\gamma\Sigma_j)\}\\
        &\quad+\sum_{k\ne j}\omega_{jk}^\circ
        \underbrace{\sigma^2\{g_{jk}'\Sigma_jH_j^\circ\theta_k
          -\gamma\tr(\Sigma_jH_j^\circ\Sigma_k)\}}_{\mu_{jk}}.
    \end{aligned}
    \label{eq:gen-trace-row-expand}
\end{equation}
On \(\mathcal E_\xi\), we have \(\max_k\|\hat\beta_k^\circ\|\lesssim\sqrt d\) by \Cref{ass:gen-wellsep}(i) and \eqref{eq:gen-xi-event-bound}. By \eqref{eq:gen-trace-mult-norms} and the formula for \(s_j\) in \eqref{eq:pooled-shift} at \((\hat\beta^\circ,\Sigma)\), we have
\begin{align*}
    \|s_j^\circ\|+\|\theta_k\|&\lesssim\max_\ell\|\hat\beta_\ell^\circ\|\lesssim\sqrt d,\\
    |\mu_{jk}|&\lesssim\sigma^2\|g_{jk}\|\|\theta_k\|+\sigma^2\gamma d
    \lesssim\gamma d\lesssim1.
\end{align*}
In \eqref{eq:gen-trace-row-expand}, we use \(|\tr(W)|\le d\|W\|_{\op}\) for the first term and \(|\mu_{jk}|\lesssim1\) with \(\sum_{k\notin g(j)}\omega_{jk}^\circ=1-\pi_j\) for the terms with \(k\notin g(j)\). Thus we obtain
\begin{equation}
    \sigma^2\omega_{jj}^\circ|\tr\{\Sigma_jH_j^\circ(I_d-\gamma\Sigma_j)\}|
    +\sum_{k\notin g(j)}\omega_{jk}^\circ|\mu_{jk}|
    \lesssim \sigma^2d\omega_{jj}^\circ+1-\pi_j.
    \label{eq:gen-trace-outside-group}
\end{equation}

\emph{Step 2. Approximating the sum over \(g_-(j)\) in \eqref{eq:gen-trace-row-expand}.} For \(k\in g_-(j)\), we have \(\beta_k=\beta_j\), so \(g_{jk}=\sigma^{-1}\Omega_k(\xi_k-\xi_j)\) and \(e_{jk}=\sigma(\xi_k-\gamma\Sigma_k\xi_j)\). Substituting these expressions into \(\mu_{jk}\) and collecting terms into \(\zeta_k\), defined in \eqref{eq:gen-zeta-definition} of \Cref{lem:gen-gaussian-comparison}, gives
\begin{align*}
    \mu_{jk}&=\sigma^2\zeta_k(\xi_j;\Sigma_jH_j^\circ)\\
    &\quad-\sigma(\xi_k-\xi_j)'\Omega_k\Sigma_jH_j^\circ (I_d-\gamma\Sigma_k)(\tilde\beta_j^\circ-\beta_j).
\end{align*}
The matrix \(H_j^\circ\) depends on the errors in all cells. To apply \eqref{eq:gen-group-quadratic-average} in \Cref{lem:gen-within-group-average}, we replace \(H_j^\circ\) in \(\zeta_k\) by the \(\mathcal F_j\)-measurable matrix \(\bar H_j\). Let
\[
    \phi_{jk}=\zeta_k(\xi_j;\Sigma_j\bar H_j),\qquad
    \chi_j=1+\frac{\|\xi_j\|^2+\sum_{k\in g_-(j)}\omega_{jk}^\circ\|\xi_k\|^2}{d}.
\]
By the linearity of \(\zeta_k(t;W)\) in \(W\), \eqref{eq:gen-zeta-pointwise} in \Cref{lem:gen-gaussian-comparison}, and \(\gamma d=\kappa\), we obtain
\begin{align}
    |\zeta_k(\xi_j;\Sigma_jH_j^\circ)-\phi_{jk}|
    &=|\zeta_k(\xi_j;\Sigma_j(H_j^\circ-\bar H_j))|\notag\\
    &\lesssim\|H_j^\circ-\bar H_j\|_{\op}\{1+(\|\xi_j\|^2+\|\xi_k\|^2)/d\}.
    \label{eq:gen-trace-zeta-difference}
\end{align}
In (a), we sum \eqref{eq:gen-trace-zeta-difference} with weights \(\omega_{jk}^\circ\) and use \(\|\cdot\|_{\op}\le\|\cdot\|_F\). In (b), we use \(\gamma=\kappa/d\) and \(\|\xi_k-\xi_j\|/\sqrt d\lesssim1+(\|\xi_j\|^2+\|\xi_k\|^2)/d\), and sum with weights \(\omega_{jk}^\circ\) as in (a). This gives
\begin{align}
    \sum_{k\in g_-(j)}\omega_{jk}^\circ
    |\zeta_k(\xi_j;\Sigma_jH_j^\circ)-\phi_{jk}|
    &\underset{\text{(a)}}{\lesssim}\chi_j\|H_j^\circ-\bar H_j\|_F,\label{eq:gen-trace-zeta-average}\\
    \gamma\sum_{k\in g_-(j)}\omega_{jk}^\circ\|\xi_k-\xi_j\|
    &\underset{\text{(b)}}{\lesssim}\chi_j/\sqrt d.
    \label{eq:gen-trace-xi-average}
\end{align}
On \(\mathcal E_\xi\), the inequality in \eqref{eq:gen-trace-outside-group} bounds the contributions of \(k=j\) and \(k\notin g(j)\) in \eqref{eq:gen-trace-row-expand}. For \(k\in g_-(j)\), we replace \(\mu_{jk}\) by \(\sigma^2\phi_{jk}\) and bound the error using \eqref{eq:gen-trace-mult-norms} and \eqref{eq:gen-trace-zeta-average}--\eqref{eq:gen-trace-xi-average}. Thus we obtain
\begin{equation}
    \begin{aligned}
        \Bigl|\sigma^2\tr(\Sigma_jP_j^\circ)-\sigma^2\underbrace{\sum_{k\in g_-(j)}\omega_{jk}^\circ\phi_{jk}}_{\Phi_j}\Bigr|
        &\lesssim \sigma^2d\omega_{jj}^\circ+1-\pi_j\\
        &\quad+\sigma^2\chi_j\left(\|H_j^\circ-\bar H_j\|_F+
        \frac{\|\tilde\beta_j^\circ-\beta_j\|}{\sigma\sqrt d}\right).
    \end{aligned}
    \label{eq:gen-trace-mult-in}
\end{equation}

\emph{Step 3. Summing over cells.} By \eqref{eq:gen-xi-subg} in \Cref{lem:gen-preliminary-estimates} and \eqref{eq:gen-within-group-weighted-first} in \Cref{lem:gen-within-group-weight-bounds}, \(\E[\chi_j^2]\lesssim1\). By \eqref{eq:gen-within-group-self-weight-L2} in \Cref{lem:gen-within-group-weight-bounds} with \(q=0\), we have \(\sum_j\omega_{jj}^\circ=O_p(1)\).
Since \(W=\Sigma_j\bar H_j\) is \(\mathcal F_j\)-measurable with \(\|W\|_{\op}\le2\bar\lambda\), the bound \eqref{eq:gen-group-quadratic-average} in \Cref{lem:gen-within-group-average} applies to \(\Phi_j\) in \eqref{eq:gen-trace-mult-in} and gives
\[
    \E[|\Phi_j|]
    \le\{\E[|\Phi_j|^2]\}^{1/2}
    \lesssim\rho_n.
\]
Markov's inequality bounds \(\sum_j\chi_j^2\) and \(\sum_j|\Phi_j|\). For \(\sum_j(1-\pi_j)\), we use \eqref{eq:gen-cross-group-weight-bound} and \eqref{eq:gen-cross-group-negligible} in \Cref{lem:gen-cross-group-weights} with \(m=1\) on \(\mathcal E_\xi\), whose probability tends to one. This gives
\begin{align}
    \sum_j\chi_j^2&=O_p(J),&
    \sigma^2\sum_j|\Phi_j|&=O_p(J\sigma^2\rho_n),\label{eq:gen-trace-group-sums}\\
    \sum_j\omega_{jj}^\circ&=O_p(1),&
    \sum_j(1-\pi_j)&=o_p(J/n)=o_p(\sigma^2).
    \label{eq:gen-trace-weight-sums}
\end{align}
In (a), we sum \eqref{eq:gen-trace-mult-in} on \(\mathcal E_\xi\), apply Cauchy--Schwarz to the sums weighted by \(\chi_j\), and use \(\sum_j\|\tilde\beta_j^\circ-\beta_j\|^2=r^\circ(1)\). In (b), we use \eqref{eq:gen-trace-group-sums}--\eqref{eq:gen-trace-weight-sums} and \eqref{eq:gen-cov-inverse-rate} in \Cref{lem:gen-covariance-average}. In (c), we use \eqref{eq:gen-T-scale} and \(J^{-1/2}\le\rho_n\). This gives
\begin{align*}
    |\mathcal D^\circ+T|
    &\underset{\text{(a)}}{\lesssim}
    \sum_j\left\{\sigma^2|\Phi_j|+\sigma^2d\omega_{jj}^\circ+1-\pi_j\right\}\\
    &\quad+\sigma^2\Bigl(\sum_j\chi_j^2\Bigr)^{1/2}
    \left\{\Bigl(\sum_j\|H_j^\circ-\bar H_j\|_F^2\Bigr)^{1/2}
    +\frac{\sqrt{r^\circ(1)}}{\sigma\sqrt d}\right\}\\
    &\underset{\text{(b)}}{=}O_p\left\{J\sigma^2\rho_n+\sigma^2d+\sigma^2\sqrt{J/d}
       +\sigma\sqrt{Jr^\circ(1)/d}\right\}\\
    &\underset{\text{(c)}}{=}T\cdot O_p\left(\frac1J+\frac{\rho_n}{d}+\frac1d\sqrt{\frac{r^\circ(1)}{T}}\right).
    \qedhere
\end{align*}
\end{proof}

\subsection{The Linear Coefficient of SURE minus Loss without Group Structure}
\label{sec:gen-sure-nogroups}

By \eqref{eq:gen-infeasible-sure-loss}, the coefficient of \(\alpha\) in \(\widehat r^\circ(\alpha)-r^\circ(\alpha)\) is \(2R_1^\circ\). We bound the mean and variance of \(R_1^\circ\) in \Cref{lem:gen-oracle-observation-stein,lem:gen-oracle-sure-fluct}, which replace Stein's identity and the Gaussian Poincar\'e inequality in the proof of \Cref{lem:sure-linear-bound}. Neither result uses \Cref{ass:gen-wellsep}.
In the notation of \Cref{lem:gen-approx-stein,lem:gen-efron-stein-smooth}, we take \(Z_i=G_j^{-1}X_i\eps_i\) for \(i\in\calI_j\). Under \Cref{ass:gen-basic}, the \(Z_i\) are independent and centered and have finite fourth moments by \eqref{eq:gen-error-moments} in \Cref{lem:gen-preliminary-estimates}. By \eqref{eq:gen-cell-regression}, we have
\begin{equation}
    U_j=\sum_{i\in\calI_j}Z_i=\hat\beta_j^\circ-\beta_j,\qquad
    \sum_{i\in\calI_j}\Var(Z_i)=\sigma^2\Sigma_j.
    \label{eq:gen-observation-blocks}
\end{equation}

\begin{lemma}[Mean of \(R_1^\circ\)]
\label{lem:gen-oracle-observation-stein}
Suppose \Cref{ass:gen-basic} holds. For sufficiently large \(n\), we have
\begin{equation}
    \frac{|\E[R_1^\circ]|}{T}\lesssim\sigma\log^{3/2}(Jd).
    \label{eq:gen-observation-stein-bias}
\end{equation}
\end{lemma}

\begin{proof}
\emph{Step 1. Rewriting \(R_1^\circ\) for the approximate Stein identity.}
Let \(f_j(b)=s_j(\beta+b,\Sigma)\). Then \eqref{eq:gen-observation-blocks} and \eqref{eq:shift-sure-terms} give \(f_j(U)=s_j^\circ\) and \(\partial_{b_j}f_j(U)=P_j^\circ-I_d\). Substituting these identities into the definition of \(R_1\) in \eqref{eq:sure-loss-difference} at \((\hat\beta^\circ,\Sigma)\) gives
\begin{equation}
    R_1^\circ=\sum_j\Bigl\{\tr\bigl(\sigma^2\Sigma_j\partial_{b_j}f_j(U)\bigr)
        -\langle f_j(U),U_j\rangle\Bigr\}.
    \label{eq:gen-stein-representation}
\end{equation}
The functions \(f_j\) are smooth by \Cref{lem:gen-weight-derivatives}. For each fixed, sufficiently large \(n\), the bounds \eqref{eq:gen-standing-shift}--\eqref{eq:gen-standing-jacobian} in \Cref{lem:gen-standing-bounds}, applied with \(\log(Jd)\) in place of \(\Lambda\), hold uniformly in \(b\) for \(f_j\) and its block Jacobian.

\emph{Step 2. Second derivatives and third moments.}
Since \(f_j(b)\) differs from \(\tilde\beta_j(\beta+b,\Sigma)\) by the affine term \(\beta_j+b_j\), the two have the same second derivative in \(b_j\). We bound \(\mathcal B_j\) by \eqref{eq:gen-oracle-second-tilde} in \Cref{lem:gen-scaled-derivatives} and the third moments of \(Z_i\) by \eqref{eq:gen-design-sum} and \eqref{eq:gen-error-moments} in \Cref{lem:gen-preliminary-estimates} with \(q=p=3\) to obtain
\begin{align}
    \mathcal B_j=\sup_b\|\partial_{b_j}^2 f_j(b)\|_{\op}&\lesssim\sigma^{-1}\sqrt\gamma\log^{3/2}(Jd),\label{eq:gen-stein-second-derivative}\\
    \sum_{i\in\calI_j}\E[\|Z_i\|^3]
    &=\sum_{i\in\calI_j}\|G_j^{-1}X_i\|^3\E[|\eps_i|^3]
    \lesssim d^{3/2}\sigma^4.
    \label{eq:gen-stein-third-moments}
\end{align}
We use (a) the bound \eqref{eq:gen-approx-stein} in \Cref{lem:gen-approx-stein} applied to \eqref{eq:gen-stein-representation}, (b) the estimates \eqref{eq:gen-stein-second-derivative}--\eqref{eq:gen-stein-third-moments}, and (c) \(\gamma d=\kappa\) and \eqref{eq:gen-T-scale}. This gives
\begin{align*}
    |\E[R_1^\circ]|&\underset{\text{(a)}}{\lesssim}\sum_j\mathcal B_j\sum_{i\in\calI_j}\E[\|Z_i\|^3]\\
    &\underset{\text{(b)}}{\lesssim} J\sigma^{-1}\sqrt\gamma\log^{3/2}(Jd)\,d^{3/2}\sigma^4
    \underset{\text{(c)}}{\lesssim} T\sigma\log^{3/2}(Jd).
    \qedhere
\end{align*}
\end{proof}

\begin{lemma}[Variance of \(R_1^\circ\)]
\label{lem:gen-oracle-sure-fluct}
Suppose \Cref{ass:gen-basic} holds and \(\log J\lesssim d\). For sufficiently large \(n\), we have
\begin{equation}
    \frac{\Var(R_1^\circ)}{T^2}\lesssim\frac{\log^3(Jd)}{d\sqrt J}+\sigma^2\log^4(Jd).
    \label{eq:gen-oracle-sure-fluct-bound}
\end{equation}
\end{lemma}

\begin{proof}
Let \(F(b)=R_1(\beta+b,\Sigma)\), so \(F(U)=R_1^\circ\). By \Cref{lem:gen-weight-derivatives}, \(s_j\) and \(\partial_{b_j}s_j\) are smooth. For each fixed, sufficiently large \(n\), the bounds \eqref{eq:gen-standing-shift}--\eqref{eq:gen-standing-jacobian} in \Cref{lem:gen-standing-bounds}, applied with \(\log(Jd)\) in place of \(\Lambda\), hold uniformly in \(b\) for both functions. Thus \(F\) is smooth with at most linear growth by \eqref{eq:shift-sure-terms}. Since \(U\) has finite second moments, \(F(U)\) is square integrable. We apply \eqref{eq:gen-efron-stein-smooth} in \Cref{lem:gen-efron-stein-smooth} with cells as blocks.

\emph{Step 1. First sum in \eqref{eq:gen-efron-stein-smooth}.} In (a), we use \eqref{eq:gen-observation-blocks} with \(\Sigma_j\preceq\bar\lambda I_d\). In (b), we apply \eqref{eq:gen-sure-gradient-every-b} in \Cref{lem:gen-oracle-sure-deterministic-derivatives} and use \(\E[\sum_j\|U_j\|^2]=T\) by \eqref{eq:gen-Q0-rate} in \Cref{lem:gen-preliminary-estimates}. In (c), we use \eqref{eq:gen-T-scale} and \(\log(Jd)\ge1\). This gives
\begin{align}
    \sum_j\E[\nabla_{b_j}F(U)'\Var(U_j)\nabla_{b_j}F(U)]
    &\underset{\text{(a)}}{\le}\sigma^2\bar\lambda\,\E\Bigl[\sum_j\|\nabla_{b_j}F(U)\|^2\Bigr]\notag\\
    &\underset{\text{(b)}}{\lesssim}\sigma^2\sqrt J\{Jd\sigma^2\log^3(Jd)+\log^2(Jd) T\}\notag\\
    &\underset{\text{(c)}}{\lesssim} dJ^{3/2}\sigma^4\log^3(Jd).
    \label{eq:gen-efron-gradient-sum}
\end{align}

\emph{Step 2. Second sum in \eqref{eq:gen-efron-stein-smooth}.} Omitting \(Z_i\) from \(U\) gives \(U^{(i)}\), the conditional mean of \(U\) given all errors except \(\eps_i\). We use (a) conditional Jensen's inequality, (b) \eqref{eq:gen-subg-max-moment} in \Cref{lem:gen-subg-vectors} applied to \(\xi_1,\dots,\xi_J\) with \(N=J\) and \(p=4\), together with \(U_k=\sigma\xi_k\), and (c) \(\log J\lesssim d\). This gives
\[
    \E\Bigl[\max_{k\in[J]}\|U_k^{(i)}\|^4\Bigr]
    \underset{\text{(a)}}{\le}\E\Bigl[\max_{k\in[J]}\|U_k\|^4\Bigr]
    \underset{\text{(b)}}{\lesssim}\sigma^4(d+\log J)^2\underset{\text{(c)}}{\lesssim}\sigma^4 d^2.
\]
For \(i\in\calI_j\), let \(\mathcal H_i\) be the supremum of \(\|\nabla_{b_j}^2F\|_{\op}\) along the segment from \(U^{(i)}\) to \(U\). Since \(b\mapsto\max_k\|b_k\|\) is convex, its maximum on this segment occurs at an endpoint. Thus the right-hand side of \eqref{eq:gen-sure-hessian-bound} at \(\beta+b\) is bounded by the larger of its values at \(\beta+U^{(i)}\) and \(\beta+U\). Applying \eqref{eq:gen-sure-hessian-bound} in \Cref{lem:gen-oracle-sure-deterministic-derivatives} at \(\beta+b\) for each \(b\) on this segment and using the preceding display gives
\begin{align}
    \E[\mathcal H_i^4]
    &\lesssim J^2\Bigl\{\log^8(Jd)+\frac{\gamma^2\log^6(Jd)}{\sigma^4}
        \E\Bigl[\max_k\|U_k^{(i)}\|^4+\max_k\|U_k\|^4\Bigr]\Bigr\}\notag\\
    &\lesssim J^2\{\log^8(Jd)+(\gamma d)^2\log^6(Jd)\}\lesssim J^2\log^8(Jd).
    \label{eq:gen-efron-hessian-moment}
\end{align}
For \(i\in\calI_j\), we substitute \(Z_i=G_j^{-1}X_i\eps_i\) and \(\|A_i\|_{\op}=\tau_i^2\|G_j^{-1}X_i\|^2\) into the second sum of \eqref{eq:gen-efron-stein-smooth}. We use (a) Cauchy--Schwarz and \eqref{eq:gen-error-moments} in \Cref{lem:gen-preliminary-estimates} with \(p=8\), and (b) the bound \eqref{eq:gen-efron-hessian-moment} to obtain
\begin{align}
    \|G_j^{-1}X_i\|^4\E[\mathcal H_i^2(\eps_i^4+\tau_i^2\eps_i^2)]
    &\underset{\text{(a)}}{\lesssim}\|G_j^{-1}X_i\|^4\{\E[\mathcal H_i^4]\}^{1/2}\notag\\
    &\underset{\text{(b)}}{\lesssim} J\log^4(Jd)\|G_j^{-1}X_i\|^4.
    \label{eq:gen-efron-hessian-cell}
\end{align}
Summing \eqref{eq:gen-efron-hessian-cell} over all observations and using \eqref{eq:gen-design-sum} in \Cref{lem:gen-preliminary-estimates} with \(q=4\) gives
\begin{equation}
    \begin{aligned}
        &\sum_j\sum_{i\in\calI_j}\E\bigl[\mathcal H_i^2\bigl(\|Z_i\|^4+\|A_i\|_{\op}\|Z_i\|^2\bigr)\bigr]\\
        &\qquad\lesssim J\log^4(Jd)\sum_j\sum_{i\in\calI_j}\|G_j^{-1}X_i\|^4
        \lesssim J^2d^2\sigma^6\log^4(Jd).
    \end{aligned}
    \label{eq:gen-efron-hessian-sum}
\end{equation}
Substituting \eqref{eq:gen-efron-gradient-sum} and \eqref{eq:gen-efron-hessian-sum} into \eqref{eq:gen-efron-stein-smooth} in \Cref{lem:gen-efron-stein-smooth} and using \eqref{eq:gen-T-scale} gives
\[
    \frac{\Var(R_1^\circ)}{T^2}
    \lesssim\frac{dJ^{3/2}\sigma^4\log^3(Jd)+J^2d^2\sigma^6\log^4(Jd)}{T^2}
    \lesssim\frac{\log^3(Jd)}{d\sqrt J}+\sigma^2\log^4(Jd).\qedhere
\]
\end{proof}

%% file: appendix/general-perturbation.tex
\section{Covariance Estimation and Approximation Error}
\label{sec:gen-perturbation}

\subsection{Approximation Error}
\label{sec:gen-approx}

Let \(\Pi_j=X_jG_j^{-1}X_j'\) be the orthogonal projection onto the column space of \(X_j\). Since \(a_j=G_j^{-1}X_j'r_j\) by \eqref{eq:gen-cell-regression}, we have \(X_ja_j=\Pi_jr_j\), so the least squares decomposition of the approximation error is
\begin{equation}
    r_j=X_ja_j+\underbrace{(I_{n_j}-\Pi_j)r_j}_{q_j},
    \qquad X_j'q_j=0.
    \label{eq:gen-approx-projection}
\end{equation}
Let \(q\) stack the \(q_j\) across cells, with entry \(q_i\) for observation \(i\), and let \(\bar q\coloneqq\max_j\|q_j\|/\sqrt{n_j}\).

\begin{lemma}[Size of the Approximation Error]
\label{lem:gen-approx-error}
Suppose \Cref{ass:gen-basic}(ii) holds. Then, for every \(j\in[J]\), we have
\begin{equation}
    c_G\|a_j\|^2+\frac{\|q_j\|^2}{n_j}\le\bar r_{2,j}^2.
    \label{eq:gen-a-r-bound}
\end{equation}
If \Cref{ass:gen-approx-r} also holds, then we have
\begin{align}
    \max_j\|a_j\|+\bar q&\lesssim\sqrt d\,\sigma\rho_n,
    \label{eq:gen-approx-Ma}\\
    \|a\|^2&\lesssim T\rho_n^2.
    \label{eq:gen-approx-Sa}
\end{align}
\end{lemma}

\begin{proof}
We take squared norms in the decomposition of \(r_j\) in \eqref{eq:gen-approx-projection}. The cross term vanishes since \(X_j'q_j=0\), and the lower eigenvalue bound on \(G_j\) in \Cref{ass:gen-basic}(ii) gives
\begin{align*}
    n_j\bar r_{2,j}^2&=\|r_j\|^2=a_j'G_ja_j+\|q_j\|^2\\
    &\ge c_Gn_j\|a_j\|^2+\|q_j\|^2.
\end{align*}
Dividing by \(n_j\) gives \eqref{eq:gen-a-r-bound}. Combining this bound with \Cref{ass:gen-approx-r}, the identity \(\sigma\rho_n=n^{-1/2}+J/n\), and \eqref{eq:gen-T-scale} gives
\begin{align*}
    \max_j\|a_j\|+\bar q
    &\lesssim\max_j\bar r_{2,j}\lesssim\sqrt d\,(n^{-1/2}+J/n)
      =\sqrt d\,\sigma\rho_n,\\
    \|a\|^2&\le J\max_j\|a_j\|^2\lesssim Jd\sigma^2\rho_n^2\asymp T\rho_n^2.
    \qedhere
\end{align*}
\end{proof}

\subsection{Estimating the Covariances}
\label{sec:gen-cov-estimation}

By the model \eqref{eq:model}, the decomposition \eqref{eq:gen-cell-regression}, and \eqref{eq:gen-approx-projection}, the least squares residuals \(\hat\eps_i\coloneqq Y_i-X_i'\hat\beta_j\), \(i\in\calI_j\), satisfy
\begin{equation}
    \hat\eps_j=(\hat\eps_i)_{i\in\calI_j}
    =\underbrace{(I_{n_j}-\Pi_j)\eps_j}_{\hat\eps_j^\circ}
     +q_j.
    \label{eq:gen-residual-identity}
\end{equation}
We stack \(\hat\eps_j\) and \(\hat\eps_j^\circ\) across cells into \(\hat\eps\) and \(\hat\eps^\circ\), with entries \(\hat\eps_i\) and \(\hat\eps_i^\circ\). Since \(G_j=X_j'X_j\) and \(X_i'G_j^{-1}X_i\le h_n\), we have
\begin{equation}
    \sum_{i\in\calI_j}(G_j^{-1}X_i)(G_j^{-1}X_i)'=G_j^{-1},\qquad
    \max_{i\in\calI_j}\|G_j^{-1}X_i\|^2\le h_n\|G_j^{-1}\|_{\op}.
    \label{eq:gen-design-tilde}
\end{equation}

\begin{lemma}[Weighted Sums of Squared Residuals]
\label{lem:gen-ols-resid-quad}
Suppose \Cref{ass:gen-basic}(i) holds and the \(G_j\) are invertible. For any fixed nonnegative diagonal \(n\times n\) matrix \(D\) and \(y\ge0\), with probability at least \(1-2e^{-y}\), we have
\begin{equation}
    \Bigl|\sum_i D_{ii}\bigl\{(\hat\eps_i^\circ)^2-\E[(\hat\eps_i^\circ)^2]\bigr\}\Bigr|
    \le C\bigl\{\sqrt{y\|D\|_{\op}\tr(D)}+y\|D\|_{\op}\bigr\}.
    \label{eq:gen-ols-resid-quad}
\end{equation}
Moreover, for every \(j\in[J]\) and \(i\in\calI_j\), we have
\begin{equation}
    \bigl\lvert\E[(\hat\eps_i^\circ)^2]-\tau_i^2\bigr\rvert\lesssim X_i'G_j^{-1}X_i\le h_n.
    \label{eq:gen-ols-resid-bias}
\end{equation}
\end{lemma}

\begin{proof}
\emph{Step 1. The centered sum in \eqref{eq:gen-ols-resid-quad}.}
We stack the standardized errors \(\nu_i\) cell by cell into \(\nu\). Writing \(\hat\eps^\circ\) in \eqref{eq:gen-residual-identity} as a linear transformation of \(\nu\) and using \(\E[\nu\nu']=I_n\) gives
\begin{align*}
    \hat\eps^\circ&=B\nu,\qquad
    B=\diag(I_{n_j}-\Pi_j:j\in[J])\diag(\tau_i:i\in[n]),\\
    (\hat\eps^\circ)'D\hat\eps^\circ-\E[(\hat\eps^\circ)'D\hat\eps^\circ]
    &=\nu'B'DB\nu-\tr(B'DB).
\end{align*}
In (a), we use \(\|B\|_{\op}\le\bar\tau\), since each \(I_{n_j}-\Pi_j\) is an orthogonal projection and \(\tau_i\le\bar\tau\). In (b), we sum \(D_{ii}^2\le\|D\|_{\op}D_{ii}\) over \(i\). This gives
\begin{align*}
    \|B'DB\|_{\op}&\underset{\text{(a)}}{\le}\bar\tau^2\|D\|_{\op},\\
    \|B'DB\|_F^2&\le\bar\tau^4\|D\|_F^2
    \underset{\text{(b)}}{\le}\bar\tau^4\|D\|_{\op}\tr(D).
\end{align*}
Applying \eqref{eq:gen-hanson-wright-quantile} in \Cref{lem:gen-hanson-wright} to \(\nu'B'DB\nu\) and substituting the bounds on \(\|B'DB\|_{\op}\) and \(\|B'DB\|_F\) gives \eqref{eq:gen-ols-resid-quad}.

\emph{Step 2. Bounding \(\E[(\hat\eps_i^\circ)^2]-\tau_i^2\).}
Squaring \(\hat\eps_i^\circ\) in \eqref{eq:gen-residual-identity} and taking expectations eliminates cross products of independent centered errors. To bound the sum over \(m\) in the first line below, we use \(\sum_m(\Pi_j)_{im}^2=(\Pi_j)_{ii}\), which holds since \(\Pi_j^2=\Pi_j=\Pi_j'\), together with \(\tau_m^2\le\bar\tau^2\). This gives
\begin{align*}
    \E[(\hat\eps_i^\circ)^2]-\tau_i^2
    &=\sum_{m\in\calI_j}(\Pi_j)_{im}^2\tau_m^2-2(\Pi_j)_{ii}\tau_i^2,\\
    \bigl|\E[(\hat\eps_i^\circ)^2]-\tau_i^2\bigr|
    &\le3\bar\tau^2(\Pi_j)_{ii}=3\bar\tau^2 X_i'G_j^{-1}X_i.
    \qedhere
\end{align*}
\end{proof}

By Lemmas~5.2 and~5.4 of \citet{Vershynin-Matrices}, there is a \(1/4\)-net \(\mathcal V\) of the unit sphere in \(\R^d\) with \(|\mathcal V|\le9^d\) such that, for every symmetric \(d\times d\) matrix \(A\), we have
\begin{equation}
    \|A\|_{\op}\le2\max_{w\in\mathcal V}|w'Aw|.
    \label{eq:gen-ols-resid-net}
\end{equation}

\begin{prop}[Consistency of the Covariance Estimates]
\label{prop:gen-cov-raw}
Suppose \Cref{ass:gen-basic,ass:gen-approx-r} hold and \(Jd(d+\log J)/n\to0\). Then \(\Delta_n\) in \eqref{eq:gen-cov-event} satisfies
\begin{equation}
    \Delta_n=O_p\bigl(\sigma\sqrt{d(d+\log J)}\bigr)=o_p(1).
    \label{eq:gen-cov-raw-rate}
\end{equation}
In particular, \(\P(\mathcal E_\Sigma)\to1\). If \(\log J\lesssim d\), then \(\Delta_n=O_p(d\sigma)\).
\end{prop}

\begin{proof}
\emph{Step 1. Weights for each direction.}
For \(j\in[J]\) and \(w\in\mathcal V\), let \(D\) be the diagonal matrix with \(D_{ii}=\sigma^{-2}(w'G_j^{-1}X_i)^2\) for \(i\in\calI_j\) and \(D_{ii}=0\) otherwise. By \eqref{eq:gen-cell-regression} and the independence of the errors in \Cref{ass:gen-basic}(i), replacing \(\hat\eps_i^2\) by \(\tau_i^2\) in the formula for \(\widehat\Sigma_j\) in \Cref{sec:estimation} yields \(\Sigma_j\). Thus we have
\begin{equation}
    w'(\widehat\Sigma_j-\Sigma_j)w=\sum_i D_{ii}(\hat\eps_i^2-\tau_i^2).
    \label{eq:gen-cov-raw-centered}
\end{equation}
Combining \eqref{eq:gen-design-tilde} with \eqref{eq:gen-design-sum} in \Cref{lem:gen-preliminary-estimates} and \(h_n\lesssim d\sigma^2\) from \Cref{ass:gen-basic}(iii) gives
\begin{equation}
    \tr(D)=\sigma^{-2}w'G_j^{-1}w\lesssim1,\qquad
    \|D\|_{\op}\le\sigma^{-2}h_n\|G_j^{-1}\|_{\op}\lesssim d\sigma^2.
    \label{eq:gen-cov-direction-weights}
\end{equation}

\emph{Step 2. Sum in \eqref{eq:gen-cov-raw-centered} with \(q=0\).}
For \(x\ge0\), let \(y=x+\log J+d\log9\). A union bound gives \eqref{eq:gen-ols-resid-quad} in \Cref{lem:gen-ols-resid-quad} simultaneously for all \(j,w\) with probability at least \(1-2\cdot9^dJe^{-y}=1-2e^{-x}\).
In (a), we add and subtract \(\E[(\hat\eps_i^\circ)^2]\) and apply \eqref{eq:gen-ols-resid-bias} in \Cref{lem:gen-ols-resid-quad} to \(\E[(\hat\eps_i^\circ)^2]-\tau_i^2\). In (b), we substitute the bounds on \(\tr(D)\) and \(\|D\|_{\op}\) from \eqref{eq:gen-cov-direction-weights} into \eqref{eq:gen-ols-resid-quad}. This gives
\begin{equation}
    \begin{aligned}
        \Bigl|\sum_i D_{ii}\{(\hat\eps_i^\circ)^2-\tau_i^2\}\Bigr|
        &\underset{\text{(a)}}{\le}
        \Bigl|\sum_i D_{ii}\{(\hat\eps_i^\circ)^2-\E[(\hat\eps_i^\circ)^2]\}\Bigr|
        +C h_n\tr(D)\\
        &\underset{\text{(b)}}{\lesssim}\sqrt{yd\sigma^2}+yd\sigma^2+h_n.
    \end{aligned}
    \label{eq:gen-cov-raw-bias}
\end{equation}
For fixed \(x\), we have \(yd\sigma^2\lesssim Jd(d+\log J)/n\to0\), and \(h_n\lesssim d\sigma^2\) by \Cref{ass:gen-basic}(iii). Thus the left side of \eqref{eq:gen-cov-raw-bias} is \(O_p(\sigma\sqrt{d(d+\log J)})=o_p(1)\) uniformly over \(j,w\).

\emph{Step 3. Restoring \(q\) in \(\hat\eps=\hat\eps^\circ+q\).}
Writing \(\|D^{1/2}\hat\eps^\circ\|^2=\sum_iD_{ii}\tau_i^2+\sum_iD_{ii}\{(\hat\eps_i^\circ)^2-\tau_i^2\}\), we bound the first sum by \(\bar\tau^2\tr(D)\) and the second by \eqref{eq:gen-cov-raw-bias}. Since \(D_{ii}=0\) outside cell \(j\), only \(q_j\) contributes to \(\|D^{1/2}q\|^2\). Using the bounds in \eqref{eq:gen-cov-direction-weights}, the cell sizes in \eqref{eq:gen-cell-count}, and \eqref{eq:gen-approx-Ma} in \Cref{lem:gen-approx-error}, we obtain the following bounds uniformly over \(j,w\):
\begin{align*}
    \|D^{1/2}\hat\eps^\circ\|^2&\le\bar\tau^2\tr(D)+o_p(1)=O_p(1),\\
    \|D^{1/2}q\|^2&\le\|D\|_{\op} n_j\bar q^2\lesssim d\bar q^2
    \lesssim d^2\sigma^2\rho_n^2=o(d^2\sigma^2).
\end{align*}
Expanding \(\hat\eps_i^2\) by \eqref{eq:gen-residual-identity} and applying Cauchy--Schwarz gives
\begin{equation}
    \Bigl|\sum_i D_{ii}\{\hat\eps_i^2-(\hat\eps_i^\circ)^2\}\Bigr|
    \le \|D^{1/2}q\|\bigl(2\|D^{1/2}\hat\eps^\circ\|+\|D^{1/2}q\|\bigr)
    =o_p(d\sigma).
    \label{eq:gen-cov-raw-quadratic-form}
\end{equation}
To bound \(\Delta_n\) in \eqref{eq:gen-cov-event}, we apply the net bound \eqref{eq:gen-ols-resid-net} to \(\widehat\Sigma_j-\Sigma_j\) and then \eqref{eq:gen-cov-raw-bias} and \eqref{eq:gen-cov-raw-quadratic-form} to the sum in \eqref{eq:gen-cov-raw-centered}. This gives
\begin{equation}
    \Delta_n\le2\max_{j\in[J],\,w\in\mathcal V}|w'(\widehat\Sigma_j-\Sigma_j)w|
    =O_p\bigl(\sigma\sqrt{d(d+\log J)}\bigr).
    \label{eq:gen-cov-raw-quad}
    \qedhere
\end{equation}
\end{proof}

\begin{prop}[Accuracy of \(\widehat T\)]
\label{prop:gen-cov-trace}
Suppose \Cref{ass:gen-basic,ass:gen-approx-r} hold and \(Jd^2/n\to0\). Then we have
\begin{equation}
    \widehat T-T=o_p(T\rho_n).
    \label{eq:gen-cov-trace-adapt}
\end{equation}
\end{prop}

\begin{proof}
\emph{Step 1. Bounding \(\|D^{1/2}\hat\eps^\circ\|^2-T\).}
Let \(D\) be diagonal with \(D_{ii}=\|G_j^{-1}X_i\|^2\) for \(i\in\calI_j\). To obtain the expressions for \(T\) and \(\widehat T\), we take traces in the formula for \(\widehat\Sigma_j\) in \Cref{sec:estimation} and in \(\sigma^2\Sigma_j=G_j^{-1}(\sum_{i\in\calI_j}\tau_i^2X_iX_i')G_j^{-1}\) from Appendix~\ref{sec:general-notation} and then sum over cells. For \(\|D\|_{\op}\) and \(\tr(D)\), we use \eqref{eq:gen-design-tilde}, the bounds in \eqref{eq:gen-design-sum} in \Cref{lem:gen-preliminary-estimates}, and \eqref{eq:gen-T-scale}. This gives
\begin{equation}
    \begin{aligned}
        T&=\sum_i D_{ii}\tau_i^2,&
        \widehat T&=\|D^{1/2}\hat\eps\|^2,\\
        \|D\|_{\op}&\lesssim d\sigma^4\asymp T/n,&
        \tr(D)&=\sum_j\tr(G_j^{-1})\lesssim T.
    \end{aligned}
    \label{eq:gen-cov-trace-terms}
\end{equation}
With this \(D\), we use (a) \eqref{eq:gen-cov-trace-terms} and \eqref{eq:gen-ols-resid-quad} in \Cref{lem:gen-ols-resid-quad} to bound the centered sum and (b) \eqref{eq:gen-ols-resid-bias} in the same lemma to bound the bias. The final equality in \eqref{eq:gen-trace-error-no-approx} follows from \(\tr(D)\lesssim T\), \(h_n\lesssim d\sigma^2=o(\sigma)\), \(n^{-1/2}=\sigma/\sqrt J=o(\sigma)\), and \(\sigma\le\rho_n\). This gives
\begin{align}
    \|D^{1/2}\hat\eps^\circ\|^2-T
    &=\sum_i D_{ii}\{(\hat\eps_i^\circ)^2-\tau_i^2\}\notag\\
    &\underset{\text{(a)}}{=}
    \sum_i D_{ii}\{\E[(\hat\eps_i^\circ)^2]-\tau_i^2\}+O_p(T/\sqrt n)\notag\\
    &\underset{\text{(b)}}{=}O_p\bigl(h_n\tr(D)+T/\sqrt n\bigr)=o_p(T\rho_n).
    \label{eq:gen-trace-error-no-approx}
\end{align}

\emph{Step 2. Bounding the effect of \(q\) on \(\sqrt{\widehat T}\).}
In (a), we multiply \eqref{eq:gen-residual-identity} by \(D^{1/2}\) after stacking the cells and apply the reverse triangle inequality. In (b), we use \eqref{eq:gen-cov-trace-terms} with \(\|q\|^2\le n\bar q^2\) by the definition of \(\bar q\). For (c), we use \eqref{eq:gen-approx-Ma} in \Cref{lem:gen-approx-error} to get \(\bar q\lesssim\sqrt d\,\sigma\rho_n=o(\rho_n)\) since \(d\sigma\to0\). This gives
\begin{equation}
    \bigl|\sqrt{\widehat T}-\|D^{1/2}\hat\eps^\circ\|\bigr|
    \underset{\text{(a)}}{\le}\|D^{1/2}q\|
    \underset{\text{(b)}}{\lesssim}\sqrt T\,\bar q
    \underset{\text{(c)}}{=}o(\sqrt T\,\rho_n).
    \label{eq:gen-trace-residual-difference}
\end{equation}
Combining \eqref{eq:gen-trace-error-no-approx} and \eqref{eq:gen-trace-residual-difference} gives \(\sqrt{\widehat T}=\sqrt T+o_p(\sqrt T\,\rho_n)\). Squaring proves \eqref{eq:gen-cov-trace-adapt}.
\end{proof}

\subsection{Effect on the Debiased Exponentially Weighted Estimator and SURE}
\label{sec:gen-segment}

\begin{prop}[Feasible and Infeasible Estimators]
\label{prop:gen-cov-approx}
Suppose \Cref{ass:gen-basic,ass:gen-approx-r} hold, \(\log J\lesssim d\), and \(Jd^2/n\to0\).

(i) If \(J\log^3 J/n\to0\), then we have
\begin{equation}
    R_1-R_1^\circ=o_p(T),
    \qquad
    r(0)-r^\circ(0)=o_p(T).
    \label{eq:gen-cov-approx-weak}
\end{equation}
(ii) If \Cref{ass:gen-wellsep} holds, then we have
\begin{equation}
    \|\tilde\beta-\tilde\beta^\circ\|^2+\|a\|^2=O_p(T\rho_n^2),
    \qquad
    \mathcal D-\mathcal D^\circ=O_p(T\rho_n).
    \label{eq:gen-cov-approx-groups}
\end{equation}
\end{prop}

\begin{proof}
\emph{Step 1. Decomposing \(\mathcal D-\mathcal D^\circ\).}
Since \(J\to\infty\) and \(\log J\lesssim d\), we have \(d\to\infty\). On \(\mathcal E_\Sigma\) in \eqref{eq:gen-cov-event}, \(V(t)\in\mathcal N^J\) along the segment defined by
\begin{equation}
    b(t)=\hat\beta^\circ+ta,\qquad V(t)=\Sigma+t(\widehat\Sigma-\Sigma),
    \qquad 0\le t\le1.
    \label{eq:gen-cov-path}
\end{equation}
We subtract \eqref{eq:gen-trace-term} at \(t=0\) from its analogue at \(t=1\) along \eqref{eq:gen-cov-path}, where \(\widehat\Sigma\) and \(\widehat T\) replace \(\Sigma\) and \(T\). Adding and subtracting \(\widehat\Sigma_j P_j^\circ\) inside each trace separates the change in \(P_j\) from the change in the covariance matrix and gives
\begin{equation}
    \begin{aligned}
    \mathcal D-\mathcal D^\circ
    &=T-\widehat T+\sigma^2\sum_j\tr(\widehat\Sigma_j P_j-\Sigma_jP_j^\circ)\\
    &=T-\widehat T
      +\underbrace{\sigma^2\sum_j\tr\{\widehat\Sigma_j(P_j-P_j^\circ)\}}_{B_P}\\
    &\quad+\underbrace{\sigma^2\sum_j\tr\{(\widehat\Sigma_j-\Sigma_j)P_j^\circ\}}_{B_\Sigma}.
    \end{aligned}
    \label{eq:gen-cov-approx-D-split}
\end{equation}

\emph{Step 2. Bounding \(s-s^\circ\), \(B_P\), and \(B_\Sigma\).}
Suppose \(M_{4j}(b(t),V(t))\lesssim\Lambda^2\) uniformly in \(j,t\) along \eqref{eq:gen-cov-path} for some \(\Lambda\ge1\). We apply \Cref{lem:gen-segment-increments} along this path, using (a) the shift bound \eqref{eq:gen-segment-shift} for \(s-s^\circ\) and (b) the trace bound \eqref{eq:gen-segment-trace} with \(W_j=\widehat\Sigma_j\) for \(B_P\). In (c), we bound \(B_\Sigma\) using \eqref{eq:gen-standing-trace} in \Cref{lem:gen-standing-bounds} at \(t=0\) with \(W=\widehat\Sigma_j-\Sigma_j\). Since \(\|\widehat\Sigma_j\|_{\op}\le2\bar\lambda\), \(\gamma=\kappa/d\), and \(T\asymp Jd\sigma^2\) by \eqref{eq:gen-T-scale}, we obtain
\begin{align}
    \frac{\|s-s^\circ\|}{\sqrt T}
    &\underset{\text{(a)}}{\lesssim} \frac{\max_j\|a_j\|}{\sigma\sqrt d}\Lambda+\frac{\Delta_n}{d}\Lambda^{3/2},
    \label{eq:gen-cov-approx-shift-step}\\
    |B_P|/T
    &\underset{\text{(b)}}{\lesssim} (1+\Lambda/d)
    \left(\frac{\max_j\|a_j\|}{\sigma\sqrt d}\sqrt\Lambda+\frac{\Delta_n}{d}\Lambda\right),
    \label{eq:gen-cov-approx-segment-step}\\
    |B_\Sigma|/T
    &\underset{\text{(c)}}{\lesssim}\Delta_n\left(\frac1J\sum_j\omega_{jj}^\circ+\frac{\Lambda}{d}\right).
    \label{eq:gen-cov-approx-start-step}
\end{align}
By \eqref{eq:gen-cov-raw-rate} in \Cref{prop:gen-cov-raw} with \(\log J\lesssim d\), the bound in \eqref{eq:gen-cov-trace-adapt} in \Cref{prop:gen-cov-trace}, and \eqref{eq:gen-approx-Ma}--\eqref{eq:gen-approx-Sa} in \Cref{lem:gen-approx-error}, we obtain
\begin{equation}
    \begin{aligned}
        \Delta_n/d&=O_p(\sigma),&
        |\widehat T-T|&=o_p(T\rho_n),\\
        \frac{\max_j\|a_j\|}{\sigma\sqrt d}&\lesssim\rho_n,&
        \|a\|^2&\lesssim T\rho_n^2.
    \end{aligned}
    \label{eq:gen-cov-approx-inputs}
\end{equation}

\emph{Step 3. Part (i), without group structure.}
By \eqref{eq:softmax-row-y} in \Cref{lem:gen-distance-moments}, we can take \(\Lambda=\log J\lesssim d\) in \eqref{eq:gen-cov-approx-shift-step}--\eqref{eq:gen-cov-approx-start-step}. Substituting \eqref{eq:gen-cov-approx-inputs} and using \(\omega_{jj}^\circ\le1\), \(J^{-1/2}\log J\to0\), \(\sigma^2\log^3 J=J\log^3 J/n\to0\) by the hypothesis of part (i), and \(d\sigma\to0\), we obtain
\begin{align}
    \frac{\|s-s^\circ\|}{\sqrt T}&=O_p(\rho_n\log J+\sigma\log^{3/2} J)=o_p(1),\label{eq:gen-cov-weak-shift}\\
    \frac{|B_P|+|B_\Sigma|}{T}
    &=O_p(\rho_n\sqrt{\log J}+\sigma\log J+d\sigma)=o_p(1).
    \label{eq:gen-cov-weak-trace}
\end{align}
By the decomposition in \eqref{eq:gen-cov-approx-D-split}, the bounds in \eqref{eq:gen-cov-approx-inputs}, and \eqref{eq:gen-cov-weak-trace}, we have \(\mathcal D-\mathcal D^\circ=o_p(T)\). Also, \eqref{eq:gen-standing-shift} in \Cref{lem:gen-standing-bounds} gives \(\|s\|\lesssim\sqrt{T\log J}\), and \eqref{eq:gen-Q0-rate} in \Cref{lem:gen-preliminary-estimates} gives \(r^\circ(0)=O_p(T)\).
Substituting \(\hat\beta=\hat\beta^\circ+a\) from \eqref{eq:gen-cell-regression} into the definition of \(R_1\) in \eqref{eq:shift-sure-terms} gives the first line below. The rate in the second line uses \eqref{eq:gen-cov-weak-shift}, \(\|a\|\lesssim\sqrt T\,\rho_n\) from \eqref{eq:gen-cov-approx-inputs}, and \(\rho_n\sqrt{\log J}\to0\). We obtain
\begin{align*}
    R_1-R_1^\circ&=\mathcal D-\mathcal D^\circ
        -\langle s-s^\circ,\hat\beta^\circ-\beta\rangle-\langle s,a\rangle,\\
    |R_1-R_1^\circ|&\le|\mathcal D-\mathcal D^\circ|
      +\|s-s^\circ\|\sqrt{r^\circ(0)}+\|s\|\,\|a\|
      =o_p(T).
\end{align*}
Since \(\hat\beta-\beta=\hat\beta^\circ-\beta+a\) by \eqref{eq:gen-cell-regression}, the reverse triangle inequality gives the first bound below. By \eqref{eq:gen-cov-approx-inputs} and \eqref{eq:gen-Q0-rate} in \Cref{lem:gen-preliminary-estimates}, \(\sqrt{r(0)}+\sqrt{r^\circ(0)}=O_p(\sqrt T)\). Multiplying the difference of the square roots by this sum gives the second bound. Thus we have
\[
    \bigl|\sqrt{r(0)}-\sqrt{r^\circ(0)}\bigr|\le\|a\|=o(\sqrt T),
    \qquad r(0)-r^\circ(0)=o_p(T).
\]

\emph{Step 4. Part (ii), under group structure.}
Along \eqref{eq:gen-cov-path} on \(\mathcal E_\xi\cap\mathcal E_\Sigma\), combining \eqref{eq:gen-xi-event-bound} with \eqref{eq:gen-approx-Ma} in \Cref{lem:gen-approx-error} gives
\[
    \sup_t\max_j\|b_j(t)-\beta_j\|
    \le C_\xi\sigma\sqrt{d+\log(Jd)}+O(\sigma\sqrt d\,\rho_n)
    \le(C_\xi+1)\sigma\sqrt{d+\log(Jd)}
\]
for large \(n\). Thus \Cref{lem:gen-cross-group-weights} applies along the entire segment. In particular, \eqref{eq:gen-own-group-weights} gives \(\omega_{jj}^\circ\lesssim J^{-1}\) at \(t=0\). Since \(\log J\lesssim d\), we have \(1+\log(Jd)/d\lesssim1\), so \eqref{eq:gen-group-envelope} gives \(M_{4j}(b(t),V(t))\lesssim1\) uniformly in \(j\) and \(t\). Since \(\P(\mathcal E_\xi\cap\mathcal E_\Sigma)\to1\) by \eqref{eq:gen-xi-max-tail} in \Cref{lem:gen-preliminary-estimates} and \Cref{prop:gen-cov-raw}, substituting \eqref{eq:gen-cov-approx-inputs} into \eqref{eq:gen-cov-approx-shift-step}--\eqref{eq:gen-cov-approx-start-step} with \(\Lambda=1\) gives
\begin{align}
    \frac{\|s-s^\circ\|}{\sqrt T}+\frac{|B_P|}{T}
    &=O_p(\rho_n+\sigma)=O_p(\rho_n),\label{eq:gen-cov-group-path}\\
    \frac{|B_\Sigma|}{T}&=O_p(d\sigma/J+\sigma)=O_p(\rho_n).
    \label{eq:gen-cov-group-weight}
\end{align}
Using \(\tilde\beta-\tilde\beta^\circ=a+s-s^\circ\) and \eqref{eq:gen-cov-approx-D-split}, we apply \eqref{eq:gen-cov-approx-inputs} and \eqref{eq:gen-cov-group-path}--\eqref{eq:gen-cov-group-weight} to obtain
\begin{align*}
    \|\tilde\beta-\tilde\beta^\circ\|^2+\|a\|^2
    &\le 2\|s-s^\circ\|^2+3\|a\|^2=O_p(T\rho_n^2),\\
    \mathcal D-\mathcal D^\circ&=T-\widehat T+B_P+B_\Sigma=O_p(T\rho_n).\qedhere
\end{align*}
\end{proof}

%% file: supplement/general-tools.tex
\section{Probability Lemmas}
\label{sec:general-tools}

\begin{lemma}[Moments from an Exponential Tail]
\label{lem:gen-exp-tail-moments}
Let \(W\) be a nonnegative random variable, and let \(\eta>0\) and \(w_0\ge1\) satisfy
\begin{equation}
    \P\bigl(W>\eta(w_0+x)\bigr)\le2e^{-x}
    \qquad\text{for every }x\ge0.
    \label{eq:gen-exp-tail-condition}
\end{equation}
Then we have
\begin{align}
    \E[W^q]
    &\le C_q(\eta w_0)^q
    &&(q>0),
    \label{eq:gen-exp-tail-power}\\
    \E\bigl[\exp(\lambda W/\eta)\bigr]
    &\le3e^{\lambda w_0}
    &&(0\le\lambda\le1/2),
    \label{eq:gen-exp-tail-exp}
\end{align}
where \(C_q\) depends only on \(q\).
\end{lemma}

\begin{proof}
Let \(Y=(W/\eta-w_0)_+\). By \eqref{eq:gen-exp-tail-condition}, \(\P(Y>x)\le2e^{-x}\) for \(x\ge0\). Integrating this tail bound against \(\tfrac12 e^{x/2}\) gives
\[
    \E[e^{Y/2}]
    =1+\tfrac12\int_0^\infty e^{x/2}\P(Y>x)\,dx
    \le1+\int_0^\infty e^{-x/2}\,dx=3.
\]
Since \(W/\eta\le w_0+Y\le w_0(1+Y)\), \(\sup_{x\ge0}(1+x)^q e^{-x/2}<\infty\), and \(\lambda Y\le Y/2\), we obtain
\begin{align*}
    \E[(W/(\eta w_0))^q]&\le\E[(1+Y)^q]
        \lesssim\E[e^{Y/2}]\le3,\\
    \E[e^{\lambda W/\eta}]&\le e^{\lambda w_0}\E[e^{\lambda Y}]
        \le e^{\lambda w_0}\E[e^{Y/2}]\le3e^{\lambda w_0}.\qedhere
\end{align*}
\end{proof}

\begin{lemma}[Norms of Sub-Gaussian Vectors]
\label{lem:gen-subg-vectors}
Suppose random vectors \(Z_1,\dots,Z_N\in\R^d\) satisfy
\[
    \max_{r\le N}\sup_{\|v\|=1}\|v'Z_r\|_{\psi_2}\le K.
\]
Let \(Z\) be any one of these vectors and let \(C=2\sqrt{\log 5}\). Then we have
\begin{align}
    \P\bigl(\|Z\|>CK\sqrt{d+x}\bigr)
    &\le2e^{-x}
    &&(x\ge0),
    \label{eq:gen-subg-norm-tail}\\
    \P\Bigl(\max_{r\le N}\|Z_r\|>CK\sqrt{d+\log N+x}\Bigr)
    &\le2e^{-x}
    &&(x\ge0),
    \label{eq:gen-subg-max-tail}\\
    \E\Bigl[\max_{r\le N}\|Z_r\|^p\Bigr]
    &\le C_p K^p(d+\log N)^{p/2}
    &&(p>0),
    \label{eq:gen-subg-max-moment}
\end{align}
where \(C_p\) depends only on \(p\). For \(\gamma=\kappa/d\), \(\kappa>0\), and \(a,q\ge0\) with \(2C^2K^2(q+a\kappa)\le d\), we have
\begin{equation}
    \E\Bigl[\Bigl(1+\frac{\|Z\|^2}d\Bigr)^q e^{a\gamma(d+\|Z\|^2)}\Bigr]
    \le3e^{a\kappa+C^2K^2(q+a\kappa)}.
    \label{eq:gen-subg-exp-moment}
\end{equation}
\end{lemma}

\begin{proof}
\emph{Step 1. Tail bounds.} If \(K=0\), all vectors vanish almost surely, and every bound holds trivially. For \(K>0\), we use Lemmas~5.2 and~5.3 of \citet{Vershynin-Matrices} to obtain a \(1/2\)-net \(\mathcal V\) of the unit sphere satisfying
\begin{equation}
    |\mathcal V|\le 5^d,\qquad
    \|z\|\le 2\max_{v\in\mathcal V}|v'z| \quad (z\in\R^d).
    \label{eq:gen-subg-net}
\end{equation}
For \(t\ge0\), we combine the net bound \eqref{eq:gen-subg-net} with a union bound over \(r\) and \(v\) and Markov's inequality for \(e^{(v'Z_r)^2/K^2}\). Since \(\E[e^{(v'Z_r)^2/K^2}]\le2\) by the definition of \(\|\cdot\|_{\psi_2}\) and monotone convergence, we obtain
\begin{align}
    \P\Bigl(\max_{r\le N}\|Z_r\|>2Kt\Bigr)
    &\le\sum_{r=1}^N\sum_{v\in\mathcal V}\P(|v'Z_r|>Kt)\notag\\
    &\le e^{-t^2}\sum_{r=1}^N\sum_{v\in\mathcal V}\E[e^{(v'Z_r)^2/K^2}]
    \le 2N5^d e^{-t^2}.
    \label{eq:gen-subg-net-tail}
\end{align}
Taking \(t^2=d\log5+\log N+x\) in \eqref{eq:gen-subg-net-tail} reduces the upper bound to \(2e^{-x}\). Since \(2Kt\le CK\sqrt{d+\log N+x}\), this proves \eqref{eq:gen-subg-max-tail} and, for \(N=1\), the bound \eqref{eq:gen-subg-norm-tail}.

\emph{Step 2. Moment bounds.} By \eqref{eq:gen-subg-max-tail}, the tail condition \eqref{eq:gen-exp-tail-condition} in \Cref{lem:gen-exp-tail-moments} holds for
\[
    W=\max_{r\le N}\|Z_r\|^2,\qquad \eta=C^2K^2,\qquad w_0=d+\log N.
\]
Applying \eqref{eq:gen-exp-tail-power} in \Cref{lem:gen-exp-tail-moments} with \(p/2\) in place of \(q\) gives \eqref{eq:gen-subg-max-moment}.
For \eqref{eq:gen-subg-exp-moment}, taking \(N=1\) and \(Z_1=Z\) gives \(W=\|Z\|^2\) and \(w_0=d\). Since \(1+z\le e^z\), the exponential moment bound \eqref{eq:gen-exp-tail-exp} in \Cref{lem:gen-exp-tail-moments} with \(\lambda=\eta(q+a\kappa)/d\le1/2\) gives
\begin{align*}
    \E\Bigl[\Bigl(1+\frac{\|Z\|^2}d\Bigr)^q e^{a\gamma(d+\|Z\|^2)}\Bigr]
    &\le e^{a\kappa}\E[e^{(q+a\kappa)\|Z\|^2/d}]\\
    &\le3e^{a\kappa+\lambda d}=3e^{a\kappa+C^2K^2(q+a\kappa)}.
    \qedhere
\end{align*}
\end{proof}

\begin{lemma}[Hanson--Wright Inequality]
\label{lem:gen-hanson-wright}
Let \(\nu\in\R^N\) have independent coordinates satisfying
\[
    \E[\nu_r]=0,\qquad
    \E[\nu_r^2]=1,\qquad
    \|\nu_r\|_{\psi_2}\le K\qquad(r\le N).
\]
For every nonzero deterministic \(N\times N\) matrix \(B\) and \(x,y\ge0\), we have
\begin{align}
    \P\bigl(\lvert\nu'B\nu-\tr(B)\rvert>x\bigr)
    &\le2\exp\Bigl[-c\min\Bigl\{\frac{x^2}{K^4\lVert B\rVert_F^2},\frac{x}{K^2\lVert B\rVert_{\op}}\Bigr\}\Bigr],
    \label{eq:gen-hanson-wright-tail}\\
    \P\bigl(\lvert\nu'B\nu-\tr(B)\rvert>CK^2(\lVert B\rVert_F\sqrt y+\lVert B\rVert_{\op}y)\bigr)
    &\le2e^{-y},
    \label{eq:gen-hanson-wright-quantile}
\end{align}
where \(c,C>0\) are absolute constants. The bound \eqref{eq:gen-hanson-wright-quantile} also holds for \(B=0\).
\end{lemma}

\begin{proof}
Since \(\E[\nu'B\nu]=\tr(B\E[\nu\nu'])=\tr(B)\), the tail bound \eqref{eq:gen-hanson-wright-tail} follows from Theorem~1.1 of \citet{Rudelson-Vershynin-HansonWright}, stated in terms of \(\psi_2\) norms as Theorem~6.2.1 of \citet{Vershynin-2018}. For \(B\ne0\) and \(C=\max\{c^{-1/2},c^{-1}\}\), we have
\begin{equation}
    x=CK^2(\|B\|_F\sqrt y+\|B\|_{\op}y)
    \quad\Longrightarrow\quad
    c\min\Bigl\{\frac{x^2}{K^4\|B\|_F^2},\frac{x}{K^2\|B\|_{\op}}\Bigr\}
    \ge c\min\{C^2,C\}y\ge y.
    \label{eq:gen-hanson-wright-threshold}
\end{equation}
Evaluating \eqref{eq:gen-hanson-wright-tail} at the threshold \(x\) in \eqref{eq:gen-hanson-wright-threshold} bounds the probability in \eqref{eq:gen-hanson-wright-quantile} by \(2e^{-y}\). For \(B=0\), the probability is zero.
\end{proof}

For the next two lemmas, let \(Z_1,\dots,Z_N,Z_1^G,\dots,Z_N^G\) be independent centered random vectors in \(\R^d\) with finite third moments and \(\Var(Z_r^G)=\Var(Z_r)\) for each \(r\). We write
\[
    Z=\sum_{r=1}^NZ_r,\qquad
    Z^G=\sum_{r=1}^NZ_r^G,\qquad
    m_3=\sum_{r=1}^N\bigl(\E[\|Z_r\|^3]+\E[\|Z_r^G\|^3]\bigr).
\]

\begin{lemma}[Lindeberg Interpolation]
\label{lem:gen-lindeberg-third}
For any three times continuously differentiable function \(f:\R^d\to\R\) with a bounded third derivative, we have
\begin{equation}
    \bigl|\E[f(Z)]-\E[f(Z^G)]\bigr|
    \le\tfrac16 m_3\underbrace{\sup_x\|D^3 f(x)\|_{\op}}_{M_3(f)}.
    \label{eq:gen-lindeberg-third}
\end{equation}
\end{lemma}

\begin{proof}
\emph{Step 1. Telescoping sum.} Following \citet{Lindeberg1922} and Theorem~1.1 of \citet{Chatterjee-2006}, we replace the summands \(Z_r\) by \(Z_r^G\) one at a time, in increasing order of \(r\). At replacement \(r\), the other summands sum to
\[
    Z^{-r}=\underbrace{\sum_{\ell<r} Z_\ell^G}_{\text{already replaced}}
       +\underbrace{\sum_{\ell>r} Z_\ell}_{\text{still to be replaced}}.
\]
Since \(D^3f\) is bounded, \(f\) grows at most cubically, so the finite third moments ensure that all expectations below exist. Summing the differences before and after each replacement gives
\begin{equation}
    \E[f(Z)]-\E[f(Z^G)]=\sum_{r=1}^N\bigl\{\E[f(Z^{-r}+Z_r)]-\E[f(Z^{-r}+Z_r^G)]\bigr\}.
    \label{eq:gen-lindeberg-telescope}
\end{equation}

\emph{Step 2. Bounding summand \(r\) in \eqref{eq:gen-lindeberg-telescope}.} For both \(h=Z_r\) and \(h=Z_r^G\), we have \(\E[h]=0\) and \(\E[hh']=\Var(Z_r)\). Expanding \(f(w+h)\) at fixed \(w\) and taking expectations gives
\begin{equation}
    \Bigl|\E[f(w+h)]-\underbrace{\bigl(f(w)+\tfrac12\tr\{\nabla^2 f(w)\Var(Z_r)\}\bigr)}_{\text{same for }h=Z_r\text{ and }h=Z_r^G}\Bigr|
    \le\tfrac16 M_3(f)\E[\|h\|^3].
    \label{eq:gen-lindeberg-taylor}
\end{equation}
The underbraced expression in \eqref{eq:gen-lindeberg-taylor} cancels on subtraction. Applying the triangle inequality to the remainders gives
\begin{equation}
    \bigl|\E[f(w+Z_r)]-\E[f(w+Z_r^G)]\bigr|
    \le \tfrac16 M_3(f)\bigl(\E[\|Z_r\|^3]+\E[\|Z_r^G\|^3]\bigr).
    \label{eq:gen-lindeberg-fixed-center}
\end{equation}
Since \(Z^{-r}\) is independent of \((Z_r,Z_r^G)\), averaging \eqref{eq:gen-lindeberg-fixed-center} over \(w=Z^{-r}\) bounds the absolute value of summand \(r\) in \eqref{eq:gen-lindeberg-telescope}. Summing over \(r\) yields the bound \(M_3(f)m_3/6\) in \eqref{eq:gen-lindeberg-third}.
\end{proof}

Let \(\Sigma=\Var(Z)\) and \(\gamma=\kappa/d\) with \(\kappa>0\). For a fixed vector \(t\in\R^d\), a fixed symmetric matrix \(\Omega\in\R^{d\times d}\), and an arbitrary matrix \(W\in\R^{d\times d}\), define
\begin{align*}
    u(x)&=\exp\{-(x-t)'\Omega(x-t)/2\},\\
    \zeta_W(x)&=(x-t)'\Omega W(x-\gamma\Sigma t)-\gamma\tr(W\Sigma).
\end{align*}

\begin{lemma}[Lindeberg Interpolation for Tilted Moments]
\label{lem:gen-tilted-lindeberg-replacement}
If \(\|\Sigma\|_{\op}\le C_\Sigma\) and \(c_\Omega\gamma I_d\preceq\Omega\preceq C_\Omega\gamma I_d\) with \(c_\Omega>0\), then we have
\begin{align}
    \bigl|\E[u(Z)]-\E[u(Z^G)]\bigr|
    &\lesssim\gamma^{3/2}m_3,
    \label{eq:gen-tilted-lindeberg-R}\\
    \bigl\|\E[Zu(Z)]-\E[Z^Gu(Z^G)]\bigr\|
    &\lesssim\gamma(1+\sqrt\gamma\|t\|)m_3,
    \label{eq:gen-tilted-lindeberg-linear}\\
    \bigl|\E[u(Z)\zeta_W(Z)]-\E[u(Z^G)\zeta_W(Z^G)]\bigr|
    &\lesssim\gamma^{3/2}(1+\sqrt\gamma\|t\|)m_3\|W\|_{\op},
    \label{eq:gen-tilted-lindeberg-quadratic}
\end{align}
with constants depending only on \(c_\Omega\), \(C_\Omega\), \(C_\Sigma\), and \(\kappa\).
\end{lemma}

\begin{proof}
\emph{Step 1. A common derivative bound.} We write
\[
    s=\sqrt\gamma(x-t),\qquad B=\Omega/\gamma,\qquad
    u(x)=\phi(s)=\exp(-s'Bs/2).
\]
For unit vectors \(v,w\), we have
\begin{align*}
    D\phi(s)[v]&=-v'Bs\,\phi(s),\\
    D^2\phi(s)[v,w]&=\{(v'Bs)(w'Bs)-v'Bw\}\phi(s).
\end{align*}
Differentiating once more and using \(c_\Omega I_d\preceq B\preceq C_\Omega I_d\) gives the uniform bound
\begin{equation}
    \|D^r\phi(s)\|_{\op}\lesssim (1+\|s\|)^r e^{-c_\Omega\|s\|^2/2},
    \qquad r=0,1,2,3.
    \label{eq:gen-normalized-kernel-derivatives}
\end{equation}
For a polynomial \(P\) of degree at most two, expanding at \(s=0\) gives
\begin{equation}
    \|D^rP(s)\|_{\op}\lesssim (1+\|s\|)^{2-r}
       \underbrace{\bigl(|P(0)|+\|\nabla P(0)\|+\|\nabla^2P\|_{\op}\bigr)}_{A},
    \qquad r=0,1,2.
    \label{eq:gen-normalized-polynomial-derivatives}
\end{equation}
By (a) the product rule with \(D^3P=0\), (b) the bounds in \eqref{eq:gen-normalized-polynomial-derivatives} for \(D^rP\) and \eqref{eq:gen-normalized-kernel-derivatives} for \(D^{3-r}\phi\), and (c) \(\sup_{\rho\ge0}(1+\rho)^5e^{-c_\Omega\rho^2/2}<\infty\), we have
\begin{align*}
    \|D^3(P\phi)(s)\|_{\op}
    &\underset{\text{(a)}}{\le}\sum_{r=0}^2\binom{3}{r}\|D^rP(s)\|_{\op}\,\|D^{3-r}\phi(s)\|_{\op}\\
    &\underset{\text{(b)}}{\lesssim} A(1+\|s\|)^5 e^{-c_\Omega\|s\|^2/2}
       \underset{\text{(c)}}{\lesssim} A.
\end{align*}
Each derivative in \(x\) contributes a factor of \(\sqrt\gamma\) since \(\partial s/\partial x=\sqrt\gamma I_d\). Thus we obtain
\begin{equation}
    M_3\bigl(x\mapsto P\{\sqrt\gamma(x-t)\}u(x)\bigr)
    =\gamma^{3/2}\sup_s\|D^3(P\phi)(s)\|_{\op}\lesssim\gamma^{3/2}A.
    \label{eq:gen-normalized-polynomial-bound}
\end{equation}

\emph{Step 2. Bounds for the three tilted moments.}
For \(f(x)=P\{\sqrt\gamma(x-t)\}u(x)\), we apply \eqref{eq:gen-lindeberg-third} in \Cref{lem:gen-lindeberg-third} and bound \(M_3(f)\) by \eqref{eq:gen-normalized-polynomial-bound} to obtain
\begin{equation}
    \bigl|\E[f(Z)]-\E[f(Z^G)]\bigr|\lesssim\gamma^{3/2}A m_3.
    \label{eq:gen-tilted-polynomial-comparison}
\end{equation}
For a unit vector \(v\), we compute \(A\) in \eqref{eq:gen-normalized-polynomial-derivatives} for \(P(s)=1\) and \(P(s)=v'x\), using \(x=t+\gamma^{-1/2}s\):
\begin{align*}
    P(s)&=1 &&\Longrightarrow\quad A=1,\\
    P(s)&=v'x=v't+\gamma^{-1/2}v's
        &&\Longrightarrow\quad A\le\|t\|+\gamma^{-1/2}.
\end{align*}
Substituting these bounds on \(A\) into \eqref{eq:gen-tilted-polynomial-comparison} yields \eqref{eq:gen-tilted-lindeberg-R} and, after taking the supremum over unit vectors \(v\), the bound \eqref{eq:gen-tilted-lindeberg-linear}. For \eqref{eq:gen-tilted-lindeberg-quadratic}, we bound \(A\) for \(P(s)=\zeta_W(x)\) using \(\nabla^2P=BW+W'B\) and \(\gamma d=\kappa\). This gives
\begin{align*}
    P(s)&=-\gamma\tr(W\Sigma)+\sqrt\gamma\,s'BW(I_d-\gamma\Sigma)t+s'BW s,\\
    A&\le\gamma d\|W\|_{\op}\|\Sigma\|_{\op}
        +\sqrt\gamma\,\|BW\|_{\op}(1+\gamma\|\Sigma\|_{\op})\|t\|
        +2\|BW\|_{\op}\\
    &\lesssim(1+\sqrt\gamma\|t\|)\|W\|_{\op}.\qedhere
\end{align*}
\end{proof}

In \Cref{lem:gen-approx-stein,lem:gen-efron-stein-smooth}, let \(Z_1,\dots,Z_N\) be independent centered random vectors in \(\R^d\) with finite second moments. For disjoint subsets \(\mathcal I_1,\dots,\mathcal I_J\) of \([N]\), we write
\[
    U_j=\sum_{i\in\mathcal I_j}Z_i,\qquad
    U=(U_1,\dots,U_J),\qquad
    A_i=\Var(Z_i),\qquad
    \bar A_j=\Var(U_j)=\sum_{i\in\mathcal I_j}A_i.
\]
For \(i\in\mathcal I_j\), let \(U^{(i)}\) be \(U\) with \(Z_i\) subtracted from block \(j\). Since the \(Z_i\) are independent and the blocks are disjoint, \(U^{(i)}\) is independent of \(Z_i\).

\begin{lemma}[An Approximate Stein Identity]
\label{lem:gen-approx-stein}
Suppose the \(Z_i\) have finite third moments. For each \(j\), let \(f_j:(\R^d)^J\to\R^d\) be measurable with \(f_j(U)\) square integrable. Write \(b=(b_1,\dots,b_J)\in(\R^d)^J\) for a generic argument. Suppose \(f_j\) is twice continuously differentiable in its \(j\)th block \(b_j\), with
\[
    \sup_b\|\partial_{b_j} f_j(b)\|_{\op}<\infty,\qquad
    \mathcal B_j=\sup_b\|\partial_{b_j}^2 f_j(b)\|_{\op}<\infty.
\]
Then we have
\begin{equation}
    \Bigl|\E\sum_j\bigl[\langle f_j(U),U_j\rangle-\tr\{\bar A_j\partial_{b_j}f_j(U)\}\bigr]\Bigr|
    \le\tfrac32\sum_j\mathcal B_j\sum_{i\in\mathcal I_j}\E[\|Z_i\|^3].
    \label{eq:gen-approx-stein}
\end{equation}
\end{lemma}

\begin{proof}
\emph{Step 1. Expanding \(f_j(U)\) at \(U^{(i)}\).}
For \(i\in\mathcal I_j\), boundedness of \(\partial_{b_j}f_j\) gives
\[
    \|f_j(U^{(i)})\|\le \|f_j(U)\|+\Bigl(\sup_b\|\partial_{b_j}f_j(b)\|_{\op}\Bigr)\|Z_i\|,
\]
so \(f_j(U^{(i)})\) is square integrable. Independence of \(Z_i\) and \(U^{(i)}\) gives
\begin{equation}
    \E[Z_i\mid U^{(i)}]=0,\qquad
    \E[Z_i Z_i'\mid U^{(i)}]=A_i.
    \label{eq:gen-stein-conditional-moments}
\end{equation}
In (a), the conditional moments in \eqref{eq:gen-stein-conditional-moments} let us subtract the constant and linear terms in the expansion of \(f_j(U)\) at \(U^{(i)}\). In (b), Taylor's formula in block \(j\) bounds the remainder. Thus we obtain
\begin{align}
    &\Bigl|\E\langle f_j(U),Z_i\rangle-\E\tr\{A_i\partial_{b_j}f_j(U^{(i)})\}\Bigr|\notag\\
    &\qquad\underset{\text{(a)}}{=}
    \Bigl|\E\langle f_j(U)-f_j(U^{(i)})-\partial_{b_j}f_j(U^{(i)})Z_i,Z_i\rangle\Bigr|\notag\\
    &\qquad\underset{\text{(b)}}{\le}\tfrac12\mathcal B_j\E[\|Z_i\|^3].
    \label{eq:gen-stein-taylor-remainder}
\end{align}

\emph{Step 2. Replacing \(\partial_{b_j}f_j(U^{(i)})\) by \(\partial_{b_j}f_j(U)\).}
By (a) \(|\tr(A_iW)|\le\tr(A_i)\|W\|_{\op}\) for \(A_i\succeq0\), (b) \(\|\partial_{b_j}^2f_j\|_{\op}\le\mathcal B_j\), and (c) H\"older's inequality, we have
\begin{align}
    &\Bigl|\E\tr\bigl[A_i\{\partial_{b_j}f_j(U)-\partial_{b_j}f_j(U^{(i)})\}\bigr]\Bigr|\notag\\
    &\qquad\underset{\text{(a)}}{\le}\tr(A_i)\E[\|\partial_{b_j}f_j(U)-\partial_{b_j}f_j(U^{(i)})\|_{\op}]\notag\\
    &\qquad\underset{\text{(b)}}{\le}\mathcal B_j\underbrace{\tr(A_i)}_{=\E[\|Z_i\|^2]}\E[\|Z_i\|]
         \underset{\text{(c)}}{\le}\mathcal B_j\E[\|Z_i\|^3].
    \label{eq:gen-stein-jacobian-change}
\end{align}
Adding \eqref{eq:gen-stein-taylor-remainder} and \eqref{eq:gen-stein-jacobian-change} gives the factor \(1/2+1=3/2\). Summing over \(i\in\mathcal I_j\) and \(j\) yields \eqref{eq:gen-approx-stein} by the definitions of \(U_j\) and \(\bar A_j\).
\end{proof}

\begin{lemma}[Efron--Stein Inequality]
\label{lem:gen-efron-stein}
Let \(X=(X_1,\dots,X_N)\) have independent, possibly vector-valued, components and let \(f(X)\) be square integrable. Write \(X_{-r}\) for \(X\) without component \(r\). For any square-integrable functions \(T_r\) of \(X_{-r}\), we have
\begin{equation}
    \Var(f(X))\le\sum_{r=1}^N\E\bigl[\{f(X)-T_r\}^2\bigr].
    \label{eq:gen-efron-stein-loo}
\end{equation}
\end{lemma}

\begin{proof}
Let \(X^{[r]}\) denote \(X\) with \(X_r\) replaced by an independent copy. We use (a) Theorem~3.1 of \citet{Boucheron-Lugosi-Massart-2013}, (b) conditional independence and equality in law of \(f(X)\) and \(f(X^{[r]})\) given \(X_{-r}\), and (c) least squares optimality of \(\E[f(X)\mid X_{-r}]\) to obtain
\begin{align*}
    \Var(f(X))
    &\underset{\text{(a)}}{\le}\tfrac12\sum_r\E\bigl[\{f(X)-f(X^{[r]})\}^2\bigr]\\
    &\underset{\text{(b)}}{=}\sum_r\E\bigl[\Var(f(X)\mid X_{-r})\bigr]\\
    &\underset{\text{(c)}}{\le}\sum_r\E\bigl[\{f(X)-T_r\}^2\bigr].\qedhere
\end{align*}
\end{proof}

\begin{lemma}[An Approximate Poincar\'e Inequality]
\label{lem:gen-efron-stein-smooth}
Let \(F:(\R^d)^J\to\R\) be twice continuously differentiable with \(F(U)\) square integrable. Write \([U^{(i)},U]\) for the segment from \(U^{(i)}\) to \(U\), and suppose the block Hessians satisfy
\[
    \sup_{b\in[U^{(i)},U]}\|\nabla_{b_j}^2F(b)\|_{\op}\le\mathcal H_i,
    \qquad i\in\mathcal I_j,
\]
where \(\mathcal H_i\) may be random. Then, with an absolute constant, we have
\begin{equation}
    \begin{aligned}
    \Var(F(U))
    &\lesssim\sum_j\E\bigl[\nabla_{b_j}F(U)'\bar A_j\nabla_{b_j}F(U)\bigr]\\
    &\quad+\sum_j\sum_{i\in\mathcal I_j}\E\bigl[\mathcal H_i^2\bigl(\|Z_i\|^4+\|A_i\|_{\op}\|Z_i\|^2\bigr)\bigr].
    \end{aligned}
    \label{eq:gen-efron-stein-smooth}
\end{equation}
\end{lemma}

\begin{proof}
\emph{Step 1. Bounding \(F(U)-F(U^{(i)})\).}
For \(i\in\mathcal I_j\), let \(g_i=\nabla_{b_j}F(U^{(i)})\) and \(g=\nabla_{b_j}F(U)\). Taylor's formula gives
\begin{equation}
    |F(U)-F(U^{(i)})-g_i'Z_i|\le\tfrac12\mathcal H_i\|Z_i\|^2,
    \qquad
    \|g_i-g\|\le\mathcal H_i\|Z_i\|.
    \label{eq:gen-smooth-taylor}
\end{equation}
In (a), we separate \(g_i'Z_i\) from the remainder in \eqref{eq:gen-smooth-taylor} using \((x+y)^2\le2x^2+2y^2\). In (b), we condition on \(U^{(i)}\), which fixes \(g_i\), and use \(\E[Z_iZ_i'\mid U^{(i)}]=A_i\). This gives
\begin{align}
    \E[\{F(U)-F(U^{(i)})\}^2]
    &\underset{\text{(a)}}{\le} 2\E[(g_i'Z_i)^2]+\tfrac12\E[\mathcal H_i^2\|Z_i\|^4]\notag\\
    &\underset{\text{(b)}}{=} 2\E[g_i'A_i g_i]+\tfrac12\E[\mathcal H_i^2\|Z_i\|^4].
    \label{eq:gen-smooth-removed-difference}
\end{align}

\emph{Step 2. Bounding \(\sum_{i\in\mathcal I_j}g_i'A_i g_i\) in terms of \(g\).}
In (a), we use \(\|x+y\|^2\le2\|x\|^2+2\|y\|^2\), \(\sum_{i\in\mathcal I_j}A_i=\bar A_j\), and \(\|A_i^{1/2}\|_{\op}^2=\|A_i\|_{\op}\). In (b), we use the bound on \(\|g_i-g\|\) in \eqref{eq:gen-smooth-taylor}. This gives
\begin{align}
    \sum_{i\in\mathcal I_j}g_i'A_i g_i
    &=\sum_{i\in\mathcal I_j}\|A_i^{1/2}g+A_i^{1/2}(g_i-g)\|^2\notag\\
    &\underset{\text{(a)}}{\le} 2g'\bar A_j g+2\sum_{i\in\mathcal I_j}\|A_i\|_{\op}\|g_i-g\|^2\notag\\
    &\underset{\text{(b)}}{\le} 2g'\bar A_j g+2\sum_{i\in\mathcal I_j}\|A_i\|_{\op}\mathcal H_i^2\|Z_i\|^2.
    \label{eq:gen-smooth-gradient-change}
\end{align}
We may assume that the right side of \eqref{eq:gen-efron-stein-smooth} is finite, since otherwise there is nothing to prove. Then the bounds in \eqref{eq:gen-smooth-removed-difference} and \eqref{eq:gen-smooth-gradient-change} imply that each \(F(U)-F(U^{(i)})\), hence each \(F(U^{(i)})\), is square integrable. As \(F(U^{(i)})\) omits \(Z_i\), we apply \eqref{eq:gen-efron-stein-loo} in \Cref{lem:gen-efron-stein} to the independent \(Z_i\), \(i\in\bigcup_j\mathcal I_j\), with \(T_i=F(U^{(i)})\), to obtain
\[
    \Var(F(U))\le\sum_j\sum_{i\in\mathcal I_j}\E[\{F(U)-F(U^{(i)})\}^2].
\]
Applying \eqref{eq:gen-smooth-removed-difference} to each expectation and \eqref{eq:gen-smooth-gradient-change} within each block yields \eqref{eq:gen-efron-stein-smooth}.
\end{proof}

%% file: supplement/general-derivatives.tex
\section{Derivative Bounds for Growing Dimension}
\label{sec:general-derivatives}

We apply the results of Appendix~\ref{sec:derivatives} with \(\lambda_V=2\bar\lambda\). Throughout, we take \(b\in(\R^d)^J\) and \(V\in\mathcal N^J\) as in Appendix~\ref{sec:general-notation} and assume
\begin{equation}
    \gamma=\kappa/d,\qquad d\ge4\kappa\bar\lambda,
    \label{eq:gen-deriv-standing}
\end{equation}
so that \(\gamma\lambda_V=2\kappa\bar\lambda/d\le1/2\). Thus \eqref{eq:gen-range-bounds} holds. As in Appendix~\ref{sec:derivatives}, \(\eta=\sqrt\gamma/\sigma\). Since \(J\ge3\), we also have \(\log(Jd)\ge\log J\ge1\). Only \Cref{lem:gen-distance-moments}(ii), \eqref{eq:gen-scaled-envelope-columns}--\eqref{eq:gen-scaled-weighted-sum} in \Cref{lem:gen-scaled-derivatives}, and \Cref{lem:gen-oracle-sure-deterministic-derivatives} require \(\log J\lesssim d\). Implicit constants may depend on \(\kappa,\bar\lambda\), the constant in \(\log J\lesssim d\) when imposed, and the parameters specified in each lemma.

\begin{lemma}[Row and Column Moments of the Weights]
\label{lem:gen-distance-moments}
(i) For any row \(j\), \(\Lambda\ge\log J\), and \(m,r\ge0\), we have
\begin{align}
    \sum_k\omega_{jk}x_{jk}^m&\lesssim\Lambda^m,
    \label{eq:softmax-row-x}\\
    M_{rj}=\sum_k\omega_{jk}y_{jk}^r&\lesssim\Lambda^{r/2}.
    \label{eq:softmax-row-y}
\end{align}
Bounds \eqref{eq:softmax-row-x} and \eqref{eq:softmax-row-y} hold, with constants depending only on \(m\) and \(r\), for arbitrary nonnegative exponents \(x_{jk}\) satisfying \(x_{jj}=0\).

(ii) For the quadratic exponents \(x_{jk}\) in \eqref{eq:pooled-kernel}, if \(\log J\lesssim d\), then for \(m\ge0\), we have
\begin{equation}
    \max_i\sum_j\omega_{ji}x_{ji}^m\lesssim \sqrt J\log^m(Jd),
    \label{eq:gen-scaled-column-moment-rho}
\end{equation}
with a constant depending also on \(m\).
\end{lemma}

\begin{proof}
\emph{Step 1. Row moments.} For fixed \(j\), we draw \(k\) with probabilities \(\omega_{jk}\). Since \(\sum_\ell e^{-x_{j\ell}}\ge e^{-x_{jj}}=1\) and \(\Lambda\ge\log J\), we have
\[
    \P(x_{jk}>\Lambda+t)=\sum_{\ell:\,x_{j\ell}>\Lambda+t}\omega_{j\ell}
    \le Je^{-\Lambda-t}\le e^{-t},\qquad t\ge0.
\]
We apply \eqref{eq:gen-exp-tail-power} in \Cref{lem:gen-exp-tail-moments} with the scale parameter of that lemma equal to one. For \eqref{eq:softmax-row-x}, we take \(W=x_{jk}\), \(w_0=\Lambda\), and \(q=m\). For \eqref{eq:softmax-row-y}, we take \(W=y_{jk}^2=1+x_{jk}\), \(w_0=1+\Lambda\le2\Lambda\), and \(q=r/2\). For \(m=0\) or \(r=0\), the corresponding sum equals one because the weights \(\omega_{jk}\) sum to one.

\emph{Step 2. Comparison with a Gaussian kernel.}
For part (ii), fix a column \(i\). Centering at \(b_i\), we define
\[
    z_j=\frac{\sqrt\gamma\,(b_j-b_i)}{\sigma\sqrt{1-2\gamma\bar\lambda}},
    \qquad K_{j\ell}=e^{-\|z_j-z_\ell\|^2/2}.
\]
By \eqref{eq:Omega-bounds} in \Cref{lem:inverse-bound} and \(z_i=0\), we have
\begin{equation}
    (1-2\gamma\bar\lambda)\tfrac12\|z_j\|^2\le x_{ji}\le\tfrac12\|z_j\|^2,
    \qquad K_{j\ell}=K_{ji}K_{\ell i}e^{z_j'z_\ell}\le e^{-x_{j\ell}}.
    \label{eq:gen-dm-compare}
\end{equation}
To bound \(\sum_j\omega_{jj}K_{ji}\), we use (a) \(1+z_j'z_\ell\le e^{z_j'z_\ell}\), (b) symmetry of \(K\) and \(2\omega_{jj}\omega_{\ell\ell}\le\omega_{jj}^2+\omega_{\ell\ell}^2\), and (c) \(\sum_\ell K_{j\ell}\le\sum_\ell e^{-x_{j\ell}}=1/\omega_{jj}\) from \eqref{eq:gen-dm-compare} and \eqref{eq:omega-def} to obtain
\begin{equation}
    \begin{aligned}
    &\Bigl(\sum_j\omega_{jj}K_{ji}\Bigr)^2+\Bigl\|\sum_j\omega_{jj}K_{ji}z_j\Bigr\|^2\\
    &\quad=\sum_{j,\ell}\omega_{jj}\omega_{\ell\ell}K_{ji}K_{\ell i}(1+z_j'z_\ell)\\
    &\quad\underset{\text{(a)}}{\le}\sum_{j,\ell}\omega_{jj}\omega_{\ell\ell}K_{j\ell}
     \underset{\text{(b)}}{\le}\sum_j\omega_{jj}^2\sum_\ell K_{j\ell}
     \underset{\text{(c)}}{\le}\sum_j\omega_{jj}\le J.
    \end{aligned}
    \label{eq:gen-dm-cs}
\end{equation}

\emph{Step 3. Bounding \(\sum_j\omega_{ji}x_{ji}^m\).}
For \(x_{ji}\le2\log(Jd)\), we use (a) the lower bound in \eqref{eq:gen-dm-compare}, (b) this restriction and \(2\gamma\bar\lambda\le1/2\) from \eqref{eq:gen-deriv-standing}, and (c) \(\gamma=\kappa/d\) and \(\log J\lesssim d\) to obtain
\begin{equation}
    \tfrac12\|z_j\|^2-x_{ji}
    \underset{\text{(a)}}{\le}\frac{2\gamma\bar\lambda}{1-2\gamma\bar\lambda}x_{ji}
    \underset{\text{(b)}}{\le} 8\gamma\bar\lambda\log(Jd)
    \underset{\text{(c)}}{\lesssim}1.
    \label{eq:gen-column-kernel-gap}
\end{equation}
For \(x_{ji}\le2\log(Jd)\), exponentiating \eqref{eq:gen-column-kernel-gap} gives \(e^{-x_{ji}}\lesssim K_{ji}\). Otherwise, \(x_{ji}^me^{-x_{ji}}\lesssim e^{-x_{ji}/2}\le1/J\). Splitting the sum at \(2\log(Jd)\) and dropping the nonnegative squared norm in \eqref{eq:gen-dm-cs} yields
\[
    \sum_j\omega_{ji}x_{ji}^m
    =\sum_j\omega_{jj}e^{-x_{ji}}x_{ji}^m
    \lesssim \log^m(Jd)\sum_j\omega_{jj}K_{ji}+1
    \lesssim \sqrt J\log^m(Jd).\qedhere
\]
\end{proof}

In the next two lemmas, \(\bar C\ge1\) and \(\Lambda\ge1\) are arbitrary, and implicit constants may depend on \(\bar C\) but not on \(\Lambda\). By \eqref{eq:softmax-row-y} in \Cref{lem:gen-distance-moments}, \(M_{4j}\le\bar C\Lambda^2\) holds for all \(j\) and \((b,V)\) with \(\Lambda=\log J\) or \(\log(Jd)\) and an absolute \(\bar C\). In the proof of \Cref{prop:gen-cov-approx}(ii), under group structure and \(\log J\lesssim d\), \eqref{eq:gen-group-envelope} in \Cref{lem:gen-cross-group-weights} gives \(M_{4j}\lesssim1\) with probability approaching one, so there we may take \(\Lambda=1\).

\begin{lemma}[Size of the Shift and Its Jacobian]
\label{lem:gen-standing-bounds}
Fix \(j\) and \((b,V)\). If \(M_{4j}(b,V)\le\bar C\Lambda^2\), then for \(0\le r\le4\) and \(W\in\R^{d\times d}\), we have
\begin{align}
    M_{rj}
    &\lesssim\Lambda^{r/2},
    \label{eq:gen-sb-moments}\\
    \|s_j\|&\lesssim\eta^{-1}\sqrt\Lambda,
    \label{eq:gen-standing-shift}\\
    \|\partial_{b_j}s_j\|_{\op}&\lesssim\Lambda,
    \label{eq:gen-standing-jacobian}\\
    |\tr(WP_j)|&\lesssim(d\,\omega_{jj}+\Lambda)\|W\|_{\op}.
    \label{eq:gen-standing-trace}
\end{align}
\end{lemma}

\begin{proof}
\emph{Step 1. Bounds on \(M_{rj}\), \(s_j\), and \(\partial_{b_j}s_j\).}
Since \(r\le4\), Jensen's inequality for the concave map \(u\mapsto u^{r/4}\) and \(M_{4j}\le\bar C\Lambda^2\) give
\[
    M_{rj}=\sum_k\omega_{jk}(y_{jk}^4)^{r/4}
         \le M_{4j}^{r/4}\lesssim\Lambda^{r/2}.
\]
With \(i=j\), the bounds in \eqref{eq:N-bound}--\eqref{eq:s-derivative-bounds} in \Cref{lem:softmax-derivatives} and \eqref{eq:gen-sb-moments} give
\[
    \eta\|s_j\|\lesssim M_{1j}\lesssim\sqrt\Lambda,\qquad
    \|\partial_{b_j}s_j\|_{\op}\lesssim M_{2j}\lesssim\Lambda.
\]

\emph{Step 2. Bounding \(\tr(WP_j)\).}
By the definition of \(\theta_k\) in \eqref{eq:shift-equation}, the bounds in \eqref{eq:N-bound} in \Cref{lem:softmax-derivatives}, \eqref{eq:gen-standing-shift}, and \(\|I_d-\gamma V_k\|_{\op}\le1\), we have
\[
    \eta\|\theta_k\|\le\eta\|b_k-b_j\|+\eta\|s_j\|\lesssim y_{jk}+\sqrt\Lambda.
\]
We multiply the bound on \(\eta\|\theta_k\|\) by \(\eta^{-1}\|g_{jk}\|\lesssim y_{jk}\) from \eqref{eq:N-bound} in \Cref{lem:softmax-derivatives}. Averaging with weights \(\omega_{jk}\) and applying \eqref{eq:gen-sb-moments} yields
\begin{equation}
    \sum_k\omega_{jk}\|\theta_k\|\|g_{jk}\|
    \lesssim M_{2j}+\sqrt\Lambda M_{1j}\lesssim\Lambda.
    \label{eq:gen-sb-rank-one}
\end{equation}
We premultiply the second line of \eqref{eq:gen-Pj-split} in \Cref{lem:gen-weight-derivatives} by \(W\) and take the trace. For (a), we use \(|\tr(B)|\le d\|B\|_{\op}\) and the bounds in \eqref{eq:H-bound} in \Cref{lem:inverse-bound} to obtain \(\|H_j\|_{\op}\lesssim1\) and \(\|\Gamma_j\|_{\op}\le2\gamma\bar\lambda\). For (b), we bound the sum over \(k\) by \eqref{eq:gen-sb-rank-one} and use \(d\gamma=\kappa\) and \(\Lambda\ge1\). This gives
\begin{align*}
    |\tr(WP_j)|
    &=\Bigl|\tr\{WH_j(\omega_{jj}I_d-\Gamma_j)\}
       +\sum_k\omega_{jk}g_{jk}'WH_j\theta_k\Bigr|\\
    &\underset{\text{(a)}}{\lesssim}\|W\|_{\op}
       \Bigl(d\,\omega_{jj}+d\gamma+\sum_k\omega_{jk}\|\theta_k\|\|g_{jk}\|\Bigr)\\
    &\underset{\text{(b)}}{\lesssim}\|W\|_{\op}(d\,\omega_{jj}+\Lambda).\qedhere
\end{align*}
\end{proof}

We join two points \((b^0,V^0),(b^1,V^1)\in(\R^d)^J\times\mathcal N^J\) by the segment \((b(t),V(t))\), \(t\in[0,1]\), and measure the size of the step by \(\delta_b\) and \(\delta_V\):
\begin{align}
    b(t)&=b^0+t(b^1-b^0),
    &\delta_b&=\sigma^{-1}\max_k\|b_k^1-b_k^0\|,\label{eq:gen-seg-beta-input}\\
    V(t)&=V^0+t(V^1-V^0),
    &\delta_V&=\max_k\|V_k^1-V_k^0\|_{\op}.
    \label{eq:gen-seg-cov-input}
\end{align}
We write \(s(t)\), \(P_j(t)\), and \(M_{4j}(t)\) for the values of \(s\), \(P_j\), and \(M_{4j}\) at \((b(t),V(t))\) and define
\begin{equation}
    \bar\delta=\sqrt{\gamma\Lambda}\,\delta_b+\gamma\Lambda\delta_V.
    \label{eq:gen-seg-scale}
\end{equation}

\begin{lemma}[Changes in \(s\) and \(\sum_j\tr(W_jP_j)\)]
\label{lem:gen-segment-increments}
Suppose \(M_{4j}(t)\le\bar C\Lambda^2\) for all \(j\) and \(t\in[0,1]\). Then for any \(W_1,\dots,W_J\in\R^{d\times d}\), we have
\begin{align}
    \|s(1)-s(0)\|
    &\lesssim \eta^{-1}\sqrt{J\Lambda}\,\bar\delta,
    \label{eq:gen-segment-shift}\\
    \Bigl|\sum_j\tr\bigl[W_j\{P_j(1)-P_j(0)\}\bigr]\Bigr|
    &\lesssim J(d+\Lambda)\bar\delta\max_j\|W_j\|_{\op}.
    \label{eq:gen-segment-trace}
\end{align}
\end{lemma}

\begin{proof}
By convexity of \(\mathcal N\), \(V(t)\in\mathcal N^J\), so \Cref{lem:gen-weight-derivatives,lem:gen-standing-bounds} apply along the segment. Suppressing \(t\), we use \eqref{eq:gen-seg-beta-input}--\eqref{eq:gen-seg-cov-input} for \(\dot b_k\) and \(\dot V_k\), the bounds in \eqref{eq:gen-range-bounds} for \(\Omega_k\) and \(H_j\), and \(V_k\in\mathcal N\) for \(\|V_k\|_{\op}\) to obtain
\begin{equation}
    \|\dot b_k\|\le\sigma\delta_b,\quad
    \|\dot V_k\|_{\op}\le\delta_V,\quad
    \|\Omega_k\|_{\op}\lesssim\gamma,\quad
    \|V_k\|_{\op}+\|H_j\|_{\op}\lesssim1.
    \label{eq:gen-seg-norms}
\end{equation}

\emph{Step 1. Bounding \(\dot\omega_{jk}\).}
For fixed \(j\), let \(z_k=1+y_{jk}/\sqrt\Lambda\). By \eqref{eq:gen-sb-moments} in \Cref{lem:gen-standing-bounds}, we have
\begin{equation}
    \sum_k\omega_{jk}z_k^4\lesssim1+\Lambda^{-2}M_{4j}\lesssim1.
    \label{eq:gen-seg-fourth-moment}
\end{equation}
By \eqref{eq:N-bound} in \Cref{lem:softmax-derivatives}, \eqref{eq:gen-standing-shift} in \Cref{lem:gen-standing-bounds}, and the definition of \(\theta_k\) in \eqref{eq:shift-equation}, we have
\begin{equation}
    \eta^{-1}\|g_{jk}\|\lesssim y_{jk},\qquad
    \eta\|s_j\|\lesssim\sqrt\Lambda,\qquad
    \eta\|\theta_k\|\lesssim y_{jk}+\sqrt\Lambda=\sqrt\Lambda\,z_k.
    \label{eq:gen-seg-envelopes}
\end{equation}
Starting from \eqref{eq:gen-exponent-path-deriv} in \Cref{lem:gen-weight-derivatives}, we use (a) the bounds in \eqref{eq:gen-seg-norms} and \eqref{eq:gen-seg-envelopes}, then (b) \(1\le z_k\), \(y_{jk}\le\sqrt\Lambda\,z_k\), and \eqref{eq:gen-seg-scale} to obtain
\begin{align}
    |\dot x_{jk}|
    &=\bigl|g_{jk}'(\dot b_k-\dot b_j)+(\sigma^2/2)g_{jk}'\dot V_k g_{jk}\bigr|\notag\\
    &\underset{\text{(a)}}{\lesssim}\sqrt\gamma\,\delta_b y_{jk}+\gamma\delta_Vy_{jk}^2
    \underset{\text{(b)}}{\le}
      \bar\delta z_k^2.
    \label{eq:gen-seg-exponent-change}
\end{align}
We next bound \(\sum_k|\dot\omega_{jk}|z_k^2\). Equality (a) follows from \eqref{eq:gen-weight-path-identity} in \Cref{lem:gen-weight-derivatives}. In (b), we apply Cauchy--Schwarz with weights \(\omega_{jk}\) and bound the weighted variance of \(\dot x_{jk}\) by its second moment. In (c), we substitute \eqref{eq:gen-seg-exponent-change} and use the fourth-moment bound in \eqref{eq:gen-seg-fourth-moment}. This gives
\begin{equation}
    \begin{aligned}
    \sum_k|\dot\omega_{jk}|z_k^2
    &\underset{\text{(a)}}{=}\sum_k\omega_{jk}z_k^2\Bigl|\dot x_{jk}-\sum_\ell\omega_{j\ell}\dot x_{j\ell}\Bigr|\\
    &\underset{\text{(b)}}{\le}\Bigl(\sum_k\omega_{jk}z_k^4\Bigr)^{1/2}
        \Bigl(\sum_k\omega_{jk}\dot x_{jk}^2\Bigr)^{1/2}
    \underset{\text{(c)}}{\lesssim}\bar\delta.
    \end{aligned}
    \label{eq:gen-seg-weights}
\end{equation}

\emph{Step 2. Bounding \(\|\dot s_j\|\).}
For (a), we multiply \eqref{eq:shift-path} in \Cref{lem:gen-weight-derivatives} by \(H_j\) and apply \eqref{eq:gen-seg-norms} and \eqref{eq:gen-seg-envelopes}. We then use (b) the bound on \(|\dot x_{jk}|\) in \eqref{eq:gen-seg-exponent-change} and the definition of \(\bar\delta\) in \eqref{eq:gen-seg-scale}, and (c) \(z_k^3\le z_k^4\), the fourth-moment bound in \eqref{eq:gen-seg-fourth-moment}, and \(\Lambda\ge1\). This gives
\begin{align*}
    \eta\|\dot s_j\|
    &\underset{\text{(a)}}{\lesssim} \sqrt\gamma\,\delta_b+\gamma\delta_V\sqrt\Lambda
      +\sqrt\Lambda\sum_k\omega_{jk}|\dot x_{jk}|z_k\\
    &\underset{\text{(b)}}{\lesssim} \bar\delta/\sqrt\Lambda
       +\sqrt\Lambda\,\bar\delta\sum_k\omega_{jk}z_k^3
     \underset{\text{(c)}}{\lesssim}\sqrt\Lambda\,\bar\delta.
\end{align*}
By \eqref{eq:gen-seg-scale} and \(\eta=\sqrt\gamma/\sigma\), we have
\begin{equation}
    \|\dot s_j\|\lesssim\eta^{-1}\sqrt\Lambda\,\bar\delta
    =\sigma(\delta_b\Lambda+\sqrt\gamma\,\delta_V\Lambda^{3/2}).
    \label{eq:gen-seg-sdot}
\end{equation}
Integrating \eqref{eq:gen-seg-sdot} over \(t\in[0,1]\) bounds \(\|s_j(1)-s_j(0)\|\). Squaring and summing over \(j\) yields \eqref{eq:gen-segment-shift}.

\emph{Step 3. Bounding \(\tr(W_j\dot P_j)\).} By homogeneity, we may assume \(\max_j\|W_j\|_{\op}\le1\). Since \(z_k\ge1\), we have \(\sum_k|\dot\omega_{jk}|\lesssim\bar\delta\) by \eqref{eq:gen-seg-weights}. Using \eqref{eq:gen-seg-norms} and \eqref{eq:gen-seg-scale}, we obtain
\begin{align}
    \|\dot\Gamma_j\|_{\op}
    &=\gamma\Bigl\|\sum_k(\dot\omega_{jk}V_k+\omega_{jk}\dot V_k)\Bigr\|_{\op}
      \lesssim\gamma(\bar\delta+\delta_V)\lesssim\bar\delta,\notag\\
    \|\dot H_j\|_{\op}&=\|H_j\dot\Gamma_j H_j\|_{\op}\lesssim\bar\delta.
    \label{eq:gen-seg-inverse-change}
\end{align}
Applying \eqref{eq:gen-seg-norms}, \eqref{eq:gen-seg-envelopes}, \eqref{eq:gen-seg-sdot}, and \eqref{eq:gen-seg-scale} to \eqref{eq:shift-path-factors} in the proof of \Cref{lem:gen-weight-derivatives} gives
\begin{align}
    \eta\|\dot\theta_k\|&\lesssim \sqrt\gamma\,\delta_b+\gamma\delta_V\sqrt\Lambda+\sqrt\Lambda\,\bar\delta
    \lesssim \sqrt\Lambda\,\bar\delta,\label{eq:gen-seg-theta-change}\\
    \eta^{-1}\|\dot g_{jk}\|&\lesssim\gamma\delta_V y_{jk}+\sqrt\gamma\,\delta_b
    \lesssim\sqrt\Lambda\,\bar\delta z_k.
    \label{eq:gen-seg-g-change}
\end{align}
We premultiply the first line of \eqref{eq:gen-Pj-split} in \Cref{lem:gen-weight-derivatives} by \(W_j\), take the trace, and use \(\tr(W_jH_j\theta_k g_{jk}')=g_{jk}'W_jH_j\theta_k\). The factors \(\eta\) and \(\eta^{-1}\) in \eqref{eq:gen-seg-envelopes} and \eqref{eq:gen-seg-theta-change}--\eqref{eq:gen-seg-g-change} cancel in the product and its derivative. Using \eqref{eq:gen-seg-inverse-change} for \(\dot H_j\) gives
\begin{align}
    |g_{jk}'W_jH_j\theta_k|&\lesssim\Lambda z_k^2,\label{eq:gen-seg-trace-product}\\
    \Bigl|\frac{d}{dt}(g_{jk}'W_jH_j\theta_k)\Bigr|
      &=\bigl|\dot g_{jk}'W_jH_j\theta_k+g_{jk}'W_j\dot H_j\theta_k+g_{jk}'W_jH_j\dot\theta_k\bigr|
      \lesssim\Lambda\bar\delta z_k^2.
    \label{eq:gen-seg-trace-product-change}
\end{align}
For (a), we differentiate \(\tr(W_jP_j)\) by the product rule and apply \eqref{eq:gen-seg-trace-product}--\eqref{eq:gen-seg-trace-product-change} to each summand. For (b), we use \eqref{eq:gen-seg-weights}, \eqref{eq:gen-seg-inverse-change}, and \(\sum_k\omega_{jk}z_k^2\lesssim1\) by \eqref{eq:gen-seg-fourth-moment}. This yields
\begin{align}
    \tr(W_jP_j)&=\tr\{W_j[I_d-(1-\omega_{jj})H_j]\}
    +\sum_k\omega_{jk}g_{jk}'W_jH_j\theta_k,\notag\\
    |\tr(W_j\dot P_j)|
    &\underset{\text{(a)}}{\lesssim}d\bigl(|\dot\omega_{jj}|+\|\dot H_j\|_{\op}\bigr)
      +\Lambda\sum_k\bigl(|\dot\omega_{jk}|+\bar\delta\omega_{jk}\bigr)z_k^2\notag\\
    &\underset{\text{(b)}}{\lesssim}(d+\Lambda)\bar\delta.
    \label{eq:gen-seg-trace-change}
\end{align}
Integrating \eqref{eq:gen-seg-trace-change} over \(t\in[0,1]\), summing over \(j\), and restoring the factor \(\max_j\|W_j\|_{\op}\) gives \eqref{eq:gen-segment-trace}.
\end{proof}

In the remaining two lemmas, \(V=\Sigma\).

\begin{lemma}[Sums of Derivative Bounds for Growing Dimension]
\label{lem:gen-scaled-derivatives}
Let \(m_{ji}^{(r,q)}\) be as in \Cref{lem:softmax-derivatives}. For \(r,q\in\{1,2\}\), we have
\begin{align}
    \max_j\|\partial_{b_j}^2s_j\|_{\op}
    &\lesssim \eta\log^{3/2}(Jd),
    \label{eq:gen-oracle-second-tilde}\\
    \max_j\sum_i m_{ji}^{(r,q)}
    &\lesssim\log^{(r+q)/2}(Jd).
    \label{eq:gen-scaled-envelope-rows}
\end{align}
If \(\log J\lesssim d\), then for all real \(t_j\), we have
\begin{align}
    \max_i\sum_j m_{ji}^{(r,q)}
    &\lesssim\sqrt J\log^{(r+q)/2}(Jd),
    \label{eq:gen-scaled-envelope-columns}\\
    \sum_i\Bigl(\sum_j m_{ji}^{(r,q)}t_j\Bigr)^2
    &\lesssim\sqrt J\log^{r+q}(Jd)\sum_j t_j^2.
    \label{eq:gen-scaled-weighted-sum}
\end{align}
\end{lemma}

\begin{proof}
\emph{Step 1. Bounds on \(\partial_{b_j}^2s_j\) and \(\sum_i m_{ji}^{(r,q)}\).}
We use (a) the bound in \eqref{eq:gen-scaled-third} in \Cref{lem:softmax-derivatives} with \(i=j\) and (b) the bound in \eqref{eq:derivative-row} in \Cref{lem:softmax-moments}. With \(\Lambda=\log(Jd)\), the inequality \eqref{eq:softmax-row-y} in \Cref{lem:gen-distance-moments} bounds \(M_{3j}\) and \(M_{r+q,j}\). We obtain
\begin{align*}
    \|\partial_{b_j}^2s_j\|_{\op}
       &\underset{\text{(a)}}{\lesssim}\eta M_{3j}
       \lesssim\eta\log^{3/2}(Jd),\\
    \sum_i m_{ji}^{(r,q)}
       &\underset{\text{(b)}}{\le}3M_{r+q,j}
       \lesssim\log^{(r+q)/2}(Jd).
\end{align*}

\emph{Step 2. Bounding \(\sum_jm_{ji}^{(r,q)}\).}
When \(\log J\lesssim d\), the bound \(y_{ji}^p\lesssim1+x_{ji}^{p/2}\) and \eqref{eq:gen-scaled-column-moment-rho} in \Cref{lem:gen-distance-moments} give
\begin{equation}
    \max_i\sum_j\omega_{ji}y_{ji}^p\lesssim\sqrt J\log^{p/2}(Jd)
    \qquad(0\le p\le4).
    \label{eq:gen-column-y-moments}
\end{equation}
For (a), we separate \(m_{ii}^{(r,q)}=M_{r+q,i}\) and extend the sum over \(j\ne i\) to all \(j\). For (b), the inequality \eqref{eq:softmax-row-y} in \Cref{lem:gen-distance-moments} bounds \(M_{r+q,i}\) and \(M_{rj}\). We then apply \eqref{eq:gen-column-y-moments} with \(p=r+q\) and \(p=q\) to the two terms in the sum over \(j\) to obtain
\begin{align*}
    \sum_jm_{ji}^{(r,q)}
    &\underset{\text{(a)}}{\le} M_{r+q,i}+\sum_j\omega_{ji}\{y_{ji}^{r+q}+M_{rj}y_{ji}^q\}\\
    &\underset{\text{(b)}}{\lesssim}\sqrt J\log^{(r+q)/2}(Jd).
\end{align*}

\emph{Step 3. Bounding the weighted sum.}
For \eqref{eq:gen-scaled-weighted-sum}, we apply (a) Cauchy--Schwarz with weights \(m_{ji}^{(r,q)}\) for each \(i\) and interchange the sums over \(i,j\). In (b), we bound the column and row sums by \eqref{eq:gen-scaled-envelope-columns} and \eqref{eq:gen-scaled-envelope-rows}, respectively. This yields
\begin{align*}
    \sum_i\Bigl(\sum_j m_{ji}^{(r,q)}t_j\Bigr)^2
    &\underset{\text{(a)}}{\le}
       \Bigl(\max_i\sum_jm_{ji}^{(r,q)}\Bigr)\sum_jt_j^2\sum_i m_{ji}^{(r,q)}\\
    &\underset{\text{(b)}}{\lesssim}\sqrt J\log^{r+q}(Jd)\sum_j t_j^2.\qedhere
\end{align*}
\end{proof}

\begin{lemma}[Gradient and Hessian of \(R_1\)]
\label{lem:gen-oracle-sure-deterministic-derivatives}
Suppose \(\log J\lesssim d\). For \(R_1(b)=R_1(b,\Sigma)\) and all \(b\in(\R^d)^J\), we have
\begin{align}
    \max_i\|\nabla_{b_i}^2R_1(b)\|_{\op}
    &\lesssim\sqrt J\log^{3/2}(Jd)\bigl(\sqrt{\log(Jd)}+\eta\max_j\|b_j-\beta_j\|\bigr),
    \label{eq:gen-sure-hessian-bound}\\
    \sum_i\|\nabla_{b_i}R_1(b)\|^2
    &\lesssim\sqrt J\log^2(Jd)\bigl(Jd\sigma^2\log(Jd)+\|b-\beta\|^2\bigr).
    \label{eq:gen-sure-gradient-every-b}
\end{align}
\end{lemma}

\begin{proof}
\emph{Step 1. Derivatives of \(\mathcal D\).}
With \(V=\Sigma\), \(\eta=\sqrt\gamma/\sigma\), and \(d\gamma=\kappa\), the bound \eqref{eq:trace-block} in \Cref{lem:softmax-moments} for \(q=1,2\) gives
\begin{equation}
    \|\nabla_{b_i}\mathcal D\|\lesssim\sigma d\sqrt\gamma\sum_jm_{ji}^{(2,1)},
    \qquad
    \|\nabla_{b_i}^2\mathcal D\|_{\op}\lesssim\kappa\sum_jm_{ji}^{(2,2)}.
    \label{eq:gen-sure-trace-derivs}
\end{equation}

\emph{Step 2. Bounding \(\|\nabla_{b_i}^2 R_1\|_{\op}\).} We differentiate \(R_1\) in \eqref{eq:shift-sure-terms} twice along a unit vector \(v\) in block \(i\). For (a), the inequality \eqref{eq:gen-sure-trace-derivs} bounds \(D_i^2\mathcal D\), and the inequalities \eqref{eq:s-derivative-bounds}--\eqref{eq:gen-scaled-third} in \Cref{lem:softmax-derivatives} bound \(D_i s_i\) and \(D_i^2s_j\). For (b), we use \eqref{eq:gen-scaled-envelope-columns} in \Cref{lem:gen-scaled-derivatives} and \(m_{ii}^{(1,1)}=M_{2i}\lesssim\log(Jd)\) by \eqref{eq:softmax-row-y} in \Cref{lem:gen-distance-moments}. This yields
\begin{align*}
    D_i^2 R_1
    &=D_i^2\mathcal D-2v'D_i s_i-\sum_j(b_j-\beta_j)'D_i^2s_j,\\
    \|\nabla_{b_i}^2 R_1\|_{\op}
    &=\sup_{\|v\|=1}|D_i^2 R_1|\\
    &\underset{\text{(a)}}{\lesssim} \sum_jm_{ji}^{(2,2)}+m_{ii}^{(1,1)}
      +\eta\max_j\|b_j-\beta_j\|\sum_jm_{ji}^{(1,2)}\\
    &\underset{\text{(b)}}{\lesssim}\sqrt J\bigl\{\log^2(Jd)
       +\eta\log^{3/2}(Jd)\max_j\|b_j-\beta_j\|\bigr\}.
\end{align*}

\emph{Step 3. Bounding \(\sum_i\|\nabla_{b_i}R_1\|^2\).} Differentiating \(R_1=\mathcal D-\mathcal C\) in \eqref{eq:shift-sure-terms} once in block \(i\) and applying \eqref{eq:s-derivative-bounds} in \Cref{lem:softmax-derivatives} and \eqref{eq:gen-sure-trace-derivs} gives
\begin{align}
    \nabla_{b_i}R_1
    &=\nabla_{b_i}\mathcal D-\underbrace{\Bigl\{s_i+\sum_j(\partial_{b_i}s_j)'(b_j-\beta_j)\Bigr\}}_{\nabla_{b_i}\mathcal C},\notag\\
    \|\nabla_{b_i}R_1\|
    &\lesssim\sigma d\sqrt\gamma\sum_jm_{ji}^{(2,1)}
        +\|s_i\|+\sum_jm_{ji}^{(1,1)}\|b_j-\beta_j\|.
    \label{eq:gen-sure-gradient-block}
\end{align}
We square \eqref{eq:gen-sure-gradient-block} and sum over \(i\). In (a), the inequality \eqref{eq:gen-standing-shift} in \Cref{lem:gen-standing-bounds} with \(\Lambda=\log(Jd)\) bounds \(\|s_i\|\). We apply \eqref{eq:gen-scaled-weighted-sum} in \Cref{lem:gen-scaled-derivatives} with \(q=1\) to both sums over \(j\), taking \((r,t_j)=(2,1)\) for the first and \((1,\|b_j-\beta_j\|)\) for the second. In (b), we use \(\gamma=\kappa/d\) and \(\log(Jd)\ge1\). We obtain
\begin{align*}
    \sum_i\|\nabla_{b_i}R_1\|^2
    &\underset{\text{(a)}}{\lesssim} \sigma^2d^2\gamma J^{3/2}\log^3(Jd)
        + J\sigma^2\gamma^{-1}\log(Jd)+\sqrt J \log^2(Jd)\sum_j\|b_j-\beta_j\|^2\\
    &\underset{\text{(b)}}{\lesssim}\sqrt J\log^2(Jd)\bigl(Jd\sigma^2\log(Jd)+\|b-\beta\|^2\bigr).\qedhere
\end{align*}
\end{proof}

%% file: appendix/implementation.tex
\section{Implementation}
\label{sec:implementation}

\subsection{Evaluating SURE}

With \(P_j=\partial\tilde\beta_j/\partial\hat\beta_j\) as in Appendix~\ref{sec:proof-notation}, let
\[
    H_j \coloneqq (I_d-\Gamma_j)^{-1},\qquad
    g_{jk} \coloneqq \sigma^{-2}\widehat\Omega_k(\hat\beta_k-\hat\beta_j).
\]

\begin{lemma}[Computation of the Jacobian]\label{lem:jacobian}
Suppose that \(I_d-\Gamma_j\) and \(I_d-\gamma\widehat\Sigma_k\), \(k=1,\dots,J\), are invertible. With the covariance estimates and \(\gamma\) held fixed, we have
\[
    P_j-I_d=H_j\sum_{k\ne j}\omega_{jk}
    \Bigl[\{\hat\beta_k-\hat\beta_j-(I_d-\gamma\widehat\Sigma_k)(\tilde\beta_j-\hat\beta_j)\}g_{jk}'-I_d\Bigr].
\]
\end{lemma}

\begin{samepage}
\begin{proof}
We evaluate the first formula for \(P_j\) in \eqref{eq:gen-Pj-split} of \Cref{lem:gen-weight-derivatives} at \((b,V)=(\hat\beta,\widehat\Sigma)\), where \(\theta_k=\hat\beta_k-\hat\beta_j-(I_d-\gamma\widehat\Sigma_k)(\tilde\beta_j-\hat\beta_j)\). We subtract \(I_d\) and use \(g_{jj}=0\) together with \(1-\omega_{jj}=\sum_{k\ne j}\omega_{jk}\) to obtain the stated sum over \(k\ne j\).
\end{proof}
\end{samepage}

\begin{samepage}
When \(\tilde\beta\ne\hat\beta\), the unconstrained minimizer of \eqref{eq:SURE} is
\[
    \widehat\alpha \coloneqq
        \frac{\sigma^2\sum_{j=1}^J\tr\{\widehat\Sigma_j(I_d-P_j)\}}
             {\sum_{j=1}^J\|\tilde\beta_j-\hat\beta_j\|^2}.
\]
Projecting \(\widehat\alpha\) onto \([0,1]\) gives the constrained minimizer. When \(\tilde\beta=\hat\beta\), \eqref{eq:SURE} is affine in \(\alpha\). Breaking ties in favor of zero gives
\begin{equation}
    \check\alpha=
    \begin{cases}
       \min\{1,\max\{0,\widehat\alpha\}\}, & \tilde\beta\ne\hat\beta,\\
       \ind\{\widehat r(1)<\widehat r(0)\}, & \tilde\beta=\hat\beta.
    \end{cases}
    \label{eq:alpha-projection}
\end{equation}
\end{samepage}

\subsection{Choosing the Tuning Parameter}
\label{sec:gamma-grid}

As discussed in \Cref{sec:estimation}, our theory fixes \(\gamma=\kappa/d\). In the simulations and applications, we set \(\gamma=c/M\) when \(M\coloneqq\max_k\lambda_{\max}(\widehat\Sigma_k)>0\). We choose \(c\) from 20 values equally spaced on a log scale from \(0.005\) to \(0.9\).

For \(M>0\), we have \(\widehat\Sigma_k\preceq M I_d\) and hence
\[
    I_d-\gamma\widehat\Sigma_k\succeq(1-c)I_d,\qquad
    I_d-\Gamma_j=\sum_k\omega_{jk}(I_d-\gamma\widehat\Sigma_k)
    \succeq(1-c)I_d.
\]
Since \(c\le0.9\), all the inverses in \Cref{lem:jacobian} exist. If \(M=0\), then \(\widehat\Sigma_j=0\) for every \(j\), so \eqref{eq:SURE} reduces to \(\widehat r(\alpha)=\alpha^2\|\tilde\beta-\hat\beta\|^2\). Minimizing this criterion with ties broken in favor of zero gives \(\check\alpha=0\) and hence the naïve estimator for every \(\gamma>0\).

\paragraph{The One-Standard-Error Rule.}
Suppose \(M>0\). For fixed \(\gamma\), substituting \eqref{eq:beta-alpha} into \eqref{eq:SURE} gives \(\widehat r(\alpha)=\sum_j\widehat r_j(\alpha,\gamma)\) with
\begin{equation}
    \widehat r_j(\alpha,\gamma)
    =\alpha^2\|\tilde\beta_j-\hat\beta_j\|^2
    +\sigma^2\tr\!\left\{\widehat\Sigma_j[I_d+2\alpha(P_j-I_d)]\right\}.
    \label{eq:cell-sure}
\end{equation}
At each \(\gamma\), we choose \(\check\alpha(\gamma)\) by \eqref{eq:alpha-projection}. Let \(\hat\gamma\) be the smallest minimizer of \(\sum_j\widehat r_j(\check\alpha(\gamma),\gamma)\) over the grid. For each candidate \(\gamma\), define the differences and their mean by
\begin{equation}
    z_j(\gamma)=\widehat r_j(\check\alpha(\gamma),\gamma)-\widehat r_j(\check\alpha(\hat\gamma),\hat\gamma),\qquad
    \bar z(\gamma)=\frac1J\sum_j z_j(\gamma).
    \label{eq:grid-differences}
\end{equation}
For \(J>1\), we favor more pooling by choosing the smallest grid value whose SURE is within one estimated standard error of the minimum. Equivalently, \(\check\gamma\) is the smallest grid value satisfying
\begin{equation}
    \bar z(\gamma)\le\left\{\frac{\sum_j(z_j(\gamma)-\bar z(\gamma))^2}{J(J-1)}\right\}^{1/2}.
    \label{eq:grid-rule}
\end{equation}
The right-hand side estimates the standard error of \(\bar z(\gamma)\) under the assumption that the \(z_j(\gamma)\) are independent. The rule is heuristic since each \(z_j(\gamma)\) uses all preliminary estimates.

For \(J=1\), all grid values give the same SURE, so we take \(\check\gamma=\hat\gamma=0.005/M\).

The next lemma shows that the selected \(c\) and the final estimates do not depend on the normalization \(\sigma^2=J/n\) used to define \(\widehat\Sigma_j\).

\begin{lemma}[Normalization]\label{lem:normalization}
Suppose \(M>0\). Holding the \(\hat\beta_k\) fixed, replace \(\sigma^2\) by \(1\) and each \(\widehat\Sigma_k\) by \(\sigma^2\widehat\Sigma_k\) throughout the procedure, including in \eqref{eq:omega-def} and \eqref{eq:exp_weighted_estimator}. Then \(M\) becomes \(\sigma^2 M\). Let \(\widehat r_j^*\) denote the resulting right-hand side of \eqref{eq:cell-sure}. For every cell \(j\), grid value \(c\), and \(\alpha\in[0,1]\), we have
\begin{equation}
    \widehat r_j^*\!\left(\alpha,\frac{c}{\sigma^2 M}\right)
    =\widehat r_j\!\left(\alpha,\frac{c}{M}\right).
    \label{eq:cell-sure-normalization}
\end{equation}
For \(J>1\), the rule in \eqref{eq:grid-rule} selects the same \(c\) under both normalizations, and the final estimates are identical.
\end{lemma}

\begin{proof}
\emph{Step 1. Weights and debiased exponentially weighted estimates.}
At fixed \(c\), the tuning parameter changes from \(\gamma=c/M\) to \(\gamma/\sigma^2=c/(\sigma^2 M)\). This gives
\[
    \frac{\gamma}{\sigma^2}(\sigma^2\widehat\Sigma_k)=\gamma\widehat\Sigma_k,\qquad
    \frac{\gamma}{\sigma^2}(I_d-\gamma\widehat\Sigma_k)^{-1}=\sigma^{-2}\widehat\Omega_k.
\]
The weights in \eqref{eq:omega-def} and \(\Gamma_j\) in \eqref{eq:exp_weighted_estimator} are unchanged. Hence \eqref{eq:exp_weighted_estimator} gives the same \(\tilde\beta_j\) as a function of \(\hat\beta\), and therefore the same \(P_j\).

\emph{Step 2. SURE and the grid choice.}
With \(\tilde\beta_j\) and \(P_j\) unchanged, replacing \((\sigma^2,\widehat\Sigma_j)\) by \((1,\sigma^2\widehat\Sigma_j)\) in \eqref{eq:cell-sure} proves \eqref{eq:cell-sure-normalization}. Summing over \(j\) and applying \eqref{eq:alpha-projection} yields the same \(\check\alpha\) and minimum SURE at each \(c\). Rescaling preserves the grid order, so \(\hat\gamma\) becomes \(\hat\gamma/\sigma^2\). Hence the differences in \eqref{eq:grid-differences} at each \(c\), the selected \(c\) in \eqref{eq:grid-rule}, and the estimates in \eqref{eq:final-estimator} are unchanged.
\end{proof}

%% file: support/simulations.tex
\section{Monte Carlo Results}

\Cref{tab:mc-40,tab:mc-160} give the values plotted in \Cref{fig:mc-loss-40,fig:mc-loss-160} of the paper. Each entry is the average, over 1,000 replications,
of the ratio of the estimator's sum of squared errors to that of the
sample means. We choose \(\gamma\) by SURE using the one-standard-error
rule in Appendix~\ref{sec:implementation} of the paper.

In the strong and weak group designs, the oracle averages 10 cell means when
\(J=40\) and 40 cell means when \(J=160\). Since all cells have the
same number of observations, the oracle estimate in each cell has
one-tenth and one-fortieth of the variance of the cell's sample mean,
respectively.

In the grid design, we space the \(J\) means evenly along the same
line segment for both values of \(J\). In the i.i.d.\ design with
\(d=1\), we draw a separate set of means for each value of \(J\).
For \(d=7\) and \(J=40\), we instead use the first 40 of the 160 coefficient vectors
drawn for \(J=160\). In each design, we hold the coefficients fixed
across replications and values of \(m\).

\input{tables/scalarrows}
\input{tables/vectorrows}
\input{tables/simulation-rows}
\newcommand{\mctable}[2]{%
\begin{table}[htbp]
    \centering
    \caption{Mean relative loss with \(J=#1\) cells}
    \label{tab:mc-#1}
    \setlength{\tabcolsep}{3pt}
    \begin{tabular*}{\linewidth}{@{\extracolsep{\fill}}rrlrrrr@{}}
        \toprule
        \(d\) & \(m\) & Design & Proposed & \(k\)-means & NPMLE-EB & Oracle \\
        \midrule
        #2
        \bottomrule
    \end{tabular*}
    \par\smallskip
    \begin{minipage}{\linewidth}
        Here \(d\) is the number of coefficients per cell and \(m\) is
        the number of observations per cell. Errors are Gaussian for
        \(d=1\) and uniform for \(d=7\). The oracle knows the group
        assignments in the strong and weak group designs and is not
        defined (---) in the other two designs.
    \end{minipage}
\end{table}}
\mctable{40}{\scalarrows\midrule\vectorrows}
\mctable{160}{\simulationrows}

\begin{figure}[htbp]
    \centering
    \includegraphics[width=\linewidth]{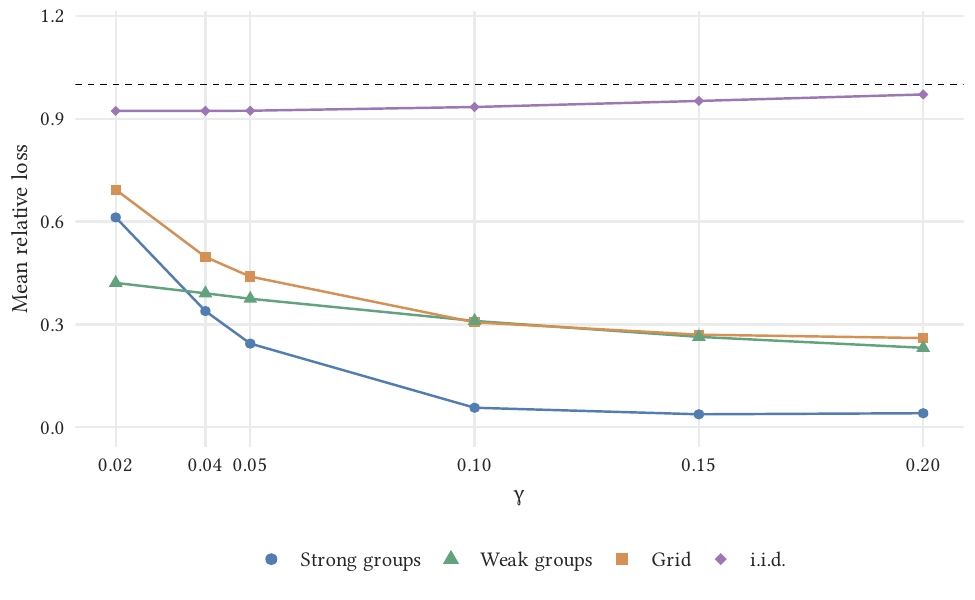}
    \caption{Mean relative loss of the proposed estimator as \(\gamma\) varies,
    with \(J=160\), \(m=80\), and \(d=5\). We choose \(\alpha\) by SURE at each \(\gamma\).
    Each point is an average over 1,000 replications. The dashed line
    marks the relative loss of the naïve estimator, which equals one.}
    \label{fig:mc-gamma}
\end{figure}

\paragraph{Sensitivity to the Choice of \(\kappa\).}
We use the four designs in \Cref{sec:simulations} of the paper, but with \(J=160\)
cells, \(m=80\) observations per cell, and \(d=5\) coefficients per cell.
We let \(u_5\) be the unit vector proportional to \((0.70,0.85,1.00,1.15,1.30)'\).
As in the designs with \(d=7\), the errors are uniformly distributed on \([-\sqrt3,\sqrt3]\).
We vary \(\kappa\) from 0.10 to 1, corresponding to values of
\(\gamma=\kappa/5\) between 0.02 and 0.20. For each fixed value of
\(\gamma\), we choose \(\alpha\) by SURE. \Cref{fig:mc-gamma} reports the results.

In the i.i.d.\ design (\Cref{fig:mc-gamma}), mean relative loss varies little with the
choice of \(\gamma\), ranging from 0.92 to 0.97. In the strong group
design, however, choosing too small a value of \(\gamma\) leads us to pool
estimates across groups. In this design, mean relative loss falls from
0.61 at \(\gamma=0.02\) to 0.04 at \(\gamma=0.15\).

%% file: tables/scalarrows.tex
\newcommand{\scalarrows}{%
1 & 40 & Strong group & 0.291 & 0.294 & 0.269 & 0.102 \\
 &  & Weak group & 0.724 & 1.370 & 0.789 & 0.102 \\
 &  & Grid & 0.994 & 1.419 & 1.249 & --- \\
 &  & i.i.d. & 0.969 & 1.326 & 1.152 & --- \\
\addlinespace[4pt]
1 & 160 & Strong group & 0.164 & 0.128 & 0.213 & 0.099 \\
 &  & Weak group & 0.923 & 1.231 & 0.962 & 0.099 \\
 &  & Grid & 1.017 & 2.218 & 1.487 & --- \\
 &  & i.i.d. & 1.022 & 1.625 & 1.323 & --- \\
}

%% file: tables/vectorrows.tex
\newcommand{\vectorrows}{%
7 & 40 & Strong group & 0.211 & 0.117 & 0.930 & 0.101 \\
 &  & Weak group & 0.207 & 0.293 & 0.810 & 0.100 \\
 &  & Grid & 0.289 & 0.530 & 0.953 & --- \\
 &  & i.i.d. & 0.820 & 2.212 & 1.000 & --- \\
\addlinespace[4pt]
7 & 160 & Strong group & 0.119 & 0.101 & 0.904 & 0.101 \\
 &  & Weak group & 0.248 & 0.365 & 0.860 & 0.099 \\
 &  & Grid & 0.331 & 0.701 & 0.971 & --- \\
 &  & i.i.d. & 0.947 & 6.514 & 1.000 & --- \\
}

%% file: tables/simulation-rows.tex
\newcommand{\simulationrows}{%
1 & 40 & Strong group & 0.118 & 0.105 & 0.128 & 0.026 \\
 &  & Weak group & 0.675 & 1.227 & 0.682 & 0.025 \\
 &  & Grid & 0.957 & 1.331 & 1.035 & --- \\
 &  & i.i.d. & 0.945 & 1.324 & 1.027 & --- \\
\addlinespace[4pt]
1 & 160 & Strong group & 0.042 & 0.025 & 0.075 & 0.024 \\
 &  & Weak group & 0.833 & 1.114 & 0.808 & 0.025 \\
 &  & Grid & 0.992 & 2.179 & 1.168 & --- \\
 &  & i.i.d. & 0.995 & 2.037 & 1.140 & --- \\
\midrule
7 & 40 & Strong group & 0.086 & 0.032 & 0.723 & 0.025 \\
 &  & Weak group & 0.149 & 0.237 & 0.543 & 0.025 \\
 &  & Grid & 0.196 & 0.363 & 0.798 & --- \\
 &  & i.i.d. & 0.806 & 2.533 & 0.998 & --- \\
\addlinespace[4pt]
7 & 160 & Strong group & 0.030 & 0.025 & 0.624 & 0.025 \\
 &  & Weak group & 0.173 & 0.269 & 0.541 & 0.025 \\
 &  & Grid & 0.213 & 0.448 & 0.859 & --- \\
 &  & i.i.d. & 0.943 & 8.471 & 1.000 & --- \\
}

%% file: support/schooling.tex
\section{The Returns to Schooling}
\label{sec:supp-schooling}

On the full \href{https://economics.mit.edu/people/faculty/josh-angrist/angrist-data-archive}{1980 Census sample}, we reproduce the two-stage least squares estimates of the return to schooling, 0.0928 and 0.0907, in columns~(2) and~(4) of Table~VII of \href{https://doi.org/10.2307/2937954}{Angrist and Krueger (1991)}. On the restricted sample used in \Cref{tab:schooling}, SURE selects \(c=\gamma M=0.90\) and \(\check\alpha=0.666\).

Among the estimators in \Cref{tab:schooling}, only the double/debiased machine learning (DDML) estimator uses sample splitting. For each of five random partitions of the sample, we use five-fold cross-fitting and combine the predictions of a random forest, boosted trees, and a neural network using nonnegative stacking weights that sum to one and minimize out-of-fold squared error. We report the median estimate and adjust its standard error for variation across partitions as in \citet{CCDDHNR-2018}.

In \Cref{tab:ak-means}, we vary the minimum number of men per state-by-year-of-birth cell. At each cutoff, the estimated difference in schooling between men born in the first and fourth quarters varies less across cells after pooling. In all three samples, the estimated return to schooling is higher with both the proposed and the NPMLE-EB first stages than with the naïve first stage.

\input{tables/ak-details}
\begin{table}[htbp]
    \centering
    \caption{Quarter-of-birth effects and IV estimates by minimum cell size}
    \label{tab:ak-means}
    \setlength{\tabcolsep}{3pt}
    \begin{tabular*}{\linewidth}{@{\extracolsep{\fill}}rlrrrrr@{}}
        \toprule
        & & \multicolumn{3}{c}{Schooling, first minus fourth quarter} & \multicolumn{2}{c}{Wage equation} \\
        \cmidrule(lr){3-5}\cmidrule(lr){6-7}
        Min. & Estimator & Mean & Std.\ dev. & No.\ negative & IV estimate & Std.\ error \\
        \midrule
        \akdetails
        \bottomrule
    \end{tabular*}
    \par\smallskip
    \begin{minipage}{\linewidth}
        Min.\ is the minimum number of men per cell. No.\ negative is the number of cells with a negative estimated difference. Each cell must meet the minimum in the first column and contain at least ten men born in each quarter. The first three statistics weight cells equally. In each sample, we reestimate \(\gamma\) and \(\check\alpha\) for the proposed estimator and the mixing distribution for NPMLE-EB. The heteroskedasticity-robust standard errors assume strong identification.
    \end{minipage}
\end{table}

%% file: tables/ak-details.tex
\newcommand{\akdetails}{%
50 & Naïve & \(-0.161\) & 0.545 & 304 & 0.0715 & (0.0050) \\
 & Proposed & \(-0.160\) & 0.291 & 355 & 0.0743 & (0.0052) \\
 & NPMLE-EB & \(-0.152\) & 0.188 & 421 & 0.0809 & (0.0070) \\
\addlinespace[4pt]
100 & Naïve & \(-0.160\) & 0.480 & 289 & 0.0715 & (0.0051) \\
 & Proposed & \(-0.159\) & 0.185 & 376 & 0.0774 & (0.0058) \\
 & NPMLE-EB & \(-0.159\) & 0.191 & 417 & 0.0819 & (0.0071) \\
\addlinespace[4pt]
200 & Naïve & \(-0.173\) & 0.380 & 240 & 0.0743 & (0.0057) \\
 & Proposed & \(-0.171\) & 0.124 & 344 & 0.0862 & (0.0091) \\
 & NPMLE-EB & \(-0.162\) & 0.200 & 318 & 0.0812 & (0.0075) \\
}

%% file: support/oregon.tex
\section{The Oregon Health Insurance Lottery}

The \href{https://www.nber.org/research/data/oregon-health-insurance-experiment-data}{Oregon lottery list} contains 74,922 adults in 66,385 households. We retain the adult with the smallest scrambled identifier in each household. All 54 households with three listed members fall in cells of at most six households and are excluded at every cutoff.

\input{tables/samplerows}
\begin{table}[!htbp]
\centering
\caption{Sensitivity to the partition and minimum cell size}
\label{tab:samples}
\small
\setlength{\tabcolsep}{3pt}
\begin{tabular*}{\linewidth}{@{\extracolsep{\fill}}lrrrrrrr@{}}
\toprule
&&\multicolumn{2}{c}{Cells}&&\multicolumn{2}{c}{Intercept gap}&\\
\cmidrule(lr){3-4}\cmidrule(lr){6-7}
Partition&Min. $n_j$&One&Two&Coverage&OLS&Proposed&Reduction\\
\midrule
\samplerows
\bottomrule
\end{tabular*}
\par\smallskip
\begin{minipage}{\linewidth}
One and Two count cells by the number of listed members. Coverage is the percentage of households retained. The intercept gap is the mean intercept for two-member cells minus that for one-member cells, in percentage points. Reduction gives the percentage by which the proposed estimator lowers the sum of squared deviations relative to OLS. We measure deviations from each group's full-sample selection share for intercepts and from zero for age slopes.
\end{minipage}
\end{table}

The initial partition is the one used in \Cref{sec:oregon}. The finer partition adds separate indicators for providing a phone number, providing a post office box address, signing up on the first day, and signing up on the last day. We chose this partition after examining cell sizes and age distributions. At a cutoff of 100, the finer partition increases the number of cells from 63 to 107 and reduces coverage from 98.4 to 89.8 percent.

We require at least five distinct ages and a positive definite HC1 covariance estimate in each cell. For each sample in \Cref{tab:samples}, we select both tuning parameters, \(c=\gamma M\) and \(\alpha\), by SURE.\footnote{We include 325 because an earlier exploratory analysis with \(c=0.10\) selected this cutoff. Among the cutoffs from 200 to 500 that retained at least eight cells with two listed members, those from 312 to 325 gave the same sample and maximized \(\check\alpha\).}

For the initial partition, lowering the cutoff from 100 to 50 adds five cells with two listed members. The reduction in loss relative to OLS falls from 97.9 to 69.9 percent. One new cell of 60 households accounts for 59.2 percent of the proposed estimator's sum of squared deviations. In this cell, the proposed estimate of the selection probability at age 40 is 42.2 percent, compared with the group's full-sample selection share of 57.2 percent.

%% file: tables/samplerows.tex
\newcommand{\samplerows}{%
Initial & 50 & 36 & 32 & 99.0 & 22.10 & 20.54 & 69.9 \\
 & 100 & 36 & 27 & 98.4 & 22.59 & 22.57 & 97.9 \\
 & 250 & 27 & 11 & 92.1 & 22.98 & 22.87 & 94.5 \\
 & 300 & 26 & 8 & 90.5 & 22.69 & 22.68 & 92.8 \\
 & 325 & 25 & 8 & 90.0 & 22.75 & 22.71 & 93.2 \\
 & 350 & 24 & 7 & 89.0 & 22.56 & 22.58 & 92.9 \\
 & 500 & 22 & 4 & 85.9 & 23.12 & 23.09 & 86.5 \\
\midrule
Finer & 50 & 110 & 42 & 94.5 & 21.89 & 18.41 & 71.9 \\
 & 100 & 83 & 24 & 89.8 & 22.17 & 21.41 & 87.6 \\
 & 250 & 46 & 7 & 76.1 & 23.33 & 23.43 & 96.8 \\
 & 300 & 40 & 6 & 73.3 & 23.20 & 23.21 & 97.8 \\
 & 325 & 37 & 5 & 71.4 & 23.55 & 23.50 & 97.0 \\
 & 350 & 33 & 4 & 68.9 & 23.58 & 23.38 & 93.7 \\
 & 500 & 28 & 3 & 65.2 & 23.10 & 21.91 & 88.7 \\
}